\pdfoutput=1
\documentclass[10pt,twocolumn,letterpaper]{article}

\usepackage[letterpaper,top=0.8in,bottom=0.8in,left=0.7in,right=0.7in,
            columnsep=0.25in,headheight=12pt,headsep=12pt,footskip=24pt]{geometry}

\usepackage[T1]{fontenc}
\usepackage{mathptmx}              % Times text and math
\usepackage[scaled=0.92]{helvet}   % Helvetica for headings
\usepackage{microtype}

\usepackage{graphicx}
\usepackage{xcolor}
\usepackage{amsmath,amsfonts,amssymb,enumitem,mathrsfs}
\usepackage{array}
\usepackage{ragged2e}
\usepackage{tcolorbox}
\tcbuselibrary{skins}
\usepackage{dblfloatfix}           % keeps full-width floats in order
\usepackage[font=small,labelfont=bf,labelsep=period]{caption}
\usepackage{titlesec}
\usepackage{fancyhdr}
\usepackage{xurl}                  % lets long URLs break in narrow columns
\usepackage{flushend}              % balances the two columns on the last page

\definecolor{reslinkcolor}{HTML}{1F4E8C}
\usepackage[colorlinks=true,linkcolor=reslinkcolor,citecolor=reslinkcolor,
            urlcolor=reslinkcolor]{hyperref}
\usepackage{apacite}
\AtBeginDocument{%
  \DeclareRobustCommand{\cite}{\shortcite}%
  \DeclareRobustCommand{\citeA}{\shortciteA}}
\hypersetup{
  pdftitle={Rare Event Sampling in Weather and Climate},
  pdfauthor={Dorian S. Abbot, Justin Finkel, Jonathan Weare}
}

\titleformat{\section}{\sffamily\bfseries\large\raggedright}{\thesection}{0.6em}{}
\titlespacing*{\section}{0pt}{13pt plus 3pt minus 2pt}{5pt plus 1pt minus 1pt}
\titleformat{\subsection}{\sffamily\bfseries\normalsize\raggedright}{\thesubsection}{0.6em}{}
\titlespacing*{\subsection}{0pt}{10pt plus 2pt minus 2pt}{4pt plus 1pt minus 1pt}
\titleformat{\subsubsection}{\sffamily\itshape\normalsize\raggedright}{\thesubsubsection}{0.5em}{}
\titlespacing*{\subsubsection}{0pt}{8pt plus 2pt minus 1pt}{3pt plus 1pt minus 1pt}

\let\savehline\hline
\def\hline{\noalign{\vskip3pt}\savehline\noalign{\vskip3pt}}

\newcommand{\journalname}[1]{\def\thejournalname{#1}}
\makeatletter
\renewcommand{\title}[1]{\def\@restitle{#1}}
\newcommand{\authors}[1]{\def\@resauthors{#1}}
\newcommand{\affil}[1]{\textsuperscript{#1}}
\def\@resaffils{}
\newcommand{\affiliation}[2]{\g@addto@macro\@resaffils{%
  \mbox{\textsuperscript{#1}#2}\par}}
\newcommand{\correspondingauthor}[2]{\def\@rescorr{Corresponding author: #1, \href{mailto:#2}{\texttt{#2}}}}
\newcommand{\printcorrespondingauthor}{%
  \begingroup\renewcommand{\thefootnote}{}%
  \footnotetext{\@rescorr}\endgroup}
\newcommand{\makeresheader}{%
  \begin{center}
    {\sffamily\bfseries\fontsize{19}{23}\selectfont \@restitle\par}
    \vspace{9pt}
    {\large \@resauthors\par}
    \vspace{5pt}
    {\footnotesize\itshape \@resaffils}
  \end{center}
  \vspace{2pt}}
\makeatother

\renewenvironment{abstract}
  {\noindent\rule{\textwidth}{0.4pt}\par\vspace{5pt}%
   \list{}{\leftmargin=0.25in\rightmargin=0.25in\listparindent=0pt\parsep=0pt}%
   \item\relax\small{\sffamily\bfseries Abstract}\quad\ignorespaces}
  {\endlist}
\newenvironment{keypoints}
  {\list{}{\leftmargin=0.25in\rightmargin=0.25in\topsep=6pt}%
   \item\relax\small{\sffamily\bfseries Key Points}%
   \begin{itemize}[leftmargin=1.2em,topsep=2pt,itemsep=1pt,parsep=0pt]}
  {\end{itemize}\endlist
   \vspace{2pt}\noindent\rule{\textwidth}{0.4pt}}

\newcommand{\acknowledgments}{\section*{Acknowledgments}}

\DeclareMathOperator*{\argmax}{arg\,max}

\definecolor{resalgorithmink}{HTML}{294A59}
\newcommand{\resmathspacing}{%
    \setlength{\abovedisplayskip}{5pt}\setlength{\belowdisplayskip}{5pt}%
    \setlength{\abovedisplayshortskip}{3pt}\setlength{\belowdisplayshortskip}{3pt}}
\newtcolorbox[auto counter]{respseudocode}[2][]{
    enhanced, sharp corners,
    colframe=resalgorithmink!55, colback=white, colbacklower=white,
    colbacktitle=resalgorithmink!9, coltitle=resalgorithmink,
    boxrule=0.4pt, titlerule=0.4pt,
    boxsep=0pt, left=7pt, right=7pt, top=6pt, bottom=6pt,
    toptitle=5pt, bottomtitle=5pt,
    fonttitle=\sffamily\bfseries\small, fontupper=\small,
    fontlower=\small,
    title={Algorithm~\thetcbcounter\quad #2},
    segmentation style={solid, draw=resalgorithmink!25, line width=0.4pt},
    before skip=0pt, after skip=0pt,
    before upper={\RaggedRight\setlength{\parindent}{0pt}},
    before lower={\RaggedRight\setlength{\parindent}{0pt}\resmathspacing},
    #1
}
\newlist{ressteps}{enumerate}{2}
\setlist[ressteps,1]{label=\textbf{\arabic*.}, leftmargin=1.5em,
    topsep=0pt, itemsep=4pt, parsep=0pt, partopsep=0pt}
\setlist[ressteps,2]{label=(\alph*), leftmargin=1.6em,
    topsep=3pt, itemsep=3pt, parsep=0pt, partopsep=0pt}

\newcommand{\rscr}{\mathscr{R}}

\journalname{Journal of Advances in Modeling Earth Systems}

\begin{document}

\title{Rare Event Sampling in Weather and Climate}

\authors{
Dorian S.\ Abbot\affil{1},
Justin Finkel\affil{1,2}, and
Jonathan Weare\affil{3}
}

\affiliation{1}{Department of Geophysical Sciences, University of Chicago, Chicago, IL}
\affiliation{2}{Data Science Institute, University of Chicago, Chicago, IL}
\affiliation{3}{Courant Institute School of Mathematics, Computing, and Data Science, New York University,
New York, NY}

\correspondingauthor{Dorian S. Abbot}{abbot@uchicago.edu}

\twocolumn[{%
\makeresheader
\begin{abstract}
Over the past decade, Rare Event Sampling (RES) techniques have been applied in increasingly complex weather and climate models to generate samples and probabilities of rare, extreme events. Applications now include heatwaves, precipitation, tropical cyclones, cloud droplet formation, Arctic sea-ice loss, Atlantic meridional overturning circulation collapse, and El Niño events. RES works by splitting or cloning promising trajectories to steer the system towards extremes, but tracking weights through this process in order to ultimately estimate statistics of the original (unsteered) system. RES can provide statistics and samples that direct simulation (DS) cannot due to computational cost. Extreme Value Theory (EVT) can be applied to existing data, but it does not produce samples, tends to have higher variance, and is difficult to adapt to non-stationary scenarios. The purpose of this review is to provide an accessible resource to increase understanding of how RES can be used to quantify the rarest, most impactful events in weather and climate. We will outline example RES algorithms, review previous applications of RES in weather and climate as well as explain the adaptions that were necessary for these applications, release a flexible code base that can be used to test and adapt RES algorithms to applications of interest, and suggest promising directions for future applications of RES in weather and climate. We hope this work will help to facilitate widespread adoption and further development of RES as a standard toolset in weather and climate.
\end{abstract}

\begin{keypoints}
  \item RES resamples an ensemble to produce samples of rare events, which EVT cannot, as well as their probabilities, cheaper than DS 
  \item RES has been applied to heatwaves, precipitation, tropical cyclones, and other events and produced computational speed-ups of up to 1000
  \item AI emulators and differentiable weather and climate models promise to improve RES sampling efficiency
\end{keypoints}
\vspace{10pt}
}]
\printcorrespondingauthor

\section*{Plain Language Summary}
Extreme, rare weather and climate events, such as heat waves, droughts, and tropical cyclones, cause significant economic damage and human suffering. We could plan for them better if we could improve estimates of their expected probability and had more detailed knowledge of how the most extreme events unfold. We have excellent physics models that can simulate these events fairly well, but it takes so long to run them, even on super-computers, that it is difficult to use them to study rare events directly. Rare Event Sampling techniques focus computer calculations on a rare event of interest, instead of mostly simulating normal behavior. This article is a review of how rare event sampling has been applied in weather and climate over the past decade. There have now been many successful applications, with computational speed-ups of up to a factor of 1000. AI emulators of weather and climate as well as other new software tools may be used to make Rare Event Sampling even more effective.

\section{Introduction}

Rare and extreme weather and climate events include droughts, deluges, heat waves, cold snaps, extended blocks, tropical cyclones, large changes in ocean circulation or sea ice, and extremes in interannual climate variability such as El Niño. Such events are awe-inspiring and inherently interesting simply because of their power, size, and extremity. Technically, improving understanding of them represents a stimulating area of research due to the lack of data and the mathematical techniques this necessitates. Moreover, increasingly ubiquitous machine learning and artificial intelligence approaches struggle with rare events due to lack of training data \cite{sun2025can}. Finally, extreme weather and climate events have a large impact on human life and are likely to be one of the main ways that climate change affects people \cite{ipcc2021wgi, ipcc2022wgii}.

\subsection{Extreme Value Theory (EVT)}

The classical approach to extreme events is Extreme Value Theory (EVT), a statistical framework designed to estimate the properties of the tail of a distribution (see Table~\ref{tab:overview} for a comparison of common methods used to characterize rare events). EVT is elegant and universal, and a significant advantage is that it can be applied directly to observational data and existing simulations. Nevertheless, EVT has limitations that motivate complementary approaches. First, it provides only probability estimates, but not corresponding samples or pathways to the rare event of interest. This means it cannot be used to interrogate the physical mechanisms that cause the event, severely limiting its usefulness from a scientific perspective. Second, it only applies in the asymptotic limit of vanishingly rare events. Third, parameter estimation is highly uncertain when data are limited, often leading to large variance in probability estimates. Fourth, methods to extend EVT to non-stationary situations, such as transient climate change, are \textit{ad hoc} and prone to failure \cite{sherman2025attribution}.

\begin{figure}
\centering
\noindent\includegraphics[width=0.85\linewidth]{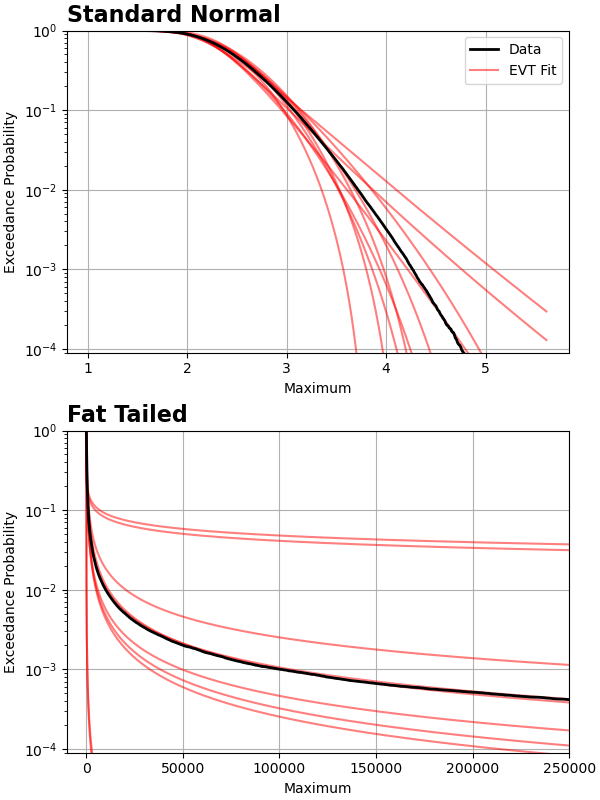}
\caption{Demonstration of uncertain parameter estimation of Extreme Value Theory (EVT) and its difficulty extrapolating to rare events. The data in this example are 100-member blocks of randomly drawn numbers. An empirical distribution of the block maximum vs exceedance probability based on $10^6$ block realizations is shown in black. Fits of the generalized extreme value (GEV) distribution to 100 blocks drawn from the full $10^6$ block realization are shown in red. The underlying distribution is standard normal in the top panel and fat-tailed power-law ($p(X>x)\propto x^{-1}$) in the bottom panel.}
\label{fig:evt}
\end{figure}

In figure~\ref{fig:evt} we provide a demonstration of the high variance in probability estimates that can result when EVT is applied in realistic scenarios. Our example is motivated by temperature extremes and involves estimating the low-probability tail of block maxima in 100-member blocks of randomly drawn numbers. We fit the generalized extreme value (GEV) distribution to the block-maximum of 100 samples of such 100-member blocks, then compare the result to an empirical distribution calculated from $10^6$ block realizations for exceedance probabilities as low as $10^{-4}$. This is meant to be a rough analog for estimating extreme summer-maximum temperature probabilities down to return periods of 10,000 years from the observed $\sim$100-year temperature record. When we assume that the underlying distribution is normal, EVT performs well for an exceedance probability of $10^{-1}$, with the estimates based on 10 fits ranging from $6.4 \times 10^{-2}$ to $1.5 \times 10^{-1}$. However, at an exceedance probability of $10^{-2}$, corresponding to a return period equal to the number of samples EVT is fit to, the 10 fits estimate probabilities ranging from $7.8 \times 10^{-4}$ to $2.1 \times 10^{-2}$. If we proceed to an exceedance probability of $10^{-4}$, the probability among the 10 fits ranges from essentially 0 to $5.7 \times 10^{-4}$. When we consider an underlying distribution that is a fat-tailed power-law ($p(X>x)\propto x^{-1}$), EVT performance is even worse. At an exceedance probability of $10^{-1}$ the probability estimates of the 10 EVT fits range from $4.4 \times 10^{-4}$ to $1.7 \times 10^{-1}$ and at 
an exceedance probability of $10^{-2}$ the probability estimates range from $1.5 \times 10^{-5}$ to $8.8 \times 10^{-1}$.

\subsection{Direct Simulation (DS)}

Given the limitations of applying EVT to existing observations, we next consider direct simulation (DS) with a numerical model, sometimes also referred to as simple Monte Carlo. If we have a model that we believe faithfully represents the relevant processes, direct simulation allows us to assess arbitrarily small probabilities, including in non-stationary scenarios, by simply increasing the number of simulations or simulation length. The problem is that doing this may be infeasible due to computational expense. Suppose that we perform $N$ simulations and observe the event of interest $N_e$ times. We can then make an empirical estimate ($\hat{p}_e$) of the true event probability, $p_e$, as follows
\begin{equation}
\hat{p}_e = \frac{N_e}{N},
\label{eq:ds-p-hat}
\end{equation}
with  a variance of
\begin{equation}
{\sigma}_p^2 = \frac{{p}_e (1 - {p}_e)}{N}.
\label{eq:ds-sigma}
\end{equation}
Return periods are often approximated as the inverse of the probability of an event occurring within a specified period. Assuming $N$ is much greater than $1/p_e$, a second order Taylor expansion reveals that
\[
\frac{1}{\hat{p}_e} - \frac{1}{p_e}  \approx -\frac{1}{p^2_e}(\hat{p}_e-p_e) + \frac{1}{p_e^3}(\hat{p}_e-p_e)^2.
\]
Upon taking the expectation, the first term on the right hand side vanishes, and the second term becomes $\sigma_p^2/(p_e^3) \approx
1/(N p_e^2)$ (assuming $1 - {p}_e\approx 1$ because the event is rare). Therefore, to obtain a return period estimate whose bias is within a relative accuracy of $\epsilon$ of $1/p_e$  requires about $N = 1/(\epsilon p_e)$ samples. Note that this return period estimator is always positively biased. Squaring the right hand side before taking the expectation we find that obtaining an estimate whose standard deviation is within a factor of $\epsilon$ of $1/p_e$ requires about 
\begin{equation}
N=\frac{1}{\epsilon^2 {p}_e}
\label{eq:ds-number-scaling}
\end{equation}
samples.

To have any hope of estimating $p_e$  we therefore need a number of simulations approximately $\frac{1}{p_e}$, which can be very large for a rare event. Moreover, if we wish to accurately characterize the return period, using $\epsilon = 0.1$ for example, we need 100 times more simulations than this. To make this concrete, if we wish to estimate heat waves with a 1,000 year return period at 10\% relative uncertainty, we would need to simulate 100,000 summers. This is computationally infeasible with a Global Climate Model capable of accurately simulating heat waves, which represents the main drawback of DS.

Recently developed AI weather \cite{pathak2022fourcastnet,lam2023learning,bi2023accurate, price2025probabilistic} and climate \cite{watt2025ace2,chapman2025camulator,guan2025lucie,duncan2026samudrace} emulators perform as well as physics-based models on metrics that evaluate typical behavior. Once they are trained these emulators can be as much as $10^4$ times faster than physics-based models~\cite{pathak2022fourcastnet}. This suggests direct simulation with a large ensemble of AI emulators as a method to characterize rare events \cite{mahesh2025huge,mahesh2025huge2}. Unfortunately emulators can fail to accurately characterize events that are rare or absent in their training data \cite{sun2025can} and can produce inaccurate return period curves when rigorously tested against a long baseline generated by a physics-based model \cite{lancelin2026ai}. AI weather and climate emulators therefore cannot be relied upon exclusively to characterize rare events and their probability, although, as we will see below, they can be used in tandem with other methods \cite{lancelin2026ai}.

\subsection{Rare Event Sampling (RES)}

\begin{figure*}[t]
\centering
\noindent\includegraphics[width=0.85\textwidth]{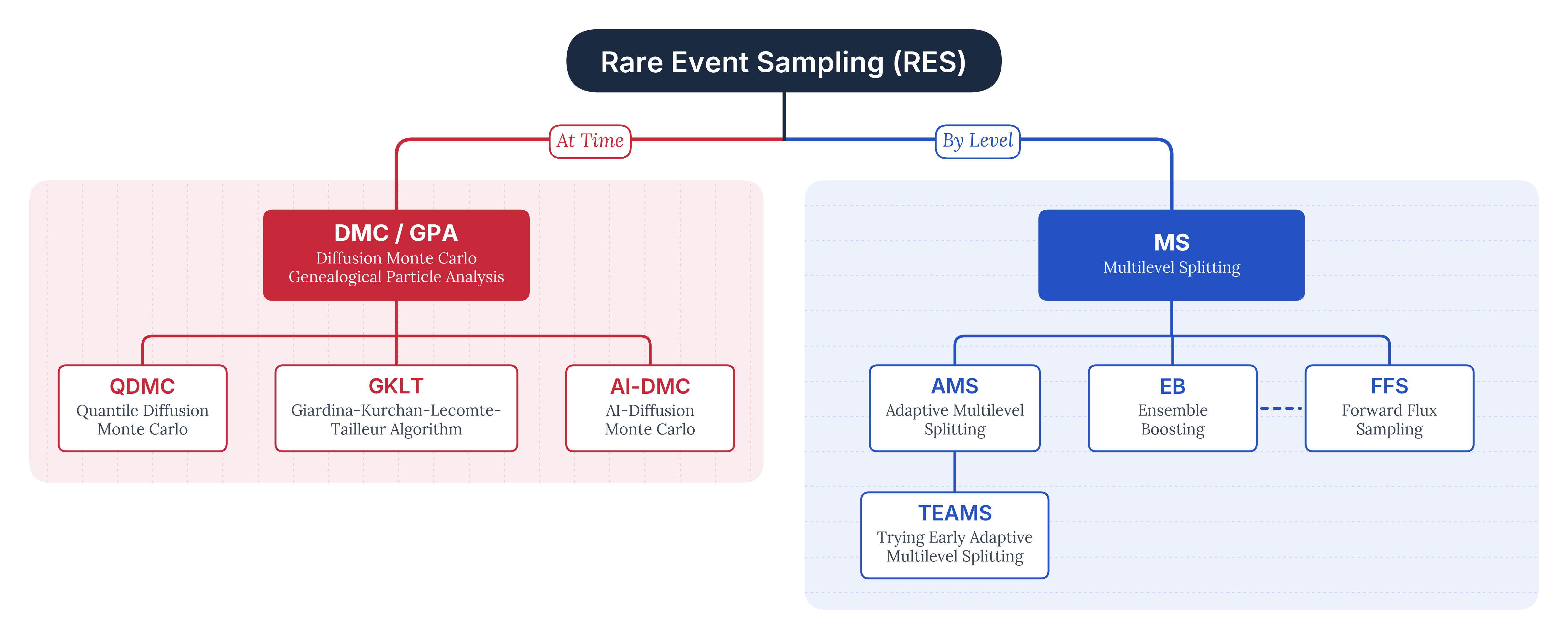}
\caption{Schematic showing how common rare event sampling (RES) techniques are related. Algorithms can be divided between those that split and kill ensemble members as simulations progress at scheduled resampling times, such as Diffusion Monte Carlo (DMC), and those that split and kill by level after simulations have proceeded to their endpoint, such as multilevel splitting (MS).}
\label{fig:res-overview}
\end{figure*}

The lack of effective methods for producing examples of pathways to rare events and accurately characterizing their statistics has motivated the development of Rare Event Sampling (RES) techniques in weather and climate contexts over the past decade. RES aims to efficiently generate samples of the rare event of interest in a model at reduced computational cost relative to direct simulation. The purpose of this review is to provide a practical guide to RES algorithms (Fig.~\ref{fig:res-overview} and Table~\ref{tab:overview}) and their application to extreme weather and climate events. In this review we focus on splitting-based RES schemes, which operate by building up an ensemble of simulations in multiple stages, focusing computational effort on more and more extreme scenarios by splitting (i.e., duplicating) those scenarios, while killing (i.e., discontinuing) simulation of more typical scenarios. This shift in emphasis of ensemble members is the fundamental mechanism by which splitting-based RES algorithms  generate examples of rare events at reduced computational cost, and the RES speed-up relative to direct simulation is entirely dependent on the effectiveness of this shift. The splitting and killing, or branching, of ensemble members can either be done as simulations evolve, i.e., duplicating some members and discontinuing others before they run to completion, typically at pre-defined resampling times, \cite<e.g.,>{Ragone2018,Webber2019}, or in between rounds of complete simulations, where every trajectory is evaluated from start to finish and the more extreme ones are re-simulated from a branching point with small perturbations \cite<e.g.,>{Gessner2021,Finkel2026boosting}. Other rare-event computational approaches have also been applied in weather, climate, and ocean contexts, including path sampling \cite{Weare2009}, importance sampling \cite{VandenEijndenWeare2013,BenRached2026}, and large-deviation approaches based on action minimization or instanton calculations \cite{LaurieBouchet2015,YaoRen2015,Dematteis2018,Plotkin2019,GrafkeVandenEijnden2019,Soons2024,HakimAgrawal2026}. For the remainder of this review RES refers to splitting-based algorithms only.

\begin{table*}[t]
\caption{Comparison of methods for characterizing rare events.}
\centering
\small
\setlist[enumerate]{nosep,leftmargin=1.5em,label=\arabic*.}
\begin{NoHyper}\begin{tabular}{@{} l p{0.38\textwidth} p{0.38\textwidth} @{}}
\hline
 \textbf{Method}  & \textbf{Advantages} & \textbf{Disadvantages}  \\
 \hline
 
\textbf{Extreme Value Theory}  & 
  \begin{minipage}[t]{\linewidth}\begin{enumerate}
    \item Easy to implement on existing data and simulations
\end{enumerate}\end{minipage} & 
\begin{minipage}[t]{\linewidth}\begin{enumerate}
    \item Does not provide samples of extreme events for interrogation
    \item Multivariate EVT is vastly more complicated and has competing approaches
    \item Only applies in the asymptotic limit of vanishingly rare events and (for timeseries data) sufficiently fast decorrelation
    \item Parameter estimation is highly uncertain when data are limited 
    \item Deals with non-stationarity in an \textit{ad hoc} way 
\end{enumerate}\end{minipage}  \\
\hline

\textbf{Direct Simulation}  & 
  \begin{minipage}[t]{\linewidth}\begin{enumerate}
    \item Provides samples and probabilities 
    \item Can simulate non-stationarity
\end{enumerate}\end{minipage} & 
\begin{minipage}[t]{\linewidth}\begin{enumerate}
    \item Computationally expensive
    \item Subject to model biases
\end{enumerate}\end{minipage}  \\
\hline
\textbf{AI Direct Simulation}  & 
  \begin{minipage}[t]{\linewidth}\begin{enumerate}
    \item Computationally efficient
    \item Provides samples and probabilities
\end{enumerate}\end{minipage} & 
\begin{minipage}[t]{\linewidth}\begin{enumerate}
    \item Subject to training errors and instabilities
    \item Questionable ability to extrapolate beyond training data
    \item Questionable ability to simulate non-stationarity
    \item Questionably realistic responses to perturbations 
    \item May need re-training for different tasks 
\end{enumerate}\end{minipage}  \\
\hline

\textbf{Rare Event Sampling}  & 
  \begin{minipage}[t]{\linewidth}\begin{enumerate}
    \item Provides samples and probabilities
    \item Can simulate non-stationarity
    \item Requires much less computation than direct simulation
\end{enumerate}\end{minipage} & 
\begin{minipage}[t]{\linewidth}\begin{enumerate}
    \item Subject to model biases
    \item Can require tuning or finding a good predictor of the rare event of interest
\end{enumerate}\end{minipage}  \\
\hline
\label{tab:overview}
\end{tabular}\end{NoHyper}
\end{table*}

\begin{figure}
\centering
\noindent\includegraphics[width=\linewidth]{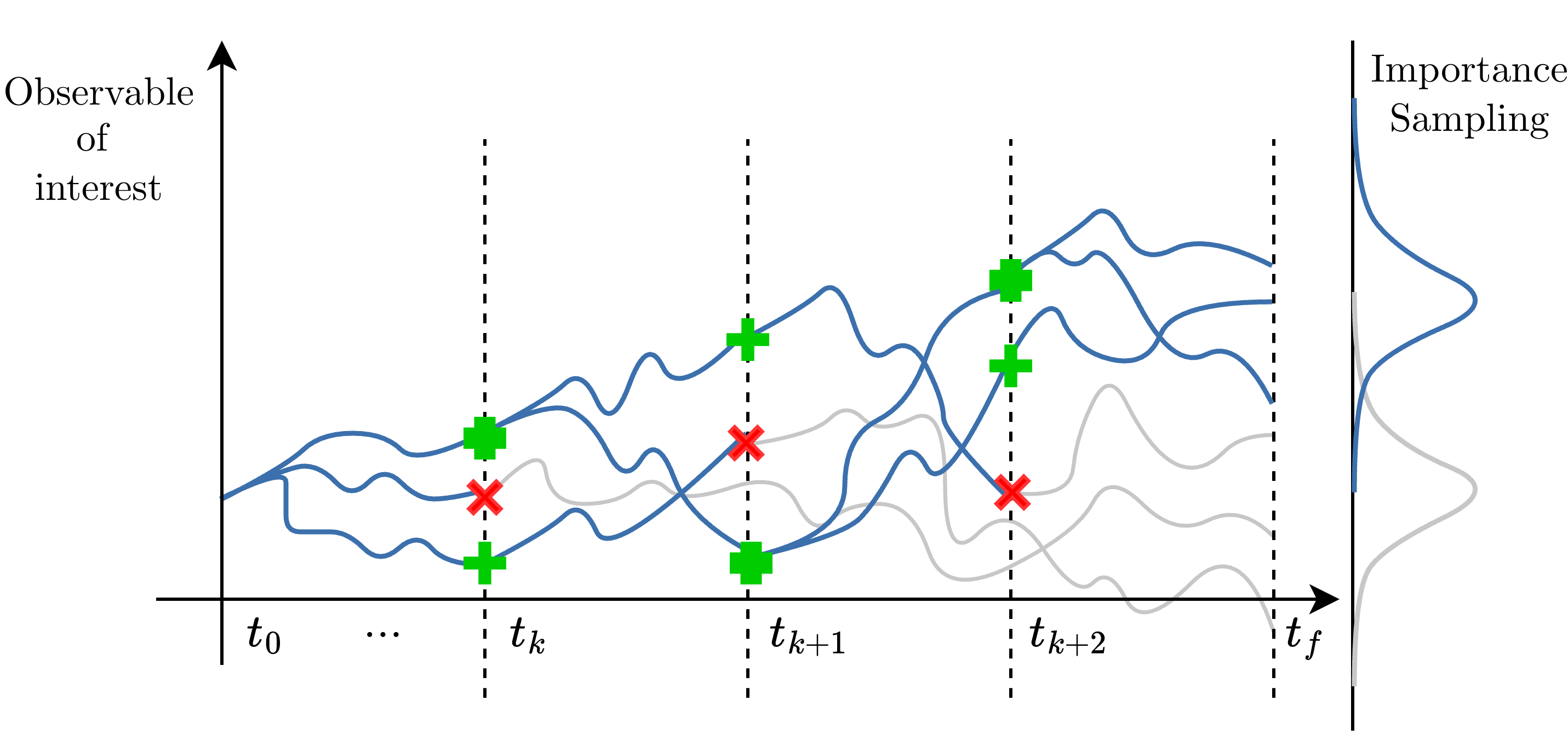}
\caption{Schematic demonstrating how the Diffusion Monte Carlo (DMC) tilts simulation effort toward the rare event of interest in an ensemble. $N$ parallel simulations forming an ensemble are set running at $t_0$. At scheduled resampling times, $t_k$, simulations are split (green pluses) or killed (red x's) based on their score function value. When the simulations reach the end time, $t_f$, the ensemble has been shifted such that most members occupy extreme values of the observable of interest (represented by the PDFs on the right). Adapted from \cite{lancelin2026ai} under a CC BY 4.0 license.}
\label{fig:dmc-diagram}
\end{figure}

Diffusion Monte Carlo (DMC) (sometimes also Genealogical Particle Analysis (GPA)) \cite{Anderson1975,DelMoralGarnier2005,
GiardinaKurchanPeliti2006,GiardinaKurchanLecomteTailleur2011,
Hairer2014}, involves regularly resampling an ensemble of simulations at prescheduled resampling times (Fig.~\ref{fig:dmc-diagram}). At each resampling, some members of the ensemble are split (sometimes the term ``cloned'' is used) to produce offspring, and other members are killed (the simulation is discontinued) (Fig.~\ref{fig:dmc-diagram}), such that the total number of ensemble members is typically conserved. Probability is tracked by dividing weight among the descendants of a trajectory that splits and adding the weight of a trajectory that is killed to nearby trajectories. Whether a simulation is split or killed is determined by a \emph{score function} (sometimes called a ``\emph{reaction coordinate}'' deriving from usage in chemistry) that predicts the probability of the rare event of interest occurring at some future time. Splitting involves simply restarting copies in stochastic systems or adding a tiny amount of noise and restarting in deterministically chaotic systems \cite{Wouters2016}. Resampling must be scheduled to allow enough time for descendant simulations to diverge. The better the score function, the more efficient DMC will be. Identifying a good score function is typically non-trivial and often represents the bulk of the effort in applying DMC. Variants of DMC have been applied to multi-month heat waves \cite{Ragone2018,Ragone2021,LePriol2024,Noyelle2025,pfleiderer2026heat}, week-long heatwaves \cite{carney2020analysis,lancelin2026ai}, tropical cyclones \cite{Webber2019}, extreme winter rainfall \cite{Wouters2023}, seasonal sea-ice anomalies \cite{Sauer2024,Sauer2025}, AMOC weakening and tipping \cite{Cini2024}, and persistent double-jet states of the atmosphere \cite{Mascolo2025b}.

\begin{figure*}[t]
\centering
\noindent\includegraphics[width=0.78\textwidth]{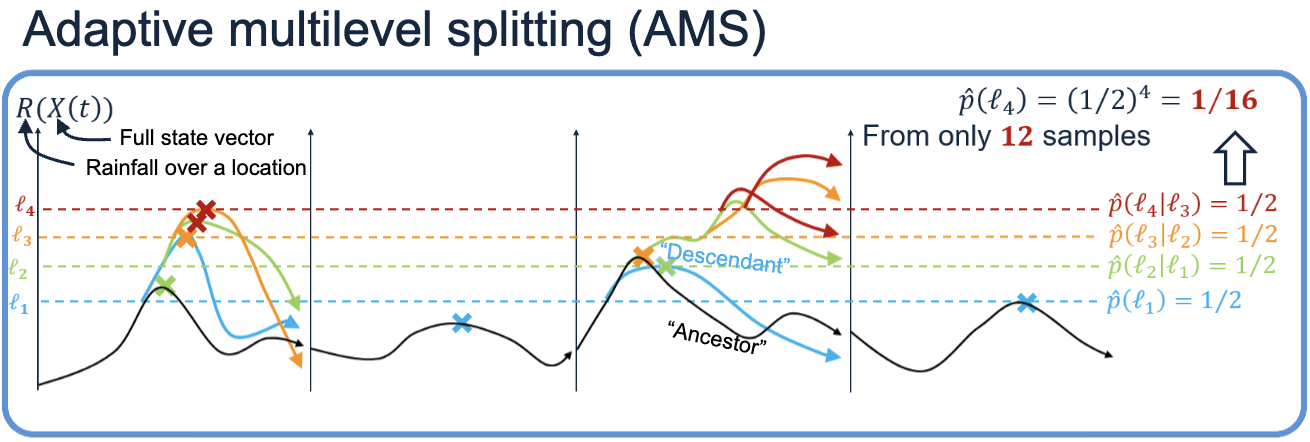}
\caption{Schematic of an adaptive multilevel splitting (AMS) algorithm. $N$ (4 in the diagram) initial ensemble members (“ancestors”) are created from chunks of a direct simulation ensemble (or in general, drawn from whatever background distribution we want to sample). Each ancestor trajectory $X(t)$ receives a severity or score value, defined as the maximum value of $R(X(t))$ over its time horizon. They are ranked by severity and some pre-determined fraction $\widehat{p}$ ($\frac{1}{2}$ in the diagram) is discarded, and the cutoff value labeled $\ell_1$. The surviving $(1-\widehat{p})N$ ancestors are perturbed to spawn new descendants at the point where they first cross $\ell_1$. The descendants are integrated through the time horizon, replenishing the initial population of $N=4$ members. The cycle repeats multiple times, creating a sequence of $J$ levels $\ell_1,...,\ell_J$ ($J=4$ in the diagram) with conditional exceedance probabilities $\widehat{p}(\ell_{j+1}|\ell_j)$. Their product yields the total exceedance probability over a high level ($\frac{1}{16}$ in the diagram), which is smaller than the smallest probability that could be calculated by running a direct simulation ensemble with the same number of simulations, $\frac{1}{12}$ in this case, if the scheme is designed well. }
\label{fig:ams-diagram}
\end{figure*}

Multilevel splitting (MS) methods \cite{Kahn1951,VillenAltamirano1991,Glasserman1999,Allen2005} differ from DMC in that splitting is triggered when trajectories reach specified sets in state space, rather than at prescheduled times. These sets are typically defined by successive level sets of a score function leading toward the rare event, making the score function again critical. In fixed-level approaches,  the intermediate levels are chosen in advance. Simulations that reach a level are split from their first crossing of that level, while simulations that fail to reach it are discarded, and the procedure is repeated through successive levels until the target rare event is reached. Adaptive Multilevel Splitting (AMS) is an extension of MS that adaptively determines intermediate levels by selecting level sets of the score function \cite{Cerou2007,Cerou2011} (Fig.~\ref{fig:ams-diagram}). In AMS an ensemble of simulations is performed and a pre-determined fraction of simulations is discarded. The lowest maximum level of the score function reached by the surviving simulations becomes the first splitting level, from which a subsequent ensemble is launched by splitting from existing simulations at this level, eliminating the need to fine-tune intermediate levels in advance. The probability of reaching the event is tracked based on the pre-determined fraction of simulations discarded and number of splittings performed to reach the target rare event. 
Variants of MS and related branching approaches have been applied to ice nucleation relevant to cloud formation \cite{HajiAkbari2017,Rosky2022,Zhao2023}, collapse of the Atlantic Meridional Overturning Circulation \cite{Baars2021,cini2026assessing}, heat waves  \cite{Gessner2021,Fischer2023,BloinWibe2025}, daily temperature and precipitation extremes  \cite{finkel2026rare}, extreme El Ni\~no events  \cite{Packman2025}, and hurricanes \cite{schreck2026conditional}.

\subsection{Plan of Review and AI Statement}

The structure of this review is as follows.  In section~\ref{sec:prototype-dmc-ms-conditional} we provide explicit statements of example DMC and MS algorithms. In section~\ref{sec:weather_climate} we review previous applications of RES in weather and climate, focusing on models with complexity ranging from intermediate to fully coupled ocean-atmosphere GCMs.
In section~\ref{sec:exploration}  we introduce a new code base for exploring and understanding RES algorithms and demonstrate it on simulations of the Truncated Burgers-Hopf (TBH) equation. We end by pointing toward the research directions that we believe are the most promising for further developing RES in weather and climate in section~\ref{sec:future_work} and conclude in section~\ref{sec:conclusion}.

We used Claude, ChatGPT, and Grok to help find and summarize relevant papers during the research phase of this work. We used Claude to improve figures and adapt them from published papers. After writing, we used Claude to check that we had correctly described modeling details in the papers we discuss. We take full responsibility for the content of this article.

\section{Example RES algorithms}
\label{sec:prototype-dmc-ms-conditional}

In this section we give example algorithms that include the essential features of the splitting algorithms discussed in this review: DMC and MS (including Ensemble Boosting). 
We assume an underlying physical model on a time grid $\mathcal{T}$ from $0$ to $T$ that we wish to sample the extremes of. Each restart copies the history through the indicated grid time, including the simulator state needed to continue, and uses independent future randomness. We write $X_{[0,t]}$ for the trajectory history through time $t$, $X=X_{[0,T]}$ for the full trajectory, and $X^i$ for ensemble member $i$. The score $\theta(t,X_{[0,t]})$ is a fixed, finite-valued, dimensionless function of the history, with larger values indicating progress toward the rare event. 

Given an ensemble of size $N$ and a score function $\theta$, DMC and AMS both produce a weighted ensemble of trajectories $\{X^i,w^i\}$ that can be used to estimate expectations of arbitrary (but finite-mean) observables $f$ (typically $\theta$ is designed to produce more trajectories where a chosen specific observable is large, but any expectation $\mathbb{E}[f(X)]$ can be estimated from the same ensemble). Up to the small perturbations added at splitting times in deterministic models, both the DMC and AMS prototypes produce unbiased estimators of $\mathbb{E}[f(X)]$ assuming that $X_0$ is drawn from the initial distribution $\mu_0$, usually specified in the form of samples generated by a moderate DS run.

Deterministic physics models require perturbations at splitting times to ensure that independent forward simulations from the same starting point diverge. While those perturbations have a large effect on a single trajectory from a single initial condition, a small perturbation can have little effect on the future distribution of the system from an ensemble of initial conditions. In applications of RES this needs to be checked, at least by checking that the added perturbations do not significantly alter the distribution of common events. \citeA{Ragone2018,Ragone2021} verified this distributional robustness in PlaSim and CESM, invoking linear response theory to explain that small noise should only alter the distribution slightly, and in any case incur errors smaller than those due to the sampling algorithm. On the other hand, \citeA{finkel2026rare} noted substantial variation in the GFDL model's temperature and precipitation extremes with noise level, and selected noise to balance a tradeoff between faster trajectory divergence and faithfulness to the deterministic physics. The choice of perturbation distribution in RES is an active research topic \cite{Finkel2026boosting}.

\subsection{Example DMC Algorithm}
\label{sec:example_DMC}

The example DMC  algorithm follows Eqs.~(4)--(7) of \citeA{Webber2019}.

\begin{figure}[tbp]
\begin{respseudocode}[label=alg:prototype-dmc]{DMC: splitting at scheduled times}
\textbf{Inputs}\quad Ensemble size $N$ and scheduled resampling times on $\mathcal{T}$ strictly between $0$ and $T$.
\tcblower
\begin{ressteps}
    \item \textbf{Initialize.} Draw $N$ initial states from the  distribution $\mu_0$ and set $w_i=1/N$.
    \item \textbf{For each scheduled time $t$, in increasing order:}
    \begin{ressteps}
        \item \textbf{Advance.} Independently continue each $X^i$ to $t$.
        \item \textbf{Select.} Compute the parent selection probabilities
        \[
            p_i=\frac{w_i\exp[\theta(t,X^i_{[0,t]})]}
            {\sum_{j=1}^N w_j\exp[\theta(t,X^j_{[0,t]})]}.
        \]
        \item \textbf{Branch and reweight.} Draw $N$ parent indices from the current ensemble so that parent $j$ has $Np_j$ offspring on average, conditional on the ensemble. For example, draw the indices independently with probabilities $p_j$. For each offspring of parent $j$, copy the history of $X^j$ through $t$ and assign the offspring weight $w_j/(Np_j)$. In a deterministic model, apply a small independent random perturbation to the offspring's restart state so that copies of the same parent can diverge. Replace the current ensemble by the $N$ offspring.
    \end{ressteps}
    \item \textbf{Complete.} Independently continue each $X^i$ to $T$, leaving its weight unchanged.
    \item \textbf{Return} the estimated expectation of any integrable observable $f$ as
    \[
        \mathbb{E}[f(X)]\approx\sum_{i=1}^N w_i f(X^i).
    \]
\end{ressteps}
\end{respseudocode}
\end{figure}

The quantile diffusion Monte Carlo (QDMC) algorithm introduced in \citeA{Webber2019} replaces the score function in the prototype DMC algorithm by an empirical quantile transformation, resulting in an algorithm that is invariant to increasing transformations of the score. \citeA{Abbot2021Mercury} introduced a branching and reweighting step that preserves the total sum of weights as 1 exactly.

If the goal is to estimate the probability that some variable exceeds threshold $a$ before $T$, the most direct application of the DMC estimator above would sum the weights at time $T$ of all paths that have crossed $a$ at some point. The problem with doing this is that some trajectories may exceed threshold $a$ then later be killed or change weight at a resampling. To fix this we start with the fraction of paths above $a$ at time zero. After each advance step, including the last one to $T$, add the weights of paths whose first crossing on the grid occurred during that advance step, before resampling. Each exceedance is thus counted once. The AMS algorithm introduced next estimates exceedance probabilities very naturally using the maximum of the score along sample trajectories to rank paths and choose the next splitting level.

\subsection{Example multilevel splitting algorithm}
\label{sec:example-ms}

Here we will introduce adaptive multilevel splitting (AMS) as the example multilevel splitting algorithm. We call the maximum score used by AMS \cite{Cerou2007,Brehier2016} the severity of a trajectory,
\begingroup\resmathspacing
\begin{equation}
    \theta^*(X)=\max_{t\in\mathcal{T}}\theta(t,X_{[0,t]}).
    \label{eq:ams-severity}
\end{equation}
\endgroup
Following \citeA{Brehier2016} (Eq.~29), we retain retired trajectories to assemble an unbiased estimate for arbitrary observables $f$.
\begin{figure}[tbp]
\begin{respseudocode}[label=alg:prototype-ms]{AMS: splitting at adaptive levels}
\textbf{Inputs}\quad Target level $a$, killing fraction $\kappa\in(0,1)$, initial ensemble size $N\geq2$, and computational budget $M_\text{max}\geq N$.
\tcblower
\begin{ressteps}
    \item \textbf{Initialize.} Draw $N$ initial states from the distribution $\mu_0$, initialize all weights $w_i=1/N$ and all activities $A_i=1$ (Boolean flags marking trajectories that might later spawn offspring). Independently simulate each $X^i$ from time 0 through $T$. Set the total trajectory count to $M=N$.
    \item \textbf{Repeat while $M<M_{\max}$.}
    \begin{ressteps}
        \item \textbf{Select.} Set $\ell$ to the $k$th smallest severity among the $N$ active trajectories, where $k=\max(1,\lfloor\kappa N\rfloor)$. Mark for retirement the less-severe active trajectories $D=\{i:\ A_i=1\text{ and }\theta^*(X^i)\leq\ell\}$. The remaining $N-|D|$ active trajectories are the survivors.
        \item \textbf{Terminate} if $|D|=N$ (extinction) or $\ell\geq a$ (success), and GOTO 3.
        \item \textbf{Branch and reweight.} To replace each retired index $i\in D$, independently draw a parent index $j$ uniformly from the survivors. Copy the history of survivor $X^j$ through the first grid time $t$ for which $\theta(t,X^j_{[0,t]})>\ell$. Apply a small independent  perturbation to the offspring's restart state (if the model is deterministic) or the offspring's random number generator (if the model is stochastic) so that the offspring can diverge from its parent. Simulate the offspring through $T$. After generating all $|D|$ new members, assign each survivor and new member a weight $(1-|D|/N)w$, where $w$ is the common active weight before branching. Retired trajectories keep their weights.
        \item \textbf{Increment} the cost to $M\leftarrow M+|D|$.
    \end{ressteps}
    \item \textbf{Return} the estimated expectation of any observable $f$ as
    \[
        \mathbb{E}[f(X)]\approx\sum_{i=1}^Mw_if(X^i).
    \]
\end{ressteps}
\end{respseudocode}
\end{figure}
To estimate the exceedance probability $\mathbb{P}(\theta^*(X)>a)$ we choose $f(X)=\mathbf{1}_{\{\theta^*(X)>a\}}$, which sets the contribution of retired trajectories to zero. As in QDMC, AMS is invariant to strictly increasing transformations of the score (assuming that the same transformation is applied to $a$). Trying-Early AMS (TEAMS) extends AMS by starting each descendant a prescribed time before its parent's first crossing of the current adaptive level $\ell$ \cite{Finkel2024,finkel2026rare}. This gives the descendant more time to diverge from its parent, in hopes of increasing sample diversity, but also it puts the child at risk of failing to clear the threshold. Only successful children (whose maximum score exceeds $\ell$) can join the active ensemble as replacements for retired trajectories.

In the AMS example above, the ensemble determines each successive splitting level. A simpler construction is useful when DS produces too few exceedances of the target level $a$ (or when we don't even know a good choice for $a$), but enough exceedances of some lower level $b$ to estimate their frequency. In that case, we can  prescribe $b$ as a reference level and use branching to estimate the fraction of trajectories exceeding $b$ that also exceed higher levels $a$. Since every trajectory that exceeds $a$ also exceeds $b$,
\[
    \mathbb{P}(\theta^*>a)
   =\mathbb{P}(\theta^*>b)\,\mathbb{P}(\theta^*>a\mid\theta^*>b).
\]
The first factor can be estimated by the fraction of DS trajectories that exceed $b$. To estimate the conditional probability, one draws uniformly from conditions crossing $b$, launches perturbed ensembles, and counts the fraction of perturbed trajectories that exceed $a$.
Forward flux sampling (FFS) uses this construction at successive interfaces \cite{Allen2005} to generate transition trajectories between two given subsets of state space. 
Ensemble boosting (EB) selects parent events that exceed the prescribed level $b$ in DS and launches descendants at a prescribed time before the parent peak. As in TEAMS, early branching means that a descendant can miss the level its parent exceeded. \citeA{BloinWibe2025} and \citeA{Finkel2026boosting} account for such descendants when estimating  $\mathbb{P}(\theta^*>a\mid\theta^*>b)$.

\section{Review of RES in Weather and Climate Applications}
\label{sec:weather_climate}

In this section we will explain how RES algorithms have been applied in weather and climate. Our focus will be on models of at least intermediate complexity and we will pay particular attention to practical implementation and modifications that the applications necessitated. 

The computational speed-up achieved by an RES method is an important statistic since it is the reason to implement RES in the first place. The papers discussed in this section report it in three different ways: (1) the reach of the algorithm, or the ratio of the maximum return period the algorithm can estimate to the maximum return period that can be estimated from DS or a control run at the same computational expense, (2) sample production, or the ratio of the number of samples the algorithm produces beyond a given return period to the number that DS or a control run produces at the same computational expense, and (3) variance reduction, or the ratio of the computation necessary for DS or a control run to achieve the same variance in return period or probability estimate as the RES algorithm. The reach metric tends to produce the largest reported speed-ups, but also has a large variance among independent realizations of RES ensembles because it relies on the most extreme (lowest weight) ensemble member. Moreover, it is the hardest to confirm that the probability or return period is actually accurate, since doing so would require the longest control run or largest DS ensemble. The DS variance scales inversely with the number of events observed (Eq.~(\ref{eq:ds-sigma})).  With RES, however, many of the samples produced at the target time have a shared ancestry (derive from the same initial particle or walker), and therefore do not reduce the variance as much as they would in DS. Speed-up estimates based on samples produced by RES will therefore tend to be larger than those based on variance reduction. Additionally, it is important to note that RES speed-ups tend to increase with the rareness of the event for well-tuned schemes. This is because DS relative variance scales as $\sim \frac{1}{p_e}$ (Eq.~(\ref{eq:ds-number-scaling})), whereas for well-tuned splitting schemes the relative variance can scale exponentially better as $\sim \log\left( \frac{1}{p_e} \right)$ \cite{cerou2006,Glasserman1999,CerouDelMoralGuyader2011,DeanDupuis2009}. Finally, implementation and tuning of a DMC scheme can significantly affect the speed-up achieved.

\subsection{Splitting at Time}

The first major application of DMC in weather and climate was to 90-day heat waves in Europe \cite{Ragone2018}. They used the GCM PlaSim run at T42 spectral horizontal resolution ($\sim2.8^\circ \times \sim2.8^\circ$) and 10 vertical levels without a diurnal or seasonal cycle, forced by perpetual July 16 boundary conditions. \citeA{Ragone2018} used simple persistence as the score function, which means that simulations in which the integrated European surface temperature was high on the resampling date were preferentially split, which they referred to as the GKLT algorithm \cite{GiardinaKurchanPeliti2006,tailleur2007probing,lecomte2007numerical}. They used an 8 day interval between resampling dates and performed 16 resamplings. To split copies they added small perturbations to the coefficients of the spherical harmonics of the logarithm of the surface pressure in the spectral dynamical core. \citeA{Ragone2018} found that extreme European 90-day heat waves are associated with a wavenumber 3 pattern in the jet stream accompanied by warming over North America and southeastern Asia as well as cooling over Russia and Greenland. They estimated a speed-up of a factor $\sim$$10^3$ based on reach (DMC estimated return periods of $10^6-10^7$ years from $10^3$ years of simulation) and a similar speed-up can be inferred for sample production (hundreds of events exceeding 2K excursions produced by a DMC ensemble comprising 182 years of computation compared with only one sample produced by a control run of length $10^3$ years).

Shortly afterward, \citeA{Webber2019} applied quantile-DMC (QDMC), which they designed to require less parameter tuning than standard DMC, to the intensification of tropical cyclones in the high-resolution ARW weather model. They used nested domains, each with 40 vertical levels, where the inner two domains track the tropical cyclone path: a 468~km~$\times$~468~km inner domain with 2~km horizontal resolution, a 1404~km~$\times$~1404~km middle domain with 6~km horizontal resolution, and a 5382~km~$\times$~5382~km outer domain with 18~km horizontal resolution. The domains were centered on the North Atlantic and the historical hurricanes (tropical cyclones) Earl and Joaquin were studied. They resampled using persistence as the score function: the minimum surface pressure of a tropical cyclone at the time of resampling was used as a proxy of its minimum surface pressure at the future target time. Resampling was performed at the time of expected minimum surface pressure and 12, 24, and 48 hours before this. For each storm they performed 100-member DS and QDMC ensembles of possible trajectories, sampled via the stochastic sub-gridscale scheme package (so no external perturbations had to be added). QDMC was successful at sampling more intense tropical cyclones, producing 3 Category 5 samples for Earl against 0 from DS, and 22 Category 5 samples for Joaquin versus 4 from DS. QDMC achieved probabilities of $\sim$$10^{-3}$ compared to a minimum probability of $10^{-2}$ for DS for a speed-up of a factor of 10 based on reach. They estimated a speed-up of 2-10 using variance reduction. \citeA{Ragone2018} may have achieved a speed-up of roughly two orders of magnitude larger than \citeA{Webber2019} primarily because their target probability was $10^{-6}$ instead of $10^{-3}$. 

\begin{figure}
\centering
\noindent\includegraphics[width=0.85\linewidth]{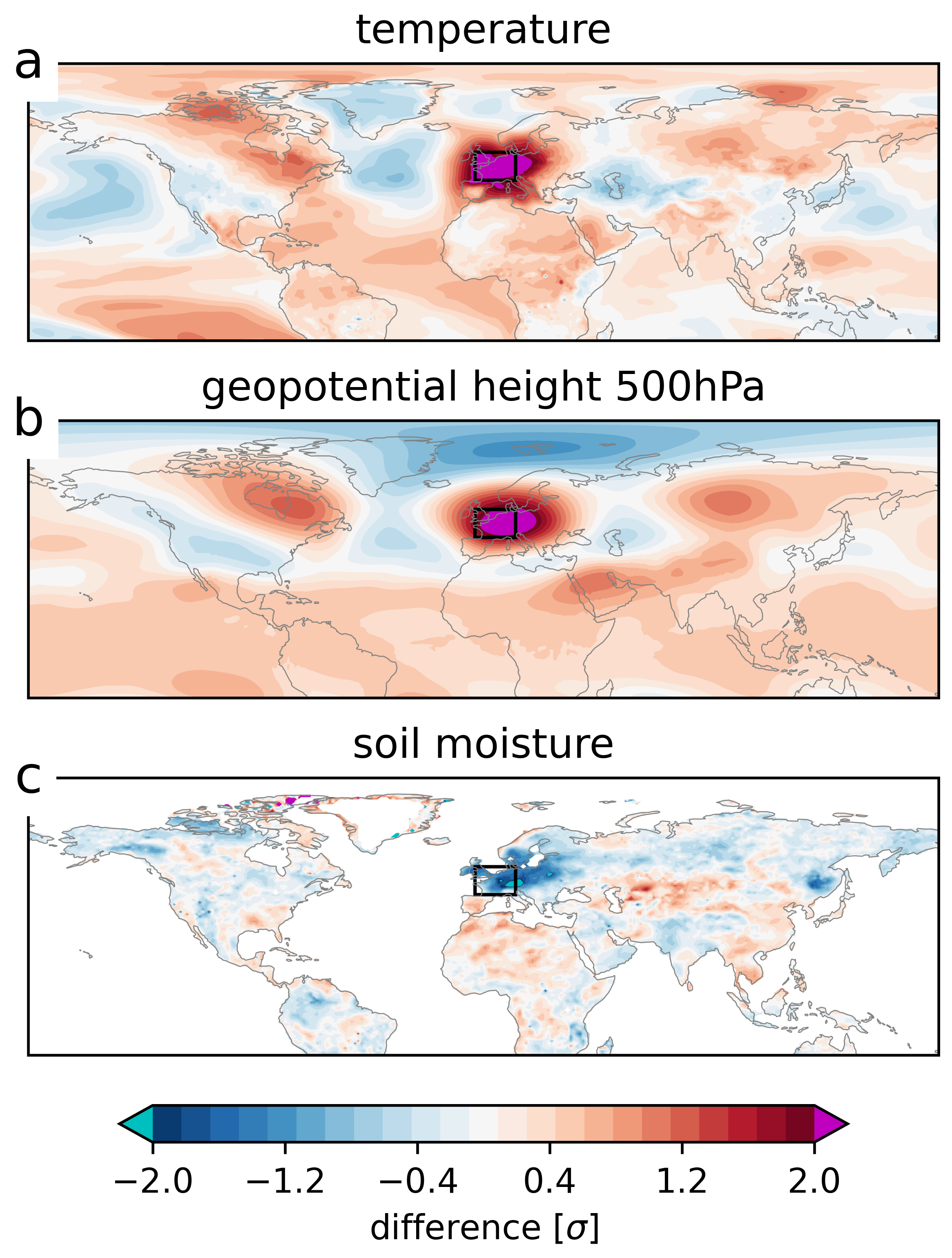}
\caption{Standardized anomalies associated with once-per-century hot summers in western Europe obtained by applying the GKLT variant of DMC to the coupled ocean-atmosphere GCM CESM2 in the modern climate:  temperature (a), geopotential height at 500 hPa (b), and soil moisture (c). Once-per-century hot summers are associated with a wavenumber 3 pattern in the jet stream with high pressure and dry conditions over Europe. Adapted from \citeA{pfleiderer2026heat} under a CC BY 4.0 license. }
\label{fig:pfleiderer2026heat}
\end{figure}

In the wake of this early work, DMC has been applied more broadly to temperature extremes using persistence as the score function. \citeA{carney2020analysis} compared DMC with EVT for studying 8-day-long European heatwaves in PlaSim. They ran PlaSim at $5.625^\circ \times 5.625^\circ$ horizontal resolution with 5 vertical levels with constant July 1st boundary conditions and no diurnal or annual cycle. Using persistence as a score function and comparing against a 400-year control run, they found that DMC systematically underpredicts the probability of events at long return periods and that EVT performs better. \citeA{Ragone2021} extended the work of \citeA{Ragone2018} using the land and atmospheric components of the more sophisticated GCM CESM1.2.2, including both diurnal and seasonal cycles, and focusing on hot 90-day summers in both France and Scandinavia. They did not give the resolution in the paper, but a typical CESM1.2.2 resolution would be much higher than PlaSim, such as $0.9^\circ \times 1.25^\circ$ in latitude and longitude with 26 vertical levels. Broadly, \citeA{Ragone2021} found similar results and report a similar speed-up as \citeA{Ragone2018}. \citeA{LePriol2024} used the PlaSim modeling framework of \citeA{Ragone2018}, but with a seasonal cycle, and applied it to hot 90-day seasons in South Asia. They had similar success at producing physically plausible extreme heat waves at similar speed-ups. In contrast with \citeA{carney2020analysis}, they found that DMC provided more accurate estimates and smaller error bars than EVT. This difference is probably because persistence works better as the score function for 90-day temperature extremes than for 8-day ones. \citeA{Noyelle2025} applied a similar methodology to the land and atmospheric components of the GCM IPSL-CM6 under present conditions and two climate change forcing scenarios. The model has $2.5^\circ \times 1.27^\circ$ horizontal resolution in longitude and latitude with 79 vertical levels. They were able to extend the reach of return periods by two orders of magnitude, from about $10^3$ to $10^5$ years, and used additional samples generated to increase statistical robustness on dynamical analysis on events with a return period of $10^2$ years. \citeA{pfleiderer2026heat} applied DMC to hot summers in western Europe in the coupled ocean-atmosphere GCM CESM2 ($1^\circ$ horizontal resolution, 32 vertical levels) using persistence as the score function. They generated large numbers of once-per-century events for both current and pre-industrial climates. They found the long-lasting heatwaves are enhanced in the current climate, primarily due to drier soil (Fig.~\ref{fig:pfleiderer2026heat}).

DMC has been shown to be effective for other applications as well. \citeA{Wouters2023} applied DMC to the winter-integrated precipitation over Europe in PlaSim run with a seasonal cycle. They were able to produce extreme winter-integrated precipitation statistics at a speed-up of about 60 based on variance reduction. They found that extreme seasonal precipitation was associated with increased westerlies, a reduction in the tilt of the storm track, and increased moisture transport. \citeA{Sauer2024} applied DMC to years with extreme decreases in Arctic sea ice averaged over an extended summer defined to range from February to September with the CO$_2$ held constant at the pre-industrial level. They used an intermediate complexity coupled GCM with a 
PlaSim atmosphere (T21 spectral horizontal resolution ($5.625^\circ \times 5.625^\circ$) and 10 vertical levels), LSG dynamic ocean ($2.5^\circ \times 5^\circ$ in latitude and longitude with 22 vertical levels), and thermodynamic sea ice. They drew initial conditions for each member of the RES ensemble from different years in a long control simulation, so that their probability estimates were unconditioned on initial conditions. They identified a clear physical mechanism for summers with large negative Arctic sea ice anomalies:  they tend to start with low sea ice volume in the winter, have a warm and moist atmosphere between February and June that leads to increased ice heating via longwave and sensible heat fluxes, and finally the melting this causes is amplified by the ice-albedo feedback throughout the summer. They estimated a speed-up of two to three orders of magnitude based on reach. \citeA{Sauer2025} performed similar simulations with similar results to those of \citeA{Sauer2024} using the same modeling framework, but started ensembles of simulations from four specific initial conditions, so that they produced probability estimates conditioned on these initial conditions. \citeA{Mascolo2025b} applied DMC to CESM1.2.2 run in the same configuration as \citeA{Ragone2021}, and compared results with the same thousand-year control run. Their application was extreme double jet states of the atmosphere over Eurasia, which are associated with a wave-3 geopotential height pattern and high surface temperatures in northern Canada, Scandinavia, and eastern Russia.  Their index of the double jet was the difference in upper-tropospheric zonal wind averaged over two boxes displaced latitudinally and spanning Eurasia averaged in time over the summer. A particularly interesting finding from their analysis is that extreme double jets with a 1000-year return period, which are not well-characterized by the control run, have a similar pattern to those with a 100-year return period, but with a larger amplitude. They estimated a speed-up of about two orders of magnitude based on reach.

\citeA{Cini2024} applied DMC to AMOC weakening in the intermediate complexity coupled climate model PlaSim-LSG run at a fixed CO$_2$ of 354~ppm. The atmosphere had T21 spectral horizontal resolution ($\approx5.6^\circ \times \approx5.6^\circ$) with 10 vertical levels and the ocean had a horizontal resolution of $3.5^\circ$ with 22 vertical levels. They used the average value of the AMOC index (the maximum value of the meridional overturning stream-function between $46^\circ$N and $66^\circ$N) as the simulation evolves as the score function (persistence). They produced 10 DMC ensembles with 100 members each that were run for 125 years with a resampling every year. The splitting scheme and form of model perturbations they used were the same as \citeA{Ragone2018}. They were able to produce many trajectories in which the AMOC weakened much more than it ever did in a 2,000-year control simulation and studied them to understand the physical mechanisms that lead to AMOC weakening and the broader climate response that results. They did not use the DMC weights to estimate the probability of these trajectories or quantify numerical speed-up. 

All of the work discussed thus far in this section used simple persistence as a score function. This tends to work best for slowly developing events (relative to the resampling interval) and events defined by a long time average. It may work much less well for rapid onset events and events that can take diverse pathways to the extreme of interest, especially those that can temporarily deintensify before reversing and reaching the extreme.  \citeA{Abbot2021Mercury} provided an example of this for the somewhat related problem of the destabilization of Mercury's orbit in N-body solar system simulations. They built a score function by pruning physically motivated guesses of possible predictors of a future Mercury instability event using LASSO logistic regression against 12 Mercury instability events from a $\sim$1000-member ensemble run for 5 billion years. This allowed QDMC to estimate the probability of a Mercury instability event in the next 2 billion years as $\sim 10^{-4}$ at a speed-up of a factor of 10-100 based on variance reduction. This method has significant drawbacks, however: it required sufficient physical knowledge to propose relevant predictors and $\sim$10 instances of the events of interest, generated either with a DS ensemble or DMC using a preliminary score function, neither of which may be available in many applications. 

\begin{figure*}[t]
\centering
\noindent\includegraphics[width=0.7\textwidth]{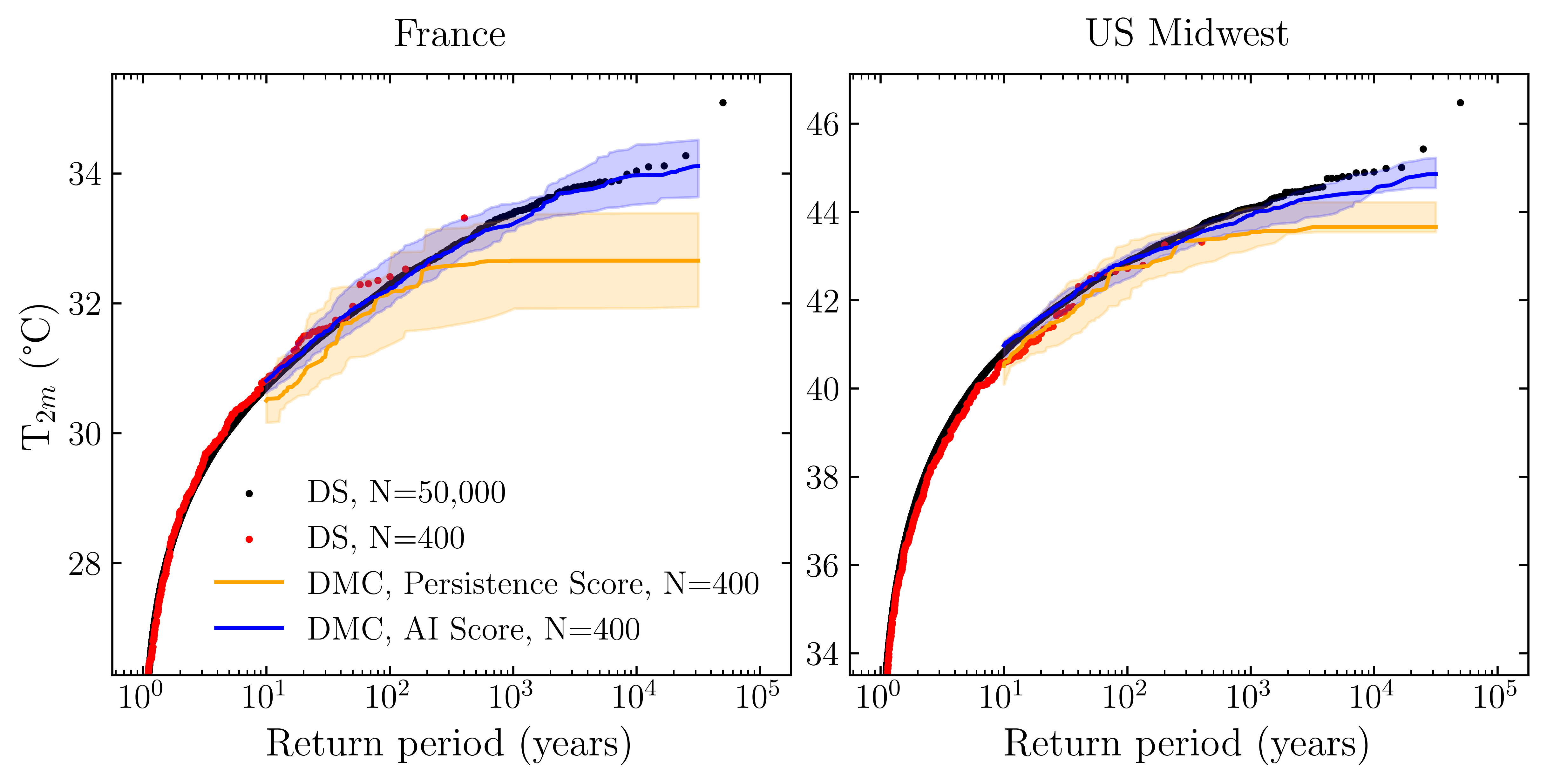}
\caption{Return period curves for 7-day heatwaves in the GCM PlaSim over France (left) and the US Midwest (right) constructed from a 50,000-member DS ensemble (black), a 400-member DMC ensemble (red), a 400-member DMC ensemble with persistence as a score function (orange), and a 400-member DMC ensemble with an ensemble of AI emulations of PlaSim as the score function (blue). Adapted from \citeA{lancelin2026ai} under a CC BY 4.0 license. }
\label{fig:lancelin2026ai1}
\end{figure*}

\begin{figure*}[t]
\centering
\noindent\includegraphics[width=0.88\textwidth]{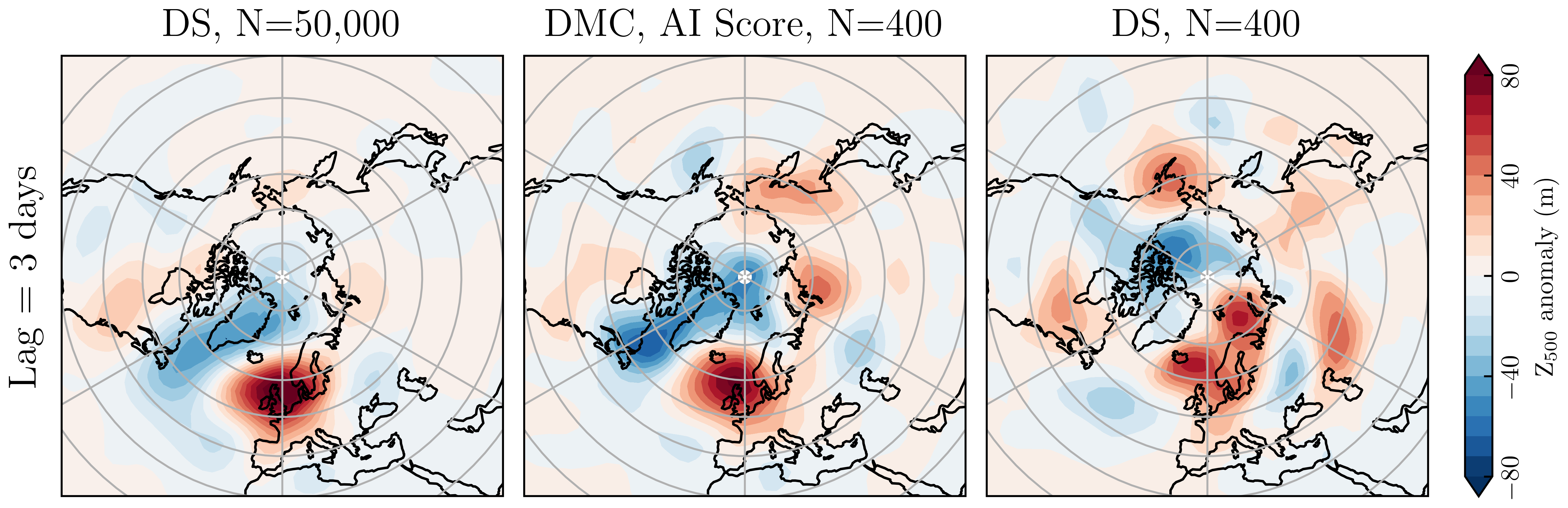}
\caption{Composite maps of Z$_{500}$ (mid-tropospheric geopotential) anomalies three days preceding the start of three-day-long heatwaves with return periods exceeding 100 years in France in the GCM PlaSim obtained via: a 50,000-member DS ensemble (left), a 400-member DMC ensemble with an ensemble of AI emulations of PlaSim as the score function (middle), and a 400-member DMC ensemble (right).  Additional samples produced by DMC generate a less noisy pattern that matches the 50,000-member DS ensemble better than the 400-member DMC ensemble does. Adapted from \citeA{lancelin2026ai} under a CC BY 4.0 license. }
\label{fig:lancelin2026ai2}
\end{figure*}

In exciting recent work \citeA{lancelin2026ai} used DMC with a score function based on an autoregressive AI emulator trained on a small amount of data that did not include the rare event of interest. They studied week-long heat waves over a 3 grid box by 3 grid box target region using PlaSim run at T42 spectral horizontal resolution ($\sim2.8^\circ \times \sim2.8^\circ$) with 10 vertical levels and annually repeating boundary conditions such as sea surface temperature and sea ice concentration. They used 3 resamplings at an interval of 5 days. \citeA{lancelin2026ai} performed a 50,000-member DS ensemble to compare statistics against. Whereas persistence was an effective score function for 90-day-long heat waves \cite{Ragone2018}, they found that it misses pathways to week-long heat waves and therefore significantly underestimates the probability (overestimates the return period) of events rarer than once per century (Fig.~\ref{fig:lancelin2026ai1}). They trained an autoregressive AI emulator on 100 years of training data and found that a DS ensemble produced with it yields inaccurate return periods on all timescales. They then drove DMC using an ensemble of this AI emulator to generate a score function: at each resampling time an ensemble of the emulator was run all the way to the end of the simulation horizon starting from each PlaSim simulation in the DMC ensemble, and the emulator ensemble-mean surface temperature averaged over the target region over the final week was used as the score function. This is possible due to the numerical efficiency of AI emulators, which are often $10^4$ times faster than GCMs. Even though the emulator could not accurately estimate the rates of rare heat waves, it ordered PlaSim simulations well enough to produce an effective score function such that a 400-member DMC ensemble yielded accurate return periods as compared to the 50,000-member DS ensemble in the entire range of return periods it was possible to estimate from it (Fig.~\ref{fig:lancelin2026ai1}). This implies a speed up based on reach of about 100. For return periods of $10^4$ years, DMC produced a speed up of about 100-300 based on sample production and from about 10 (US Midwest) to about 100 (France) based on variance reduction. DMC outperformed EVT by reducing the uncertainty by a factor of four and producing samples that could be studied for physical mechanisms (Fig.~\ref{fig:lancelin2026ai2}). Two important points to note are that: (1) the AI emulator was trained on only 100 years of data to autoregressively advance the state of the entire atmosphere, with no reference to the event of interest and (2) it could not produce accurate return period curves itself. This success suggests that emulators of systems trained with small amounts of training data may allow the construction of effective score functions for DMC with computationally expensive physics models.

\subsection{Splitting by Level}

\citeA{Gessner2021} introduced a technique they called ``ensemble boosting'' to study extreme events in complex and numerically expensive climate models via the storyline approach \cite{Shepherd2018}, which attempts to identify physical scenarios leading to the event of interest without characterizing their probability. They first performed a long climate simulation in the coupled ocean-atmosphere GCM CESM1.2 and identified rare events of interest, in their case extremes of the 7-day running mean maximum 2-m temperature anomaly. They then launched 50-member ensembles of simulations from this trajectory at lead times of 7 to 19 days before the peak anomaly to try to generate even more extreme peaks. The perturbation method was to add random numbers to the atmospheric temperature with a magnitude of round-off error ($10^{-14}$ K). Ensemble boosting in this way is similar to the first branching of multilevel splitting, but they did not iterate or track weights to infer probabilities. An important result that will be relevant below is that at short lead times they found little deviation from the parent trajectory and at long lead times (more than 16 days) many members of the ensemble deviated from the extreme anomaly and lost the event of interest. A success of the effort was that they were able to generate anomalies up to 3.7~K higher than the reference simulation using this method.

\citeA{Fischer2023} applied ensemble boosting to 5-day average daily-maximum surface temperature anomalies in the coupled ocean-atmosphere GCM CESM2. They studied the Pacific Northwest, Greater Chicago, and Paris regions. Perturbations to the specific humidity on the order of $10^{-13}$ were applied 5--21 days before peak anomalies from a reference simulation to generate boosted ensembles. The ensembles typically had 100 members and in a few cases had 500. In two cases they performed an additional ensemble boost on the most extreme member of the original boosted ensemble. They found an event-dependent optimal lead time of $\approx$12 days, with similar behavior to \citeA{Gessner2021} at short and long lead times. With this ensemble boosting method they were able to generate plausible storylines of heatwaves more intense than ever observed historically in all three regions. 

\begin{figure}
\centering
\noindent\includegraphics[width=\linewidth]{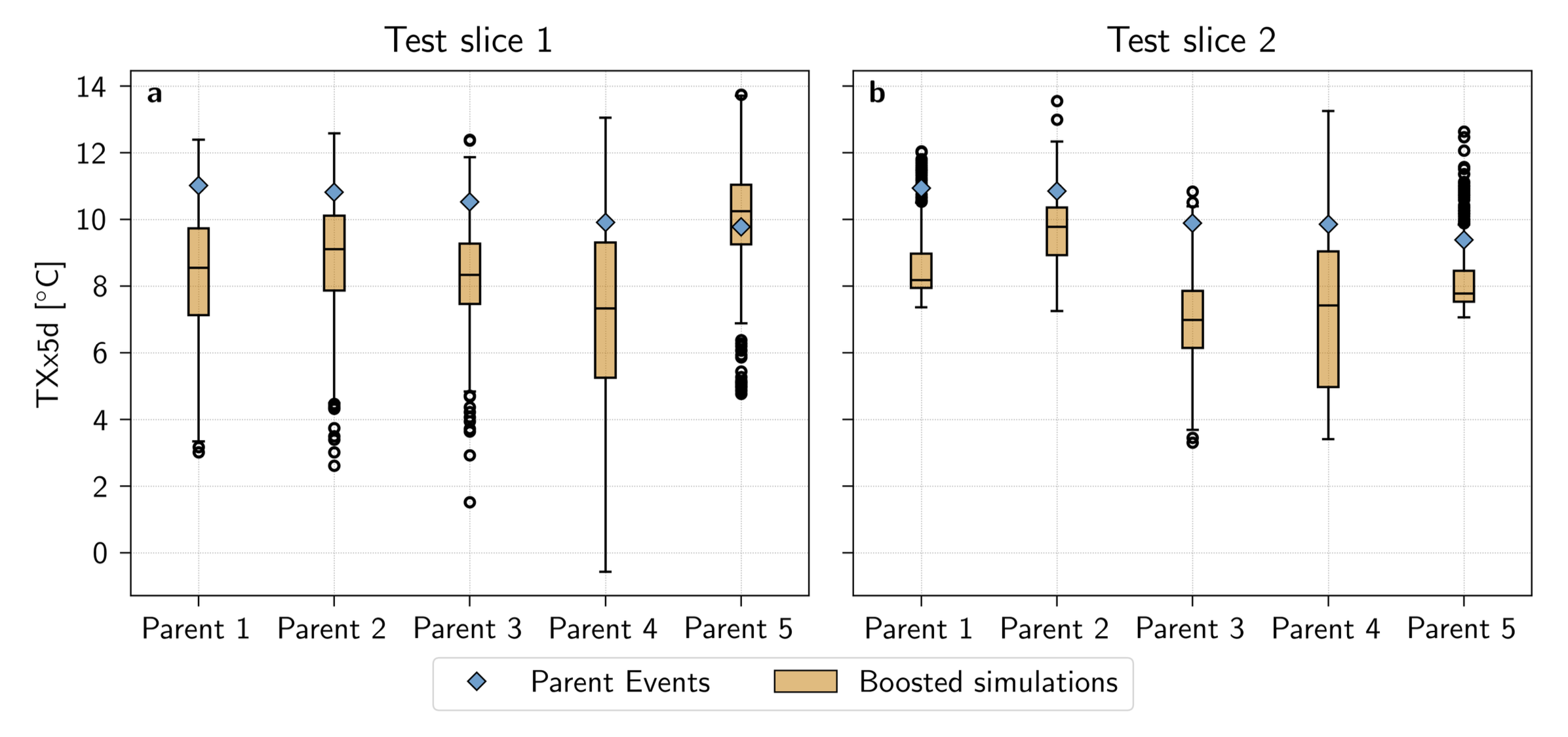}
\caption{Boosted simulations (box and whiskers) vs their parents (blue diamond) for 5-day heatwaves in the Pacific Northwest (TXx5d) obtained by applying Ensemble Boosting to the GCM CESM2. Two segments (slices) taken from a long simulation are shown. The boosted simulations show a large spread and only a minority exceed their parent in TXx5d. Reproduced from \citeA{BloinWibe2025} under a CC BY 4.0 license.}
\label{fig:BloinWibe2025}
\end{figure}

\citeA{BloinWibe2025} extended ensemble boosting by providing a method to calculate event probabilities from the boosted ensembles. To do this they estimated the unconditional probabilities of boosted simulations by combining the unconditional probabilities of parent events (each of which have peaks exceeding a selected reference anomaly) from the reference simulation with the conditional probability of boosted simulations relative to the fraction of members exceeding the parent-selection threshold (Fig.~\ref{fig:BloinWibe2025}). This method is similar to multilevel splitting with one splitting level and a splitting ``lead time'' \cite{Finkel2024}. They considered the same heatwave statistic as \citeA{Fischer2023} in the same climate model (CESM2) for the same Pacific Northwest region. They built their boosted ensembles using the same type of perturbations to specific humidity as \citeA{Fischer2023} at lead times from 7 to 18 days, spaced in 1-day intervals, with 100 members each. In test simulations compared with a 4,000 year preindustrial control they found that their method is accurate and provides a 6 times computational savings. Using this method they estimated the return period of the famous 2021 Pacific Northwest heatwave as $\sim$2500 years. A limitation of their method is that they did not present a rigorous way to determine which lead times to include in the probability estimate. Instead they empirically selected lead times at which the ensemble members separated from each other and were not too constrained by the parent simulation, but still had enough members that exceeded the reference temperature anomaly used to select parents. \citeA{roemer2026assessing} applied this method to heat waves in Western Europe using CESM2. They were able to produce historically unprecedented heatwaves, estimate their return period, and interrogate the physical mechanisms causing them at a speed up of about a factor of 4 based on reach. 

\citeA{finkel2026rare} applied Trying Early AMS (TEAMS) \cite{Finkel2024} to local extremes of precipitation (daily average) and temperature (instantaneous) in an idealized aquaplanet GCM based on the GFDL spectral model. TEAMS is designed for applications in which the event onset is quick compared with the system's divergence timescale. In such applications the time between when a trajectory crosses the AMS threshold and the target peak of the parent is too short for trajectories to diverge. In TEAMS trajectories are split earlier than the AMS threshold by a ``lead time'' that must be tuned for the application of interest. This requires that some trajectories whose peaks do not exceed the AMS threshold are thrown out and replaced by a copy of their parent. \citeA{finkel2026rare} ran the model at T21 horizontal resolution ($5.6^\circ \times 5.6^\circ$) with 6 vertical levels, with some additional simulations at T42 horizontal resolution ($2.8^\circ \times 2.8^\circ$) with 30 vertical levels. They added a stochastic parameterization scheme to the model so that splitting is done by changing the scheme's random seed. To get TEAMS to work in the GCM it was necessary to modify it: rejected trajectories were thrown out and cloning was continued until the desired number of successful children were found or a fixed computational budget was reached. They found that a lead time of about the time it takes the RMSE ensemble spread to reach $\frac{2}{3}$ of its saturation value was best for T21 resolution for both variables and worked well for T42 resolution. For both temperature and precipitation TEAMS produced accurate return periods relative to DS when pooled over multiple runs, although single runs had a large variance. They found that TEAMS extended the return period reach by a factor of 5--10 at the same computational cost. \citeA{Packman2025} applied TEAMS to extreme El Ni\~no events in the intermediate-complexity Zebiak-Cane \cite{zebiak1987model} model of ENSO. The model involves a steady-state linearized atmosphere coupled to a mixed-layer ocean at $2^\circ \times 5.625^\circ$ (latitude by longitude) horizontal resolution. They applied TEAMS with a block size of 25 years, 16 initial ancestors, and a lead time of 7.5 years. By averaging 50 TEAMS runs they were able to accurately reproduce the full return period curve and uncertainty of extreme El Ni\~no events, measured with the NINO3 index, from a 500,000 year control simulation using only 100,000 years of computation. This represents important preliminary work before TEAMS is applied to extreme El Ni\~no events in a coupled GCM. 

\citeA{Baars2021} applied Trajectory AMS (TAMS) \cite{Lestang2018,Castellana2019} to a two-dimensional (latitude-depth) AMOC model with 12,288 degrees of freedom that allows forward and reversed circulation stable states of the AMOC. TAMS is a version of AMS in which trajectories are integrated only for a fixed time window, instead of all the way back to the source state. They performed a Galerkin projection onto the 400 eigenvectors corresponding to the largest eigenvalues of the covariance matrix of the system linearized around the forward circulation state. This reduces the trajectory storage memory requirements by 97\%, which is important because TAMS requires that the trajectories be saved. The reduced-order model agreed with the full model in test AMS runs to within statistical uncertainty. At each value of the freshwater forcing they performed 100 TAMS experiments with 300 trajectories each and were able to estimate probabilities as low as $\sim 10^{-11}$. \citeA{cini2026assessing} proceeded to the intermediate complexity coupled climate model PlaSim-LSG in the same configuration as \citeA{Cini2024}, but under different future emissions scenarios. AMOC weakening was defined as a factor of two decrease in the AMOC index (the maximum value of the meridional overturning stream-function between $46^\circ$N and $66^\circ$N) and they used a linear function of this index as the score function. For each scenario they performed TAMS with 256 members and compared against a DS ensemble composed of the initial ensemble of TAMS, such that the minimum probability that could be estimated with DS is $4 \times 10^{-3}$. When the probability could be estimated from DS, TAMS produced similar probabilities and TAMS was able to estimate probabilities as small as $\approx 4 \times 10^{-5}$.

\begin{figure*}[t]
\centering
\begin{minipage}[c]{0.56\textwidth}
\includegraphics[width=\linewidth]{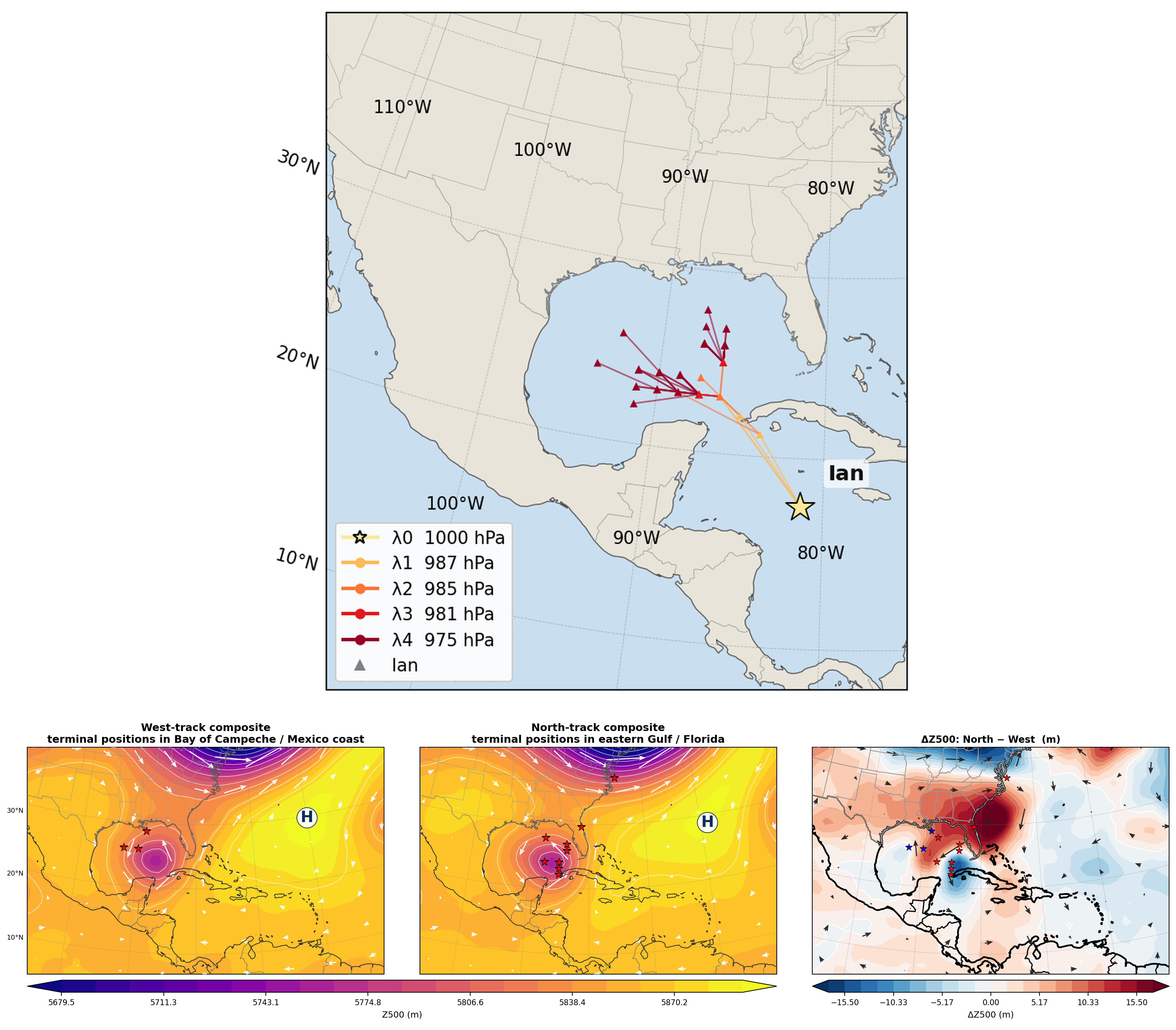}
\end{minipage}\hfill
\begin{minipage}[c]{0.405\textwidth}
\caption{FFS splitting tree (darker red indicates increasing intensity) for the historical hurricane Ian simulated in the machine learning weather emulator SDL-WXFormer (top). The method identifies two branches of intensification of the storm, a West track and a North track. The 500 hPa geopotential height and 500 hPa wind vector composites of the two tracks and their difference are shown at the bottom. Reproduced from \citeA{schreck2026conditional} under CC BY 4.0 license.}
\label{fig:schreck2026conditional}
\end{minipage}
\end{figure*}

Forward Flux Sampling (FFS) is a form of multilevel splitting \cite{allen2006simulating,hussain2020studying}. It is typically used in chemistry settings to estimate a reaction rate, or transition of the system from state A to state B. The flux across the first level (out of state A) and starting conditions for the first resampling are estimated from a control simulation, then the conditional probability of crossing each successive level before returning to state A (until state B is reached) is estimated using a multilevel splitting scheme, and the two are combined for a rate estimate. In this context the score function that orders the levels is often referred to as the order parameter. \citeA{HajiAkbari2017} applied FFS to molecular dynamics simulations to calculate the nucleation rate in a freestanding nanofilm of supercooled water, relevant to ice cloud formation in the atmosphere. They found that the freezing rate in a 4-nm film is $\sim$7 orders of magnitude higher than in bulk water. By analyzing which trajectories survived across the successive levels, they showed that ice nucleation initiates in the interior rather than near the surface of the film. They report requiring a total of $3.76 \times 10^{-4}$ s of model time in the FFS calculation, which required 7.5 million CPU-hours. They estimated a volumetric nucleation rate for the film of $\sim 10^{12.5}$~m$^{-3}$~s$^{-1}$.  Given that the film had 3,072 water molecules, which corresponds to a volume of $\sim 10^{-25}$~m$^{3}$, this implies a nucleation rate of $\sim 10^{-12.5}$~s$^{-1}$. The corresponding waiting time for a nucleation event is $\sim 10^{12.5}$~s, about $10^{16}$ times longer than FFS required ($\sim 10^{-3.5}$~s). The effectiveness of this method has led to additional related work that may ultimately help increase understanding of cloud microphysical processes \cite{Rosky2022,Zhao2023}.

\citeA{schreck2026conditional} applied FFS to the machine learning weather emulator SDL-WXFormer to calculate tropical cyclone genesis rates in the North Atlantic conditional on the background atmospheric state over the 2022 hurricane season (August 21 – October 8). They used the minimum mean sea-level pressure over the region as the order parameter and defined state A as 1008 hPa and state B as 975 hPa (additionally the storm must have a warm core and stay within the domain), with three intermediate pressure interfaces chosen to target a conditional probability of passing the next interface of $e^{-1}$ (Fig.~\ref{fig:schreck2026conditional}). SDL-WXFormer contains stochastic layers so that it was not necessary to apply perturbations at splittings. They found excellent agreement between their FFS probability estimates and estimates based only on simulations that crossed all interfaces and reached state B during the initial flux phase of FFS. FFS produced a computational speed-up of up to a factor of 140 based on variance reduction for initial conditions unfavorable to cyclogenesis (low probability). In addition to computational efficiency, FFS allowed them to better interrogate the physical mechanisms associated with the formation of tropical cyclones. In particular, the rate-limiting step (interface with lowest conditional probability) varied for different initial conditions, which they interpreted in terms of specific physical mechanisms such as the storm trajectory through physical space.

\begin{table*}[t]
\centering
\caption{Summary of DMC applications reviewed in Section 3.}
\label{tab:res-applications-dmc}
\begin{minipage}{\linewidth}
\linespread{1}\footnotesize
\setlength{\tabcolsep}{0.005\linewidth}
\renewcommand{\arraystretch}{1.12}
\begin{tabular}{@{}>{\raggedright\arraybackslash}p{.245\linewidth}>{\raggedright\arraybackslash}p{.09\linewidth}>{\raggedright\arraybackslash}p{.15\linewidth}>{\raggedright\arraybackslash}p{.245\linewidth}>{\raggedright\arraybackslash}p{.23\linewidth}@{}}
\hline
\textbf{Study} & \textbf{Method} & \textbf{Model} &
\textbf{Target event} & \textbf{Estimated speed-up} \\
\hline
\citeA{Ragone2018} & DMC & PlaSim & 90-day European heat waves & $\sim10^3$ (R),\enspace $\sim10^3$ (S)* \\
\citeA{Webber2019} & QDMC & ARW & Tropical cyclone intensification & 10 (R), 2--10 (V) \\
\citeA{carney2020analysis} & DMC & PlaSim & 8-day European heat waves & --- \\
\citeA{Ragone2021} & DMC & CESM1.2.2 & Hot summers in France and Scandinavia & $>100$ (S) \\
\citeA{Abbot2021Mercury} & QDMC & Solar system $N$-body model & Mercury orbital instability & 10--100 (V) \\
\citeA{Wouters2023} & DMC & PlaSim & Extreme European winter precipitation & $\sim60$ (V) \\
\citeA{Sauer2024} & DMC & PlaSim--LSG & Low Arctic sea ice area & $10^2$--$10^3$ (R),\enspace $>100$ (S) \\
\citeA{Cini2024} & DMC & PlaSim--LSG & AMOC weakening & --- \\
\citeA{LePriol2024} & DMC & PlaSim & 90-day South Asian heat waves & $\sim350$ (S)* \\
\citeA{Sauer2025} & DMC & PlaSim--LSG & Low Arctic sea ice area, fixed initial states & $\sim100$ (R),\enspace $>100$ (S) \\
\citeA{Mascolo2025b} & DMC & CESM1.2.2 & Persistent Eurasian double jets & $\sim100$ (R)* \\
\citeA{Noyelle2025} & DMC & IPSL-CM6 & Hot, dry, or anticyclonic summers in western Europe & 100 (R) \\
\citeA{lancelin2026ai} & DMC\newline (AI score) & PlaSim & 7-day heat waves in France and the US Midwest & 100 (R)*, 100--300 (S),\enspace 10--100 (V) \\
\citeA{pfleiderer2026heat} & DMC & CESM2 & Hot summers in western Europe & --- \\
\hline
\end{tabular}
\par\smallskip\raggedright
Speed-ups relative to direct simulation are based on reach (R), sample
production (S), or variance reduction (V), as defined in Section~3.
Inferred speedup factors are marked by an asterisk.
\end{minipage}
\end{table*}

\begin{table*}[t]
\centering
\caption{Summary of MS/EB applications reviewed in Section~3.}
\label{tab:res-applications-ms}
\begin{minipage}{\linewidth}
\linespread{1}\footnotesize
\setlength{\tabcolsep}{0.005\linewidth}
\renewcommand{\arraystretch}{1.12}
\begin{tabular}{@{}>{\raggedright\arraybackslash}p{.245\linewidth}>{\raggedright\arraybackslash}p{.09\linewidth}>{\raggedright\arraybackslash}p{.15\linewidth}>{\raggedright\arraybackslash}p{.245\linewidth}>{\raggedright\arraybackslash}p{.23\linewidth}@{}}
\hline
\textbf{Study} & \textbf{Method} & \textbf{Model} &
\textbf{Target event} & \textbf{Estimated speed-up} \\
\hline
\citeA{HajiAkbari2017} & FFS & Molecular dynamics & Ice nucleation in a water nanofilm & $10^{16}$(R)* \\
\citeA{Baars2021} & TAMS & Reduced 2-D ocean model & AMOC reversal & --- \\
\citeA{Gessner2021} & EB & CESM1.2 & 7-day heat waves & --- \\
\citeA{Fischer2023} & EB & CESM2 & 5-day heat waves & --- \\
\citeA{BloinWibe2025} & EB & CESM2 & 5-day Pacific Northwest heat waves & $\sim 6$ (V) \\
\citeA{Packman2025} & TEAMS & Zebiak--Cane & Extreme El Ni\~no events & $\sim5$ (V)* \\
\citeA{finkel2026rare} & TEAMS & GFDL-based aquaplanet & Local temperature and precipitation extremes & 5--10 (R) \\
\citeA{cini2026assessing} & TAMS & PlaSim--LSG & AMOC index below 9.4~Sv & --- \\
\citeA{schreck2026conditional} & FFS & SDL-WXFormer & North Atlantic tropical cyclone genesis & 3--140 (V) \\
\citeA{roemer2026assessing} & EB & CESM2 & Western European heat waves & $\sim 4$ (R)* \\
\hline
\end{tabular}
\par\smallskip\raggedright
Speed-ups relative to direct simulation are based on reach (R), sample
production (S), or variance reduction (V), as defined in Section~3. Inferred speedup factors are marked by an asterisk.
\end{minipage}
\end{table*}

\section{Exploration of RES Algorithms}

The technical aspects of RES algorithms can sometimes impede their adoption. Our aim in this section is to invite readers to participate both as users and developers of RES. We will demonstrate the essential algorithms on a simple system and then  present a public code base (\texttt{Resemble.jl}) with common scaffolding, which climate scientists can use directly for their own systems as well as extend the scaffolding to build new algorithms. RES methodology stands to gain from heuristic modifications that climate scientists might propose based on dynamical insight. Often heuristics are amenable to later ``rigorization'', and we feel that such collaboration may be easier with a common digital platform, along similar lines as formal verification systems used in the pure mathematics community. 

\label{sec:exploration}

\subsection{System for demonstration: one-dimensional wave turbulence in the Truncated Burgers-Hopf (TBH) equation}

We now introduce a dynamical system on which to demonstrate RES algorithms: the truncated Burgers-Hopf (TBH) dynamics, a spectral discretization of the inviscid Burgers equation which models idealized fluid flow in a one-dimensional domain:
\begin{align}
    &\partial_tu
    +(2\pi)u\partial_xu=0
    \label{eq:inviscid_burgers}\\
    &t\in\mathbb{R}, x\in[0,2\pi), 
    \text{ with periodic boundary conditions}, \nonumber
\end{align}
where the factor $2\pi$ arises from non-dimensionalizing $x\in[0,L)\mapsto x\in[0,2\pi)$. The TBH system refers to the spectral discretization of Eq. \ref{eq:inviscid_burgers}, $u=\sum_{k=-K}^K\widehat{u}_ke^{ikx}$, truncated to a maximum wavenumber which we set to $K=8$. The TBH system is Hamiltonian, with conserved second and third moments ($\int_0^{2\pi}u(x,t)^{\{2\text{ and }3\}}\,dx$), yet exhibits a statistical steady state with spatiotemporal chaos \cite{Majda2000remarkable}. We integrate the system by the pseudo-spectral method \cite{Orszag1971numerical,Orszag1972comparison}, so the explicit set of ODEs is 
\begin{align}
    \frac{d}{dt}\widehat{u}_k+2\pi\frac{ik}{2}\mathcal{F}\Big\{\Big(\mathcal{F}^{-1}[P_K\hat{u}](x)\Big)^2\Big\}_k
    &=0,
    \ \ \ \ k=-K,\hdots,K,
    \label{eq:tbh}
\end{align}
where $\mathcal{F}$ is the discrete Fourier transform and $P_K$ is a low-pass filter operator that zeros out Fourier modes past wavenumber $K$: $[P_K\hat u]_k=\widehat{u}_k\mathbf{1}\{k\leq K\}$. 
We integrate using the fourth-order Runge-Kutta (RK4) numerical scheme, with a timestep of $1/60$ and an output interval of $1/30$. For convenience's sake, we refer to one time unit as ``one day''.

\subsection{Direct Simulation (DS) of the TBH equation}

\begin{figure*}[t]
    \centering
    \includegraphics[width=0.75\textwidth,trim={0cm 5cm 0cm 0cm},clip]{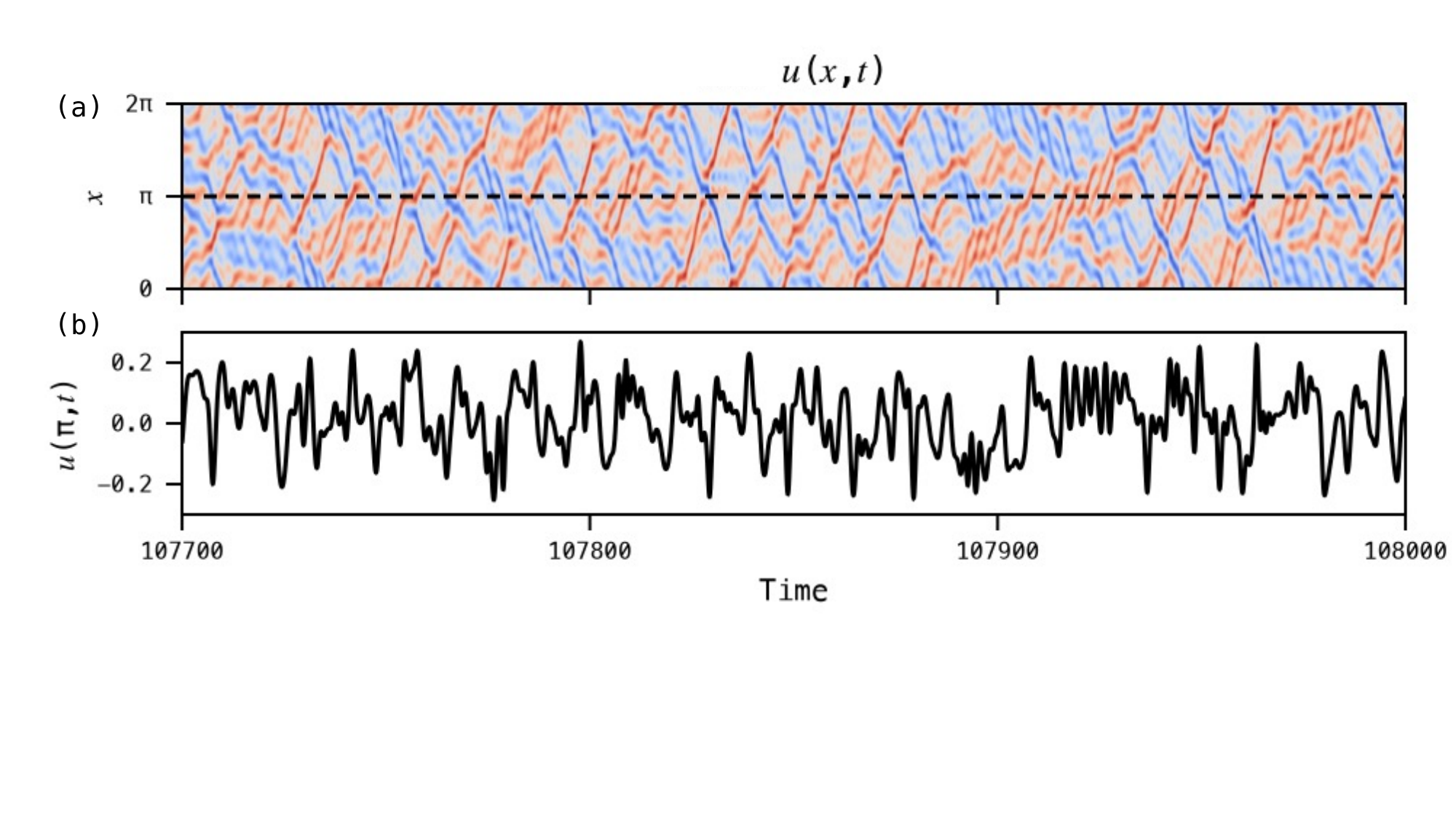}
    \caption{Hovm\"oller diagram of the Burgers equation (top). Red is positive velocity and blue is negative velocity. A timeseries showing the velocity evolving in time at the mid-channel $x=\pi$ (bottom), marked by a horizontal dashed line in the Hovm\"oller plot.}
    \label{fig:DS_hovmoller}
\end{figure*}

We integrated the TBH equation for 10800 days ($=300\text{ chunks}\times36\text{ days per chunk})$ following a spinup of 300 days, which is long enough to erase lingering effects of the initial conditions (random superpositions of wavenumbers 1 and 2).
Fig. \ref{fig:DS_hovmoller} displays a Hovm\"oller plot  of the velocity field $u(x,t)$, along with a time series of $u(\pi,t)$. The system exhibits coherent ``fronts'' traveling across the domain in both directions, interfering with each other by phase shifts but not decaying or annihilating. 

\begin{figure}
    \centering
    \includegraphics[width=0.99\linewidth,trim={0cm 0cm 7cm 0cm},clip]{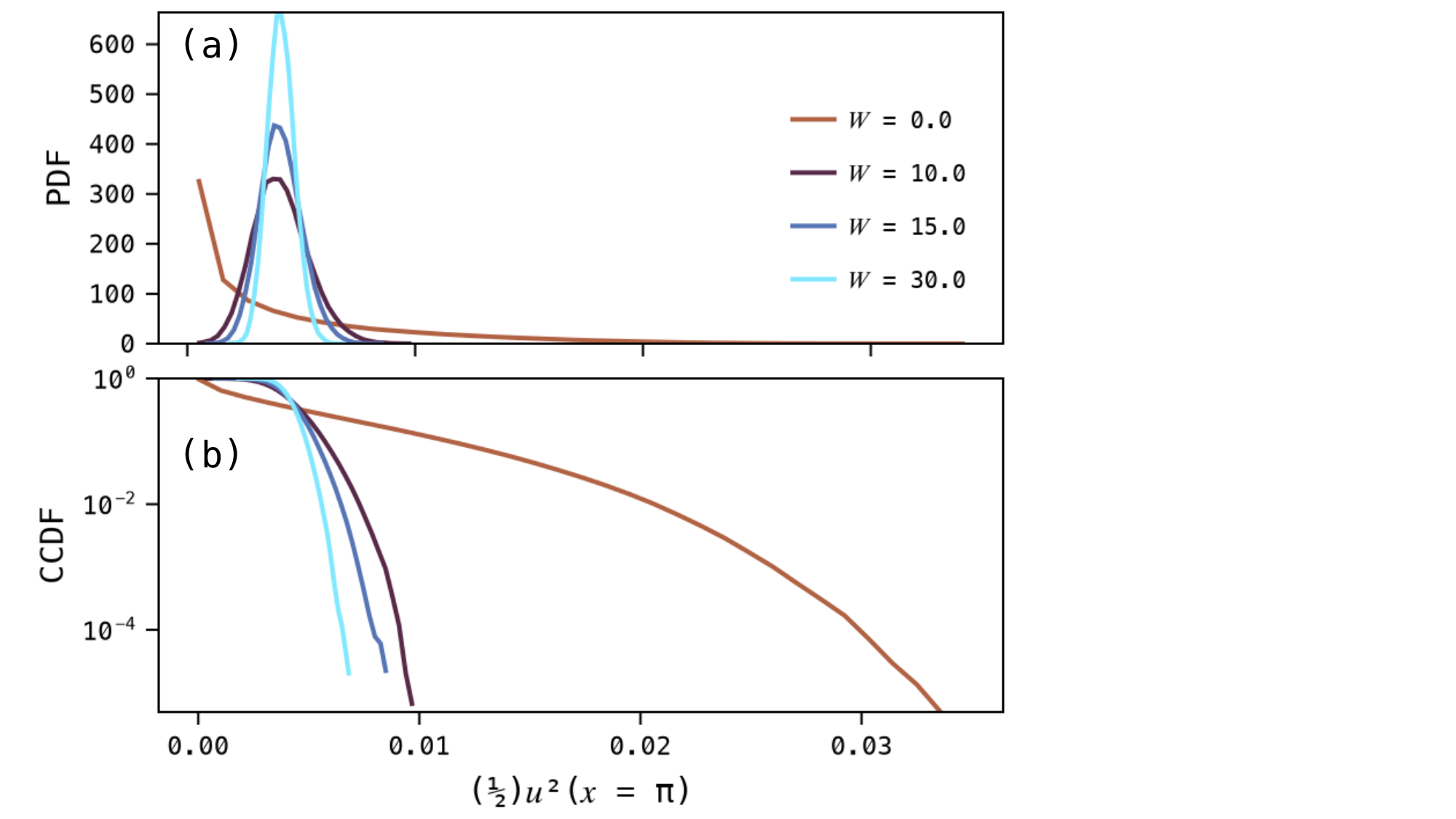}
    \caption{Stationary distributions of time-averages of the midchannel energy density in the TBH system, with averages taken over different timescales, $W$. The longer the time interval for averaging, the narrower and more Gaussian the stationary distribution is. }
    \label{fig:DS_steadystate}
\end{figure}

In weather and climate applications, scientists and stakeholders with diverse goals define extreme events in different ways, most often involving \emph{observable functions} derived from the native state variables. Precipitation, for example, depends on moisture supply, horizontal velocity, vertical velocity, and how rapidly air temperature decreases with altitude and induces condensation \cite{OGorman2015precipitation}. The choice of the observable function that defines the extreme event's severity can influence the event's characteristic timescales as much as physical parameters do, and we capture a simple version of this dependence in the TBH equation by constructing a family of severity functions that are averages over different time intervals of the midchannel energy density: $\rscr=\frac1W\int_{t-W}^t\frac12u^2(\pi,t')\,dt'$ if $W>0$, or if $W=0$ then simply the integrand at $t$. The symbol $\mathscr{R}$ generally denotes the rare event-relevant observable---a function of \emph{instantaneous state} $u(t)$---and the symbol $\rscr^*$ denotes some kind of \emph{reduction} of $\rscr$ over a whole trajectory to a single scalar, usually $\rscr^*=\int\rscr\,dt$ or $\rscr^*=\max_t\rscr$. Fig. \ref{fig:DS_steadystate} shows stationary distributions of various time-averages of midchannel energy density. As the central limit theorem would suggest, longer time averages have narrower and more Gaussian stationary distributions, which  will prove consequential for estimating extreme-event statistics with both EVT and RES.

\begin{figure}[t]
    \centering
    \includegraphics[width=\linewidth,trim={0cm 0cm 18cm 0cm},clip]{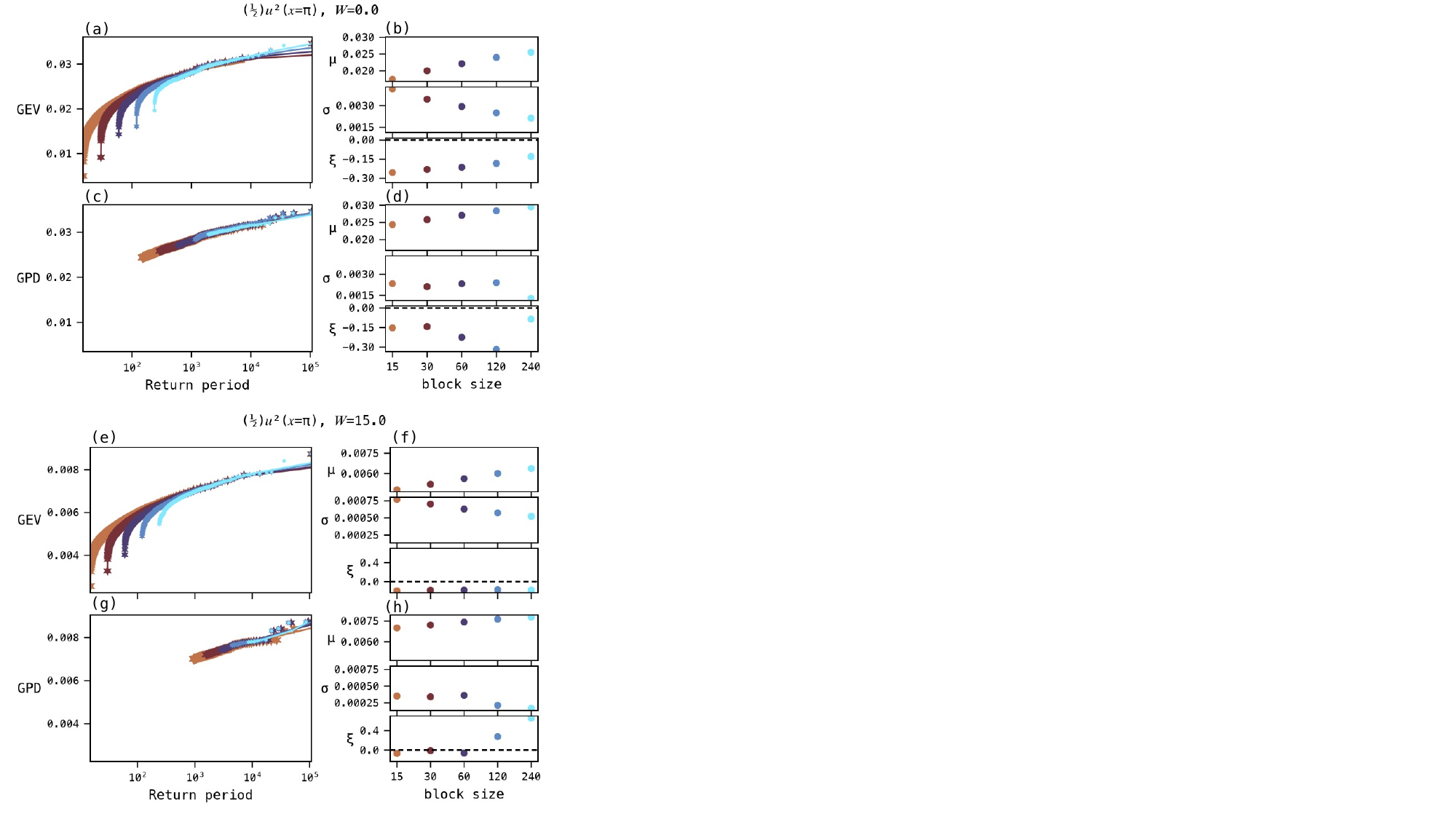}
    \caption{Return period plots and EVT fits for the instantaneous (top) and 15-day-averaged (bottom) midchannel energy density in the TBH equation. In each case we show both GEV fits with various block sizes and  GPD fits with varying thresholds, taken as the empirical quantile at level $1-1/$(block size). A particular pathology can be seen in both GPD fits, where the shape parameter $\xi$ changes erratically depending on the threshold, which determines how much the ``tail wags the dog''.  The mid-tail region appears exponential, whereas the  outermost tail becomes ``bumpy.'' The GEV and GPD fits are both hard-pressed to represent this behavior, as the beginning of the ``true'' EVT regime is hard to assess, even though it must appear eventually.}
    \label{fig:DS_tailstats}
\end{figure}

Fig. \ref{fig:DS_tailstats} shows return period plots for energy density in the TBH equation, as well as statistical parametric fits to the tail using both of the standard EVT families: generalized extreme value (GEV) distributions (a,b), and generalized Pareto (GP) distributions (c,d). The GEV fits come from the method of block maxima \cite{Coles2001}, in which the long DS timeseries (length $T_\text{DS}$) is divided into length-$T_\text{B}$ blocks and the block-wise maxima $\rscr^*$ of energy density $\rscr$ are collected. The Fisher-Tippett-Gnedenko theorem and its extensions underpinning EVT state that under mild regularity assumptions, as the block size and the number of blocks grow larger, the distribution of block maxima follow the asymptotic scaling behavior 
\begin{align}
    \mathbb{P}\bigg\{
    \frac{\rscr^*-b_n}{a_n}<z\bigg\}
    &\sim G(z;\mu,\sigma,\xi) \nonumber\\
    &=\exp\bigg\{
    -\bigg[1+\xi\bigg(\frac{z-\mu}{\sigma}\bigg)\bigg]
    _+^{-1/\xi}\bigg\},
\end{align}
where $(\cdot)_+=\max(0,\cdot)$, for some sequence of normalizing constants $(a_n>0,b_n)$ that essentially ``zoom in'' on the tail at the correct rate such that the stable distribution $G$ emerges. The theorem suggests the GEV is an appropriate parametric form to fit the tail of block maxima, with three parameters to fit: shape $\xi$, location $\mu$, and scale $\sigma$. While $\sigma$ is constrained positive, $\xi$ is not, and with negative $\xi$ the CDF will eventually reach 1, implying a bounded upper tail. 

A different, but equivalent, formulation of EVT comes from modeling exceedances of $\rscr^*$ over a high threshold $\mu$, which (under the same regularity assumptions as for GEV) asymptotically approach a generalized Pareto (GP) distribution
\begin{align}
    \mathbb{P}\{\rscr^*>r|\rscr^*>\mu\}\sim\bigg(1+\xi\frac{r-\mu}{\sigma}\bigg)_+^{-1/\xi},
\end{align}
where $\mu$ (user-prescribed) and $\sigma$ may differ from the GEV parameters, but $\xi$ is the same. 

We applied both analyses to the TBH system over a range of block sizes  $T_B\in\{15,30,60,120,240\}$ and corresponding thresholds $\mu$ given by the empirical $(1-1/T_B)$-level quantile of the timeseries, using the method of probability-weighted moments \cite{Hosking1985estimation} as implemented in the \texttt{Julia} package \texttt{Extremes.jl} (\url{https://github.com/jojal5/Extremes.jl}). After fitting EVT distributions, we converted the exceedance probabilities $\mathbb{P}\{\rscr^*>r\}$ to return periods $\tau(r)$ via $\tau(r)=T_B/\mathbb{P}\{\mathscr{R}^*>r\}$. One could also use the Poisson approximation of \citeA{Lestang2018}, but we don't here for simplicity's sake.  

In the case of GPD-fitted \emph{conditional} probabilities, the numerator $T_B$ is replaced by the mean separation time between \emph{clusters} of exceedances, where two cluster peaks are considered distinct if separated by at least $T_B$ consecutive time units. 

The shape parameter, $\xi$, can be erratic and sensitive to which part of the tail is within view (Fig. \ref{fig:DS_tailstats}). The GPD fits apparently suffer more than GEV fits in this example, most likely because they tend to focus less on the middle tail and more on the far tail, where the EVT assumptions are more valid but less data is available. This benchmark illustrates some success and limitations of EVT, which motivates the RES methods to be demonstrated next as a way to gain higher precision while also generating physical realizations (samples) of these tail events.

\subsection{A general RES framework and extensible software: \texttt{Resemble.jl}}
\label{sec:resemble}

To help encourage the adoption of RES techniques in weather and climate, we have created a public \texttt{Julia} code base, \texttt{Resemble.jl}, which provides common scaffolding for RES algorithms as well as for a broader class of ensemble-growing procedures that users can extend and apply directly to different dynamical systems. The principle is to abstract any algorithm of interest into a set of \emph{rules} for (i) initializing an ensemble of simulations, (ii) choosing which parent member to perturb next, (iii) applying the perturbation to generate a new child, and (iv) repeating until the ensemble reaches a termination criterion.

We demonstrate the basic operation of \texttt{Resemble.jl} by applying MS and DMC to the TBH equation, with differently configured target severities to showcase the algorithms' respective strengths. The severity function to be maximized is kinetic energy density, $\frac12u^2$, evaluated at a single spatial point $x=\pi$. MS is configured to sample high instantaneous spikes, but DMC is configured to sample large temporal averages over a time window $W=15$:
\begin{align}
    \mathscr{R}_\text{MS}(t,X(t))
    &=\frac12u^2(\pi,t); \nonumber\\
    \mathscr{R}^*_\text{MS}
    &=\max_{t\in[t_0,t_0+T]}\mathscr{R}_\text{MS}(t,X(t)) \label{eq:severity_ms}\\ 
    \mathscr{R}_\text{DMC}(t,X(t))
    &=\frac1{W}\int_{t-W}^t\frac12u^2(\pi,t')\,dt'; \nonumber\\
    \mathscr{R}^*_\text{DMC}
    &=\max_{t\in[t_0,t_0+T]}\mathscr{R}_\text{DMC}(t,X(t)). \label{eq:severity_dmc}
\end{align}

The time horizon $T$ is determined from the Hovm\"oller plot in Fig. \ref{fig:DS_hovmoller} and distributions in Fig. \ref{fig:DS_steadystate}, which suggest $T=30$ days as an interval long enough to contain an event and any of its pre- or aftershocks. The peak time $t^*$ is situated 6 days before the end (so that amplified versions of the event have some room to drift forward).

We start by running a long DS of $T_\text{DS}=5.4\times10^3$ days, long enough to establish ground-truth rare event statistics and to initialize the RES runs. For MS (section~\ref{sec:example-ms}), we select initial conditions just before the extremes that already appear in DS. These ``ancestor'' events are identified as exceedances over the empirical $0.99$ quantile $b$ of $\mathscr{R}$, so that $\frac1{T_\text{DS}}\int_0^{T_\text{DS}}\mathbf{1}\{\mathscr{R}(t,X_\text{DS}(t))>b\}\approx\frac1{100}$. Next, we decluster exceedances to promote statistical independence between them: for every ``mountain'' $[t_\uparrow,t_\downarrow]$, where $\mathscr{R}<b$ just before $t_\uparrow$ and after $t_\downarrow$ but $\mathscr{R}>b$ in between
, we identify the maximum over the whole ``mountain range'', a broader time interval to account for possible nearby peaks:
\begin{align}
    t^*&=\argmax_{t\in\big[t_\downarrow-\frac12T,t_\uparrow+\frac12T\big]}\mathscr{R}(t,X(t)),\text{ and } \nonumber\\
    \mathscr{R^*}&=\mathscr{R}(t^*,X(t^*)).
\end{align}
The DS segment over $[t^*-24, t^*+6)$ becomes an ancestor for MS. Going forward, we denote the start of each ancestor $t_0$. We collect $N=32$ ancestors and proceed with AMS, killing a fraction $\kappa=\frac12$ of live trajectories at each level-raising round and adhering to a maximum budget $M_\text{max}=3\cdot N$. Because extremes in the TBH equation are short, sharp bursts, it is necessary to use the TEAMS version of AMS, with advance split time $A=8$ chosen from a hyperparameter sweep. Rejected members don't contribute to averages, but do contribute to the cost $M$. 

\begin{figure*}[t]
    \centering
    \includegraphics[width=0.85\textwidth,trim={0cm 3.2cm 0cm 0cm},clip]{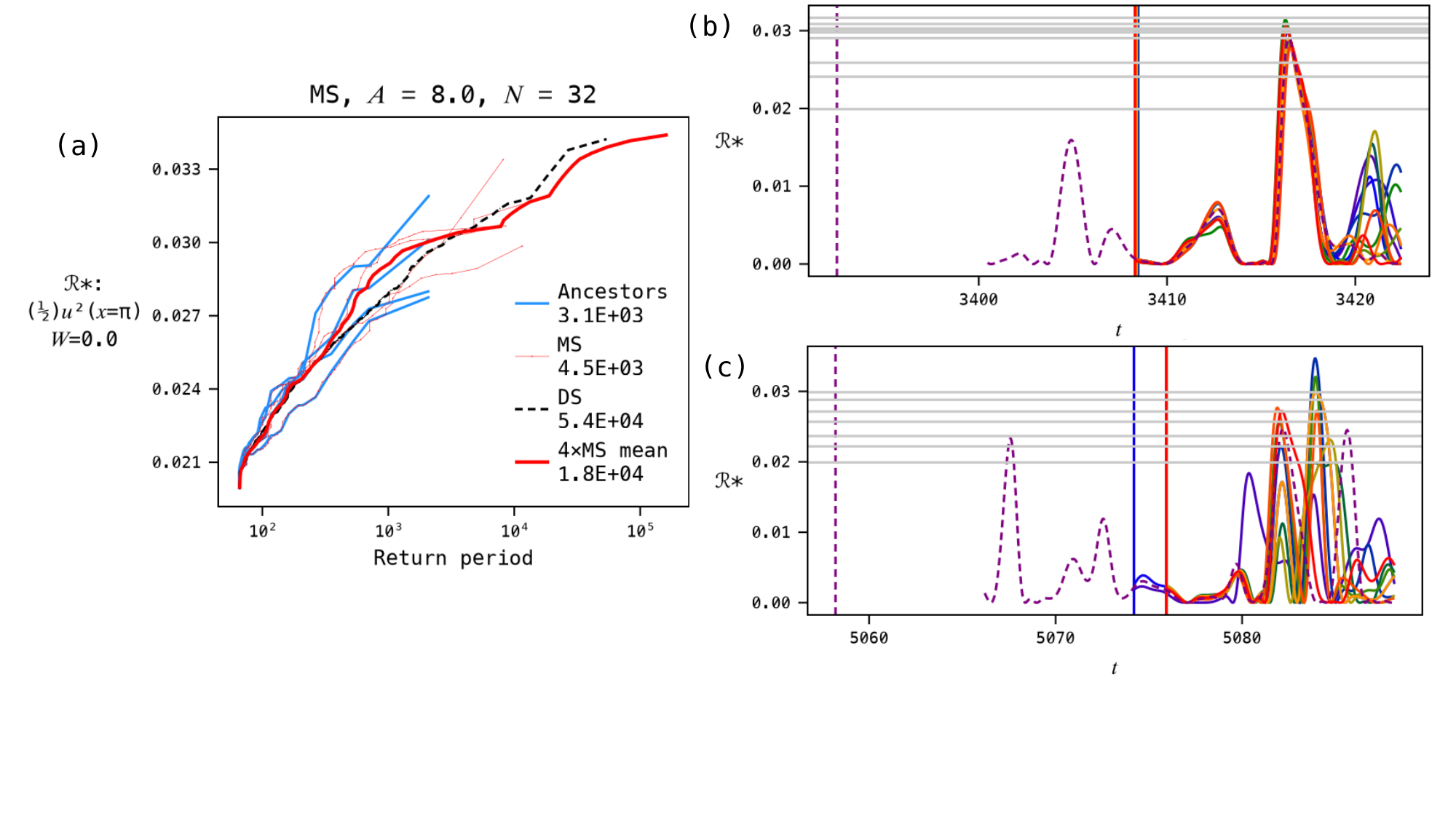}
    \caption{Multilevel splitting (MS) on the TBH equation. (a): a return period plot generated from 4 independent TEAMS runs. Blue lines are estimated from ancestors alone, light red lines are single-run TEAMS results, and the heavy red line is their average (mean in probability space, geometric mean on the horizontal log scale). Black is the ground truth from a long DS. Numbers in legend entry denote the computational cost in time units, which includes both the exploration costs (collecting ancestors) and the exploitation cost (boosting ancestors). (b,c): individual family trees growing within the algorithm. Purple dashed curves are the ancestor trajectories, extracted as duration-30 segments from a longer DS with peaks occurring after 24 time units and leaving 6 units at the end. The advance split time is $A=8$, so we disqualify the first 8 time units from counting towards the function maximum and do not display them. Splits happen 8 units before the peak of the parent being split (originally the ancestor at time $t_0+16$, and subsequently at different times when splitting a descendant with a differently timed peak). Each example shown is one of $N=32$ parallel family trees within a TEAMS run, whose sequence of levels is shown as horizontal gray lines. }
    \label{fig:ksms}
\end{figure*}

Four independent runs of MS yielded the results in Fig. \ref{fig:ksms}. Two family trees from different runs develop in different ways: in the first example, the ancestor already has a very high severity, and its descendants increase by very small increments, resulting in slight level raisings. In the second example, the ancestor peak is less extreme, and its descendants find substantially higher extremes, in many cases by uncovering an alternative single-peaked version of the event in between the ancestor's two original peaks. Averaging together the four runs to account for such random variation, we achieve a return period estimate that reaches to events 5-10$\times$ longer than what DS could reach with the same cost. Both costs include collecting samples from DS, but the MS cost includes fewer of these original samples and more boosted versions thereof. This reflects the premise implicit in MS: extreme events are easier to amplify by exploiting existing ones than exploring for new ones.

The DMC demonstration follows a similar procedure, but with some adjustments to the target severity and score functions. As Eq. \ref{eq:severity_dmc} specifies, the severity function $\mathscr{R}$ is a time average over $W=15$ days. The threshold $b$ is now the median instead of a high quantile; the algorithm builds extremes essentially ``from scratch'', rather than from special initial conditions. We follow the standard DMC recipe (section~\ref{sec:example_DMC}), with 10-day resampling intervals ($t_1=t_0+10$, $t_2=t_0+20$), the idea being to let trajectories distinguish themselves between resamplings but not so much as to regress back to the long-time mean. A similar balance sets the advance split time for TEAMS, although 8 days turned out better for that application. The score function $\theta$ is the running 10-day average (or, for times $t<t_0+10$, the running integral up to time $t$ divided by 10), multiplied by a tilt factor $\beta$ (``inverse temperature'') that controls the strength of selection:
\begin{align}
    \theta_\text{DMC}(t,X(t))=\beta\frac1{10}\int_{\max\{t_0,t-10\}}^t\frac12u^2(\pi,t')\,dt',
\end{align} 
the idea being that any trajectory with a high 10-day average is positioned well to finish the next 5 days with a high 15-day average (the target severity $\mathscr{R}$ is a 15-day average). 

\begin{figure*}[t]
    \centering
    \begin{minipage}[c]{0.6\textwidth}
    \includegraphics[width=\linewidth,trim={1cm 0cm 9cm 0cm},clip]{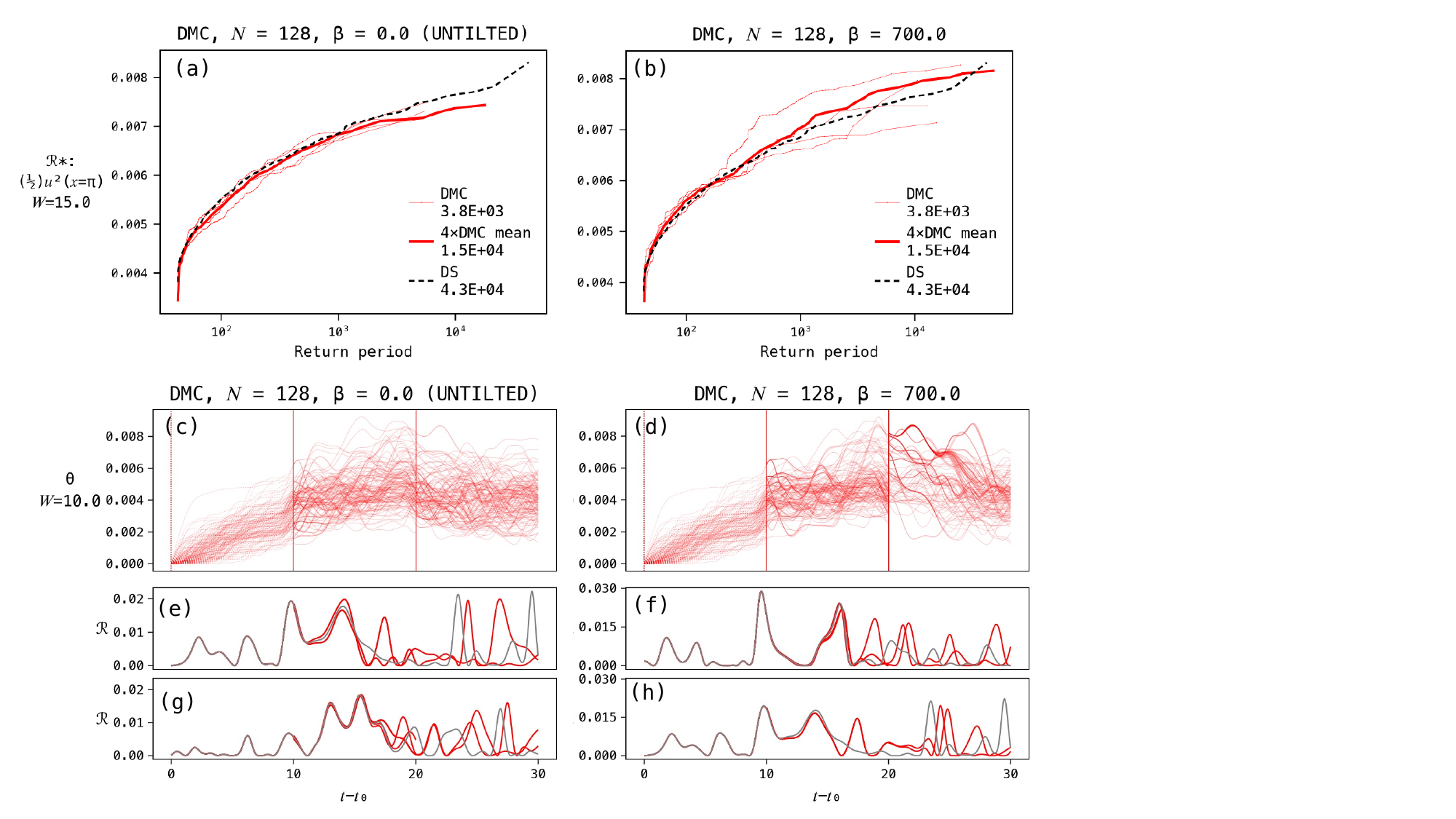}
    \end{minipage}\hfill
    \begin{minipage}[c]{0.37\textwidth}
    \caption{Diffusion Monte Carlo (DMC) on the TBH equation. The target function is $\frac12u^2$ evaluated at $x=\pi$, averaged over a 15-day time horizon. There are two evenly spaced resampling times, $t=10$ and $t=20$, at which the score function $\theta$ is the running 10-day mean (or sum so far divided by 10 days, for the first 10 days) of the same target function, pre-multiplied by a ``tilt'' or ``inverse temperature'' $\beta$. Left: $\beta=0$ (no enhancement of high values), and right: $\beta=700$. Top: return period curves from averaging 4 independent runs. Middle: score function $\theta$, a $(W=10)$-day average. Bottom: example split (red) vs. ancestral (gray) trajectories. }
    \label{fig:ksdmc}
    \end{minipage}
\end{figure*}

Fig. \ref{fig:ksdmc} shows two different DMC results: one with $\beta=0$ (no preferential tilting at all, denoted ``UNTILTED'') and one with $\beta=700$. Both parameter settings have four independent runs, each starting with $N=128$ ancestors. Both match the DS tail for more common events, but the $\beta=0$ setting systematically overestimates long return periods whereas the tilted version pulls them back toward the truth. In the trajectory plots of the running score function, $\theta$,  one can see how each resampling time marks an upward shift in the $\beta=700$ ensemble's mean but no systematic shift in the $\beta=0$ ensemble. Going by the computational costs displayed, the speedup is a factor of $\frac{\text{DS cost}}{\text{DMC cost}}=\frac{4.3}{1.5}\sim$3$\times$, though different notions of speedup (e.g., reach vs. variance reduction) could modify that number. More dramatic speedups are possible in the limit where the time horizon lengthens to include more decorrelation timescales, each of which is a new potential source of randomness that can help drive ensemble members apart. This is the case with white noise-driven processes.

\section{Targets for Future Work}
\label{sec:future_work}

In this section we  outline the most important areas for future work to facilitate the widespread adoption and scientific exploitation of RES in weather and climate. 

RES methods should be deployed in more complex model situations and applications. As an example, \citeA{Ragone2018} used RES to study hot summers in the relatively coarse and simple GCM PlaSim, then performed a similar analysis in the atmospheric component of the much more sophisticated and numerically intensive GCM CESM \cite{Ragone2021}, then \citeA{pfleiderer2026heat} extended the technique to the coupled ocean-atmosphere GCM CESM2. Given their computational cost, making direct sampling extremely unattractive, sophisticated models hold out the greatest potential benefit of applying RES. Success on these more challenging applications will depend critically on well-chosen score functions. \citeA{lancelin2026ai} provided a method for generating a machine learning score function that may be broadly applicable. Further developments, such as feedback between data generation by RES and improvement of data-driven score functions, may be necessary for some applications. 

The RES speed-up should be improved using models with derivative information. Neural-network-based weather and climate models automatically supply derivative information because it is necessary to train them using stochastic gradient descent. Additionally, physics-based models have now been implemented in the JAX Python library to allow end-to-end differentiability, such as NeuralGCM, JAX-GCM, and legoESM. NeuralGCM \cite{kochkov2024neuralgcm} is an atmospheric model with a physics-based spectral dynamical core and a learned sub-grid-scale scheme. JAX-GCM~\cite{davenport2026jcm} is an atmospheric model with the same physics-based spectral dynamical core and a physics-based sub-grid-scale scheme. legoESM \cite{gentine2026legoesm} is a fully differentiable physics-based Earth-systems model including atmosphere, ocean, land, and carbon-cycle schemes. It is built so different schemes can be subbed in and out and it can be run at a wide range of resolutions. Derivative information provided by these models could be used to choose optimal perturbations when splitting occurs within an RES scheme to maximize a quantity of interest, such as the value of the score function or the thresholded entropy \cite{Finkel2026boosting} at a future time. In a related example, \citeA{Whittaker2026} were recently able to optimize initial conditions in NeuralGCM to produce a version of the famous 2021 Pacific Northwest heatwave 3.7$^\circ$C hotter than the most extreme member of a 75-member forward run ensemble with randomly perturbed initial conditions. Derivative information could also be used to find the optimal path to an event of interest \cite{Plotkin2019} for score function design.

In this review we have provided intuition to guide the determination of whether a DMC-based or AMS-based scheme is likely to perform best in a given scenario. More work should be done to rigorously compare different RES methods to determine the best choice for different classes of applications. Ideally this should be done not just at the high level of DMC vs AMS, but at the finer scale of their variants (Fig.~\ref{fig:res-overview}). Such a rigorous comparison of algorithms and the resulting prescription of when to choose which will help facilitate adoption of RES by those most interested in applications and results.

An important target for mathematical development is quantifying and reducing uncertainty in RES estimators. In many cases probabilities or return period curves that were generated with RES have been reported without any estimate of their variance, which can lead to overconfidence in results and overestimation of the numerical speed-up. A simple empirical way to estimate variance is to repeat the RES algorithm a number of times \cite{lancelin2026ai}, but this can be impractical and defeat the purpose of applying RES if it increases numerical cost to a level comparable to direct simulation. \citeA{Abbot2021Mercury} derived optimistic and pessimistic variance estimators for a DMC-generated probability by assuming perfectly uncorrelated or correlated trajectory ancestries, respectively. Further development is needed to provide more accurate variance estimation between these two asymptotic limits and to extend analogous methods to other RES schemes.

\section{Conclusion}
\label{sec:conclusion}

Here we have reviewed applications of Rare Event Sampling (RES) to weather and climate. RES schemes can produce samples of and probability estimates for rare events in high-fidelity physics-based models that are too expensive to sample directly. The rarer the target event, the larger the computational speed-up they tend to deliver. The development of AI emulators and differentiable physical models holds great promise for improving score functions and the efficiency of RES schemes in the coming years.

\section*{Open Research Section}
The repository \texttt{Resemble.jl}, with code used to produce Figs.~\ref{fig:DS_hovmoller}--\ref{fig:ksdmc}, is available in a public Github repository at \url{https://github.com/justinfocus12/resemble}. The repository is under active development. Anyone interested in collaborating is encouraged to consult J. F. for guidance.  

\section*{Conflict of Interest disclosure}

The authors declare there are no conflicts of interest for this manuscript.

\acknowledgments
This work was funded in part by the United States National Science Foundation through awards NSF RISE–2425898 and NSF-2425899, and by the Institute for Climate and Sustainable Growth at the University of Chicago. JF acknowledges support from a DSI-AICE fellowship from the University of Chicago AI for Climate Initiative. JW also received support from the Margot and Tom Pritzker Science Foundation and from the New York University Simons Center for Computational Geophysical Flows. We thank Amaury Lancelin for providing Figure~\ref{fig:dmc-diagram}.

\bibliography{agusample}

\begin{thebibliography}{}

\bibitem [\protect \citeauthoryear {%
Abbot%
, Webber%
, Hadden%
, Seligman%
\BCBL {}\ \BBA {} Weare%
}{%
Abbot%
\ \protect \BOthers {.}}{%
{\protect \APACyear {2021}}%
}]{%
Abbot2021Mercury}
\APACinsertmetastar {%
Abbot2021Mercury}%
\begin{APACrefauthors}%
Abbot, D\BPBI S.%
, Webber, R\BPBI J.%
, Hadden, S.%
, Seligman, D.%
\BCBL {}\ \BBA {} Weare, J.%
\end{APACrefauthors}%
\unskip\
\newblock
\APACrefYearMonthDay{2021}{}{}.
\newblock
{\BBOQ}\APACrefatitle {Rare Event Sampling Improves {Mercury} Instability
  Statistics} {Rare event sampling improves {Mercury} instability
  statistics}.{\BBCQ}
\newblock
\APACjournalVolNumPages{The Astrophysical Journal}{923}{2}{236}.
\newblock
\begin{APACrefDOI} \doi{10.3847/1538-4357/ac2fa8} \end{APACrefDOI}
\PrintBackRefs{\CurrentBib}

\bibitem [\protect \citeauthoryear {%
Allen%
, Frenkel%
\BCBL {}\ \BBA {} Ten~Wolde%
}{%
Allen%
\ \protect \BOthers {.}}{%
{\protect \APACyear {2006}}%
}]{%
allen2006simulating}
\APACinsertmetastar {%
allen2006simulating}%
\begin{APACrefauthors}%
Allen, R\BPBI J.%
, Frenkel, D.%
\BCBL {}\ \BBA {} Ten~Wolde, P\BPBI R.%
\end{APACrefauthors}%
\unskip\
\newblock
\APACrefYearMonthDay{2006}{}{}.
\newblock
{\BBOQ}\APACrefatitle {Simulating rare events in equilibrium or nonequilibrium
  stochastic systems} {Simulating rare events in equilibrium or nonequilibrium
  stochastic systems}.{\BBCQ}
\newblock
\APACjournalVolNumPages{The Journal of chemical physics}{124}{2}{}.
\PrintBackRefs{\CurrentBib}

\bibitem [\protect \citeauthoryear {%
Allen%
, Warren%
\BCBL {}\ \BBA {} ten Wolde%
}{%
Allen%
\ \protect \BOthers {.}}{%
{\protect \APACyear {2005}}%
}]{%
Allen2005}
\APACinsertmetastar {%
Allen2005}%
\begin{APACrefauthors}%
Allen, R\BPBI J.%
, Warren, P\BPBI B.%
\BCBL {}\ \BBA {} ten Wolde, P\BPBI R.%
\end{APACrefauthors}%
\unskip\
\newblock
\APACrefYearMonthDay{2005}{}{}.
\newblock
{\BBOQ}\APACrefatitle {Sampling Rare Switching Events in Biochemical Networks}
  {Sampling rare switching events in biochemical networks}.{\BBCQ}
\newblock
\APACjournalVolNumPages{Physical Review Letters}{94}{1}{018104}.
\newblock
\begin{APACrefDOI} \doi{10.1103/PhysRevLett.94.018104} \end{APACrefDOI}
\PrintBackRefs{\CurrentBib}

\bibitem [\protect \citeauthoryear {%
Anderson%
}{%
Anderson%
}{%
{\protect \APACyear {1975}}%
}]{%
Anderson1975}
\APACinsertmetastar {%
Anderson1975}%
\begin{APACrefauthors}%
Anderson, J\BPBI B.%
\end{APACrefauthors}%
\unskip\
\newblock
\APACrefYearMonthDay{1975}{}{}.
\newblock
{\BBOQ}\APACrefatitle {A random-walk simulation of the {Schrödinger} equation}
  {A random-walk simulation of the {Schrödinger} equation}.{\BBCQ}
\newblock
\APACjournalVolNumPages{The Journal of Chemical Physics}{63}{4}{1499--1503}.
\newblock
\begin{APACrefDOI} \doi{10.1063/1.431514} \end{APACrefDOI}
\PrintBackRefs{\CurrentBib}

\bibitem [\protect \citeauthoryear {%
Baars%
, Castellana%
, Wubs%
\BCBL {}\ \BBA {} Dijkstra%
}{%
Baars%
\ \protect \BOthers {.}}{%
{\protect \APACyear {2021}}%
}]{%
Baars2021}
\APACinsertmetastar {%
Baars2021}%
\begin{APACrefauthors}%
Baars, S.%
, Castellana, D.%
, Wubs, F\BPBI W.%
\BCBL {}\ \BBA {} Dijkstra, H\BPBI A.%
\end{APACrefauthors}%
\unskip\
\newblock
\APACrefYearMonthDay{2021}{}{}.
\newblock
{\BBOQ}\APACrefatitle {Application of Adaptive Multilevel Splitting to
  High-Dimensional Dynamical Systems} {Application of adaptive multilevel
  splitting to high-dimensional dynamical systems}.{\BBCQ}
\newblock
\APACjournalVolNumPages{Journal of Computational Physics}{424}{}{109876}.
\newblock
\begin{APACrefDOI} \doi{10.1016/j.jcp.2020.109876} \end{APACrefDOI}
\PrintBackRefs{\CurrentBib}

\bibitem [\protect \citeauthoryear {%
Ben~Rached%
, von Schwerin%
, Shaimerdenova%
\BCBL {}\ \BBA {} Tempone%
}{%
Ben~Rached%
\ \protect \BOthers {.}}{%
{\protect \APACyear {2026}}%
}]{%
BenRached2026}
\APACinsertmetastar {%
BenRached2026}%
\begin{APACrefauthors}%
Ben~Rached, N.%
, von Schwerin, E.%
, Shaimerdenova, G.%
\BCBL {}\ \BBA {} Tempone, R.%
\end{APACrefauthors}%
\unskip\
\newblock
\APACrefYearMonthDay{2026}{}{}.
\newblock
{\BBOQ}\APACrefatitle {Importance Sampling for Rare Event Tracking within the
  Ensemble {Kalman} Filtering Framework} {Importance sampling for rare event
  tracking within the ensemble {Kalman} filtering framework}.{\BBCQ}
\newblock
\APACjournalVolNumPages{Statistics and Computing}{36}{1}{2}.
\newblock
\begin{APACrefDOI} \doi{10.1007/s11222-025-10736-1} \end{APACrefDOI}
\PrintBackRefs{\CurrentBib}

\bibitem [\protect \citeauthoryear {%
Bi%
\ \protect \BOthers {.}}{%
Bi%
\ \protect \BOthers {.}}{%
{\protect \APACyear {2023}}%
}]{%
bi2023accurate}
\APACinsertmetastar {%
bi2023accurate}%
\begin{APACrefauthors}%
Bi, K.%
, Xie, L.%
, Zhang, H.%
, Chen, X.%
, Gu, X.%
\BCBL {}\ \BBA {} Tian, Q.%
\end{APACrefauthors}%
\unskip\
\newblock
\APACrefYearMonthDay{2023}{}{}.
\newblock
{\BBOQ}\APACrefatitle {{Accurate medium-range global weather forecasting with
  {3D} neural networks}} {{Accurate medium-range global weather forecasting
  with {3D} neural networks}}.{\BBCQ}
\newblock
\APACjournalVolNumPages{Nature}{619}{7970}{533--538}.
\PrintBackRefs{\CurrentBib}

\bibitem [\protect \citeauthoryear {%
Bloin-Wibe%
\ \protect \BOthers {.}}{%
Bloin-Wibe%
\ \protect \BOthers {.}}{%
{\protect \APACyear {2025}}%
}]{%
BloinWibe2025}
\APACinsertmetastar {%
BloinWibe2025}%
\begin{APACrefauthors}%
Bloin-Wibe, L.%
, Noyelle, R.%
, Humphrey, V.%
, Beyerle, U.%
, Knutti, R.%
\BCBL {}\ \BBA {} Fischer, E\BPBI M.%
\end{APACrefauthors}%
\unskip\
\newblock
\APACrefYearMonthDay{2025}{}{}.
\newblock
{\BBOQ}\APACrefatitle {Estimating return periods for extreme events in climate
  models through Ensemble Boosting} {Estimating return periods for extreme
  events in climate models through ensemble boosting}.{\BBCQ}
\newblock
\APACjournalVolNumPages{Weather and Climate Dynamics}{6}{}{1147--1177}.
\newblock
\begin{APACrefDOI} \doi{10.5194/wcd-6-1147-2025} \end{APACrefDOI}
\PrintBackRefs{\CurrentBib}

\bibitem [\protect \citeauthoryear {%
Br\'{e}hier%
, Gazeau%
, Gouden\`{e}ge%
, Leli\`{e}vre%
\BCBL {}\ \BBA {} Rousset%
}{%
Br\'{e}hier%
\ \protect \BOthers {.}}{%
{\protect \APACyear {2016}}%
}]{%
Brehier2016}
\APACinsertmetastar {%
Brehier2016}%
\begin{APACrefauthors}%
Br\'{e}hier, C\BHBI E.%
, Gazeau, M.%
, Gouden\`{e}ge, L.%
, Leli\`{e}vre, T.%
\BCBL {}\ \BBA {} Rousset, M.%
\end{APACrefauthors}%
\unskip\
\newblock
\APACrefYearMonthDay{2016}{}{}.
\newblock
{\BBOQ}\APACrefatitle {Unbiasedness of some generalized adaptive multilevel
  splitting algorithms} {Unbiasedness of some generalized adaptive multilevel
  splitting algorithms}.{\BBCQ}
\newblock
\APACjournalVolNumPages{Annals of Applied Probability}{26}{6}{3559–3601}.
\newblock
\begin{APACrefDOI} \doi{10.1214/16-AAP1185} \end{APACrefDOI}
\PrintBackRefs{\CurrentBib}

\bibitem [\protect \citeauthoryear {%
Carney%
, Kantz%
\BCBL {}\ \BBA {} Nicol%
}{%
Carney%
\ \protect \BOthers {.}}{%
{\protect \APACyear {2020}}%
}]{%
carney2020analysis}
\APACinsertmetastar {%
carney2020analysis}%
\begin{APACrefauthors}%
Carney, M.%
, Kantz, H.%
\BCBL {}\ \BBA {} Nicol, M.%
\end{APACrefauthors}%
\unskip\
\newblock
\APACrefYearMonthDay{2020}{}{}.
\newblock
{\BBOQ}\APACrefatitle {Analysis and simulation of extremes and rare events in
  complex systems} {Analysis and simulation of extremes and rare events in
  complex systems}.{\BBCQ}
\newblock
\BIn{} \APACrefbtitle {Advances in Dynamics, Optimization and Computation: A
  volume dedicated to {M}ichael {D}ellnitz on the occasion of his 60th
  birthday} {Advances in dynamics, optimization and computation: A volume
  dedicated to {M}ichael {D}ellnitz on the occasion of his 60th birthday}\
  (\BPGS\ 151--182).
\newblock
\APACaddressPublisher{}{Springer}.
\PrintBackRefs{\CurrentBib}

\bibitem [\protect \citeauthoryear {%
Castellana%
, Baars%
, Wubs%
\BCBL {}\ \BBA {} Dijkstra%
}{%
Castellana%
\ \protect \BOthers {.}}{%
{\protect \APACyear {2019}}%
}]{%
Castellana2019}
\APACinsertmetastar {%
Castellana2019}%
\begin{APACrefauthors}%
Castellana, D.%
, Baars, S.%
, Wubs, F\BPBI W.%
\BCBL {}\ \BBA {} Dijkstra, H\BPBI A.%
\end{APACrefauthors}%
\unskip\
\newblock
\APACrefYearMonthDay{2019}{}{}.
\newblock
{\BBOQ}\APACrefatitle {Transition probabilities of noise-induced transitions of
  the {Atlantic Ocean} circulation} {Transition probabilities of noise-induced
  transitions of the {Atlantic Ocean} circulation}.{\BBCQ}
\newblock
\APACjournalVolNumPages{Scientific Reports}{9}{1}{20284}.
\PrintBackRefs{\CurrentBib}

\bibitem [\protect \citeauthoryear {%
C{\'e}rou%
, Del~Moral%
\BCBL {}\ \BBA {} Guyader%
}{%
C{\'e}rou%
, Del~Moral%
\BCBL {}\ \BBA {} Guyader%
}{%
{\protect \APACyear {2011}}%
}]{%
CerouDelMoralGuyader2011}
\APACinsertmetastar {%
CerouDelMoralGuyader2011}%
\begin{APACrefauthors}%
C{\'e}rou, F.%
, Del~Moral, P.%
\BCBL {}\ \BBA {} Guyader, A.%
\end{APACrefauthors}%
\unskip\
\newblock
\APACrefYearMonthDay{2011}{}{}.
\newblock
{\BBOQ}\APACrefatitle {A Nonasymptotic Theorem for Unnormalized {Feynman--Kac}
  Particle Models} {A nonasymptotic theorem for unnormalized {Feynman--Kac}
  particle models}.{\BBCQ}
\newblock
\APACjournalVolNumPages{Annales de l'Institut Henri Poincar{\'e},
  Probabilit{\'e}s et Statistiques}{47}{3}{629--649}.
\newblock
\begin{APACrefDOI} \doi{10.1214/10-AIHP358} \end{APACrefDOI}
\PrintBackRefs{\CurrentBib}

\bibitem [\protect \citeauthoryear {%
C\'{e}rou%
\ \BBA {} Guyader%
}{%
C\'{e}rou%
\ \BBA {} Guyader%
}{%
{\protect \APACyear {2007}}%
}]{%
Cerou2007}
\APACinsertmetastar {%
Cerou2007}%
\begin{APACrefauthors}%
C\'{e}rou, F.%
\BCBT {}\ \BBA {} Guyader, A.%
\end{APACrefauthors}%
\unskip\
\newblock
\APACrefYearMonthDay{2007}{}{}.
\newblock
{\BBOQ}\APACrefatitle {Adaptive multilevel splitting for rare event analysis}
  {Adaptive multilevel splitting for rare event analysis}.{\BBCQ}
\newblock
\APACjournalVolNumPages{Stochastic Analysis and Applications}{25}{2}{417--443}.
\newblock
\begin{APACrefDOI} \doi{10.1080/07362990601139628} \end{APACrefDOI}
\PrintBackRefs{\CurrentBib}

\bibitem [\protect \citeauthoryear {%
C{\'e}rou%
, Guyader%
, Leli{\`e}vre%
\BCBL {}\ \BBA {} Pommier%
}{%
C{\'e}rou%
, Guyader%
\BCBL {}\ \protect \BOthers {.}}{%
{\protect \APACyear {2011}}%
}]{%
Cerou2011}
\APACinsertmetastar {%
Cerou2011}%
\begin{APACrefauthors}%
C{\'e}rou, F.%
, Guyader, A.%
, Leli{\`e}vre, T.%
\BCBL {}\ \BBA {} Pommier, D.%
\end{APACrefauthors}%
\unskip\
\newblock
\APACrefYearMonthDay{2011}{}{}.
\newblock
{\BBOQ}\APACrefatitle {A Multiple Replica Approach to Simulate Reactive
  Trajectories} {A multiple replica approach to simulate reactive
  trajectories}.{\BBCQ}
\newblock
\APACjournalVolNumPages{The Journal of Chemical Physics}{134}{5}{054108}.
\newblock
\begin{APACrefDOI} \doi{10.1063/1.3518708} \end{APACrefDOI}
\PrintBackRefs{\CurrentBib}

\bibitem [\protect \citeauthoryear {%
Chapman%
\ \protect \BOthers {.}}{%
Chapman%
\ \protect \BOthers {.}}{%
{\protect \APACyear {2025}}%
}]{%
chapman2025camulator}
\APACinsertmetastar {%
chapman2025camulator}%
\begin{APACrefauthors}%
Chapman, W\BPBI E.%
, Schreck, J\BPBI S.%
, Sha, Y.%
, Gagne~II, D\BPBI J.%
, Kimpara, D.%
, Zanna, L.%
\BDBL {}Berner, J.%
\end{APACrefauthors}%
\unskip\
\newblock
\APACrefYearMonthDay{2025}{}{}.
\newblock
{\BBOQ}\APACrefatitle {{CAM}ulator: Fast emulation of the community atmosphere
  model} {{CAM}ulator: Fast emulation of the community atmosphere
  model}.{\BBCQ}
\newblock
\APACjournalVolNumPages{arXiv preprint arXiv:2504.06007}{}{}{}.
\PrintBackRefs{\CurrentBib}

\bibitem [\protect \citeauthoryear {%
Cini%
, Dijkstra%
, Jacques-Dumas%
\BCBL {}\ \BBA {} Zappa%
}{%
Cini%
\ \protect \BOthers {.}}{%
{\protect \APACyear {2026}}%
}]{%
cini2026assessing}
\APACinsertmetastar {%
cini2026assessing}%
\begin{APACrefauthors}%
Cini, M.%
, Dijkstra, H\BPBI A.%
, Jacques-Dumas, V.%
\BCBL {}\ \BBA {} Zappa, G.%
\end{APACrefauthors}%
\unskip\
\newblock
\APACrefYearMonthDay{2026}{}{}.
\newblock
{\BBOQ}\APACrefatitle {{Assessing the probability of CO$_2$-driven AMOC
  transitions using a rare event algorithm in PlaSim-LSG}} {{Assessing the
  probability of CO$_2$-driven AMOC transitions using a rare event algorithm in
  PlaSim-LSG}}.{\BBCQ}
\newblock
\APACjournalVolNumPages{Journal of Physics: Complexity}{7}{2}{02LT02}.
\PrintBackRefs{\CurrentBib}

\bibitem [\protect \citeauthoryear {%
Cini%
, Zappa%
, Ragone%
\BCBL {}\ \BBA {} Corti%
}{%
Cini%
\ \protect \BOthers {.}}{%
{\protect \APACyear {2024}}%
}]{%
Cini2024}
\APACinsertmetastar {%
Cini2024}%
\begin{APACrefauthors}%
Cini, M.%
, Zappa, G.%
, Ragone, F.%
\BCBL {}\ \BBA {} Corti, S.%
\end{APACrefauthors}%
\unskip\
\newblock
\APACrefYearMonthDay{2024}{}{}.
\newblock
{\BBOQ}\APACrefatitle {Simulating {AMOC} Tipping Driven by Internal Climate
  Variability with a Rare Event Algorithm} {Simulating {AMOC} tipping driven by
  internal climate variability with a rare event algorithm}.{\BBCQ}
\newblock
\APACjournalVolNumPages{npj Climate and Atmospheric Science}{7}{}{31}.
\newblock
\begin{APACrefDOI} \doi{10.1038/s41612-024-00568-7} \end{APACrefDOI}
\PrintBackRefs{\CurrentBib}

\bibitem [\protect \citeauthoryear {%
Coles%
}{%
Coles%
}{%
{\protect \APACyear {2001}}%
}]{%
Coles2001}
\APACinsertmetastar {%
Coles2001}%
\begin{APACrefauthors}%
Coles, S.%
\end{APACrefauthors}%
\unskip\
\newblock
\APACrefYear{2001}.
\newblock
\APACrefbtitle {An Introduction to Statistical Modeling of Extreme Values} {An
  introduction to statistical modeling of extreme values}.
\newblock
\APACaddressPublisher{London}{Springer}.
\newblock
\begin{APACrefDOI} \doi{10.1007/978-1-4471-3675-0} \end{APACrefDOI}
\PrintBackRefs{\CurrentBib}

\bibitem [\protect \citeauthoryear {%
Cérou%
, del Moral%
, Gland%
\BCBL {}\ \BBA {} Lezaud%
}{%
Cérou%
\ \protect \BOthers {.}}{%
{\protect \APACyear {2006}}%
}]{%
cerou2006}
\APACinsertmetastar {%
cerou2006}%
\begin{APACrefauthors}%
Cérou, F.%
, del Moral, P.%
, Gland, F\BPBI L.%
\BCBL {}\ \BBA {} Lezaud, P.%
\end{APACrefauthors}%
\unskip\
\newblock
\APACrefYearMonthDay{2006}{}{}.
\newblock
{\BBOQ}\APACrefatitle {Genetic genealogical models in rare event analysis}
  {Genetic genealogical models in rare event analysis}.{\BBCQ}
\newblock
\APACjournalVolNumPages{{ALEA}: Latin American Journal of Probability and
  Mathematical Statistics}{1}{}{181–203}.
\PrintBackRefs{\CurrentBib}

\bibitem [\protect \citeauthoryear {%
Davenport%
, Madan%
\BCBL {}\ \protect \BOthers {.}}{%
Davenport%
\ \protect \BOthers {.}}{%
{\protect \APACyear {2026}}%
}]{%
davenport2026jcm}
\APACinsertmetastar {%
davenport2026jcm}%
\begin{APACrefauthors}%
Davenport, E\BPBI H.%
, Madan, J\BPBI V.%
\BCBL {}\ \BOthersPeriod {.}\end{APACrefauthors}%
\unskip\
\newblock
\APACrefYearMonthDay{2026}{}{}.
\newblock
{\BBOQ}\APACrefatitle {{JCM} v1.1: a differentiable, intermediate-complexity
  atmospheric model} {{JCM} v1.1: a differentiable, intermediate-complexity
  atmospheric model}.{\BBCQ}
\newblock
\APACjournalVolNumPages{Geoscientific Model Development}{19}{}{6451--6466}.
\PrintBackRefs{\CurrentBib}

\bibitem [\protect \citeauthoryear {%
Dean%
\ \BBA {} Dupuis%
}{%
Dean%
\ \BBA {} Dupuis%
}{%
{\protect \APACyear {2009}}%
}]{%
DeanDupuis2009}
\APACinsertmetastar {%
DeanDupuis2009}%
\begin{APACrefauthors}%
Dean, T.%
\BCBT {}\ \BBA {} Dupuis, P.%
\end{APACrefauthors}%
\unskip\
\newblock
\APACrefYearMonthDay{2009}{}{}.
\newblock
{\BBOQ}\APACrefatitle {Splitting for Rare Event Simulation: A Large Deviation
  Approach to Design and Analysis} {Splitting for rare event simulation: A
  large deviation approach to design and analysis}.{\BBCQ}
\newblock
\APACjournalVolNumPages{Stochastic Processes and their
  Applications}{119}{2}{562--587}.
\newblock
\begin{APACrefDOI} \doi{10.1016/j.spa.2008.02.017} \end{APACrefDOI}
\PrintBackRefs{\CurrentBib}

\bibitem [\protect \citeauthoryear {%
Del~Moral%
\ \BBA {} Garnier%
}{%
Del~Moral%
\ \BBA {} Garnier%
}{%
{\protect \APACyear {2005}}%
}]{%
DelMoralGarnier2005}
\APACinsertmetastar {%
DelMoralGarnier2005}%
\begin{APACrefauthors}%
Del~Moral, P.%
\BCBT {}\ \BBA {} Garnier, J.%
\end{APACrefauthors}%
\unskip\
\newblock
\APACrefYearMonthDay{2005}{}{}.
\newblock
{\BBOQ}\APACrefatitle {Genealogical Particle Analysis of Rare Events}
  {Genealogical particle analysis of rare events}.{\BBCQ}
\newblock
\APACjournalVolNumPages{The Annals of Applied Probability}{15}{4}{2496--2534}.
\newblock
\begin{APACrefDOI} \doi{10.1214/105051605000000566} \end{APACrefDOI}
\PrintBackRefs{\CurrentBib}

\bibitem [\protect \citeauthoryear {%
Dematteis%
, Grafke%
\BCBL {}\ \BBA {} Vanden-Eijnden%
}{%
Dematteis%
\ \protect \BOthers {.}}{%
{\protect \APACyear {2018}}%
}]{%
Dematteis2018}
\APACinsertmetastar {%
Dematteis2018}%
\begin{APACrefauthors}%
Dematteis, G.%
, Grafke, T.%
\BCBL {}\ \BBA {} Vanden-Eijnden, E.%
\end{APACrefauthors}%
\unskip\
\newblock
\APACrefYearMonthDay{2018}{}{}.
\newblock
{\BBOQ}\APACrefatitle {Rogue Waves and Large Deviations in Deep Sea} {Rogue
  waves and large deviations in deep sea}.{\BBCQ}
\newblock
\APACjournalVolNumPages{Proceedings of the National Academy of Sciences of the
  United States of America}{115}{5}{855--860}.
\newblock
\begin{APACrefDOI} \doi{10.1073/pnas.1710670115} \end{APACrefDOI}
\PrintBackRefs{\CurrentBib}

\bibitem [\protect \citeauthoryear {%
Duncan%
\ \protect \BOthers {.}}{%
Duncan%
\ \protect \BOthers {.}}{%
{\protect \APACyear {2026}}%
}]{%
duncan2026samudrace}
\APACinsertmetastar {%
duncan2026samudrace}%
\begin{APACrefauthors}%
Duncan, J\BPBI P.%
, Wu, E.%
, Dheeshjith, S.%
, Subel, A.%
, Arcomano, T.%
, Clark, S\BPBI K.%
\BDBL {}others%
\end{APACrefauthors}%
\unskip\
\newblock
\APACrefYearMonthDay{2026}{}{}.
\newblock
{\BBOQ}\APACrefatitle {{SamudrACE: Fast and accurate coupled climate modeling
  with 3D ocean and atmosphere emulators}} {{SamudrACE: Fast and accurate
  coupled climate modeling with 3D ocean and atmosphere emulators}}.{\BBCQ}
\newblock
\APACjournalVolNumPages{Geophysical Research Letters}{53}{11}{e2025GL119340}.
\PrintBackRefs{\CurrentBib}

\bibitem [\protect \citeauthoryear {%
Finkel%
\ \BBA {} O'Gorman%
}{%
Finkel%
\ \BBA {} O'Gorman%
}{%
{\protect \APACyear {2024}}%
}]{%
Finkel2024}
\APACinsertmetastar {%
Finkel2024}%
\begin{APACrefauthors}%
Finkel, J.%
\BCBT {}\ \BBA {} O'Gorman, P\BPBI A.%
\end{APACrefauthors}%
\unskip\
\newblock
\APACrefYearMonthDay{2024}{}{}.
\newblock
{\BBOQ}\APACrefatitle {Bringing Statistics to Storylines: Rare Event Sampling
  for Sudden, Transient Extreme Events} {Bringing statistics to storylines:
  Rare event sampling for sudden, transient extreme events}.{\BBCQ}
\newblock
\APACjournalVolNumPages{Journal of Advances in Modeling Earth
  Systems}{16}{6}{e2024MS004264}.
\newblock
\begin{APACrefDOI} \doi{10.1029/2024MS004264} \end{APACrefDOI}
\PrintBackRefs{\CurrentBib}

\bibitem [\protect \citeauthoryear {%
Finkel%
\ \BBA {} O'Gorman%
}{%
Finkel%
\ \BBA {} O'Gorman%
}{%
{\protect \APACyear {2026}}%
}]{%
Finkel2026boosting}
\APACinsertmetastar {%
Finkel2026boosting}%
\begin{APACrefauthors}%
Finkel, J.%
\BCBT {}\ \BBA {} O'Gorman, P\BPBI A.%
\end{APACrefauthors}%
\unskip\
\newblock
\APACrefYearMonthDay{2026}{}{}.
\newblock
{\BBOQ}\APACrefatitle {Boosting ensembles for statistics of tails at
  conditionally optimal advance split times} {Boosting ensembles for statistics
  of tails at conditionally optimal advance split times}.{\BBCQ}
\newblock
\APACjournalVolNumPages{Nonlinear Processes in Geophysics}{33}{2}{233--265}.
\PrintBackRefs{\CurrentBib}

\bibitem [\protect \citeauthoryear {%
Finkel%
\ \BBA {} O’Gorman%
}{%
Finkel%
\ \BBA {} O’Gorman%
}{%
{\protect \APACyear {2026}}%
}]{%
finkel2026rare}
\APACinsertmetastar {%
finkel2026rare}%
\begin{APACrefauthors}%
Finkel, J.%
\BCBT {}\ \BBA {} O’Gorman, P\BPBI A.%
\end{APACrefauthors}%
\unskip\
\newblock
\APACrefYearMonthDay{2026}{}{}.
\newblock
{\BBOQ}\APACrefatitle {Rare event sampling for moving targets: extremes of
  temperature and daily precipitation in a general circulation model} {Rare
  event sampling for moving targets: extremes of temperature and daily
  precipitation in a general circulation model}.{\BBCQ}
\newblock
\APACjournalVolNumPages{Journal of Advances in Modeling Earth
  Systems}{18}{3}{e2025MS005456}.
\PrintBackRefs{\CurrentBib}

\bibitem [\protect \citeauthoryear {%
Fischer%
\ \protect \BOthers {.}}{%
Fischer%
\ \protect \BOthers {.}}{%
{\protect \APACyear {2023}}%
}]{%
Fischer2023}
\APACinsertmetastar {%
Fischer2023}%
\begin{APACrefauthors}%
Fischer, E\BPBI M.%
, Beyerle, U.%
, Bloin-Wibe, L.%
, Gessner, C.%
, Humphrey, V.%
, Lehner, F.%
\BDBL {}Knutti, R.%
\end{APACrefauthors}%
\unskip\
\newblock
\APACrefYearMonthDay{2023}{}{}.
\newblock
{\BBOQ}\APACrefatitle {Storylines for unprecedented heatwaves based on ensemble
  boosting} {Storylines for unprecedented heatwaves based on ensemble
  boosting}.{\BBCQ}
\newblock
\APACjournalVolNumPages{Nature Communications}{14}{1}{4643}.
\newblock
\begin{APACrefDOI} \doi{10.1038/s41467-023-40112-4} \end{APACrefDOI}
\PrintBackRefs{\CurrentBib}

\bibitem [\protect \citeauthoryear {%
Gentine%
\ \protect \BOthers {.}}{%
Gentine%
\ \protect \BOthers {.}}{%
{\protect \APACyear {2026}}%
}]{%
gentine2026legoesm}
\APACinsertmetastar {%
gentine2026legoesm}%
\begin{APACrefauthors}%
Gentine, P.%
, Balwada, D.%
, Pa{\c{c}}al, A.%
, Hawkins, L.%
, Adcroft, A.%
, Fan, H.%
\BDBL {}others%
\end{APACrefauthors}%
\unskip\
\newblock
\APACrefYearMonthDay{2026}{}{}.
\newblock
{\BBOQ}\APACrefatitle {{legoESM: a modular, differentiable, multiscale,
  AI-ready Earth system model built with AI agents}} {{legoESM: a modular,
  differentiable, multiscale, AI-ready Earth system model built with AI
  agents}}.{\BBCQ}
\newblock
\APACjournalVolNumPages{arXiv preprint arXiv:2610.11883}{}{}{}.
\PrintBackRefs{\CurrentBib}

\bibitem [\protect \citeauthoryear {%
Gessner%
, Fischer%
, Beyerle%
\BCBL {}\ \BBA {} Knutti%
}{%
Gessner%
\ \protect \BOthers {.}}{%
{\protect \APACyear {2021}}%
}]{%
Gessner2021}
\APACinsertmetastar {%
Gessner2021}%
\begin{APACrefauthors}%
Gessner, C.%
, Fischer, E\BPBI M.%
, Beyerle, U.%
\BCBL {}\ \BBA {} Knutti, R.%
\end{APACrefauthors}%
\unskip\
\newblock
\APACrefYearMonthDay{2021}{}{}.
\newblock
{\BBOQ}\APACrefatitle {Very Rare Heat Extremes: Quantifying and Understanding
  Using Ensemble Re-initialization} {Very rare heat extremes: Quantifying and
  understanding using ensemble re-initialization}.{\BBCQ}
\newblock
\APACjournalVolNumPages{Journal of Climate}{34}{16}{6619--6634}.
\newblock
\begin{APACrefDOI} \doi{10.1175/JCLI-D-20-0916.1} \end{APACrefDOI}
\PrintBackRefs{\CurrentBib}

\bibitem [\protect \citeauthoryear {%
Giardin{\`a}%
, Kurchan%
, Lecomte%
\BCBL {}\ \BBA {} Tailleur%
}{%
Giardin{\`a}%
\ \protect \BOthers {.}}{%
{\protect \APACyear {2011}}%
}]{%
GiardinaKurchanLecomteTailleur2011}
\APACinsertmetastar {%
GiardinaKurchanLecomteTailleur2011}%
\begin{APACrefauthors}%
Giardin{\`a}, C.%
, Kurchan, J.%
, Lecomte, V.%
\BCBL {}\ \BBA {} Tailleur, J.%
\end{APACrefauthors}%
\unskip\
\newblock
\APACrefYearMonthDay{2011}{}{}.
\newblock
{\BBOQ}\APACrefatitle {Simulating Rare Events in Dynamical Processes}
  {Simulating rare events in dynamical processes}.{\BBCQ}
\newblock
\APACjournalVolNumPages{Journal of Statistical Physics}{145}{4}{787--811}.
\newblock
\begin{APACrefDOI} \doi{10.1007/s10955-011-0350-4} \end{APACrefDOI}
\PrintBackRefs{\CurrentBib}

\bibitem [\protect \citeauthoryear {%
Giardin{\`a}%
, Kurchan%
\BCBL {}\ \BBA {} Peliti%
}{%
Giardin{\`a}%
\ \protect \BOthers {.}}{%
{\protect \APACyear {2006}}%
}]{%
GiardinaKurchanPeliti2006}
\APACinsertmetastar {%
GiardinaKurchanPeliti2006}%
\begin{APACrefauthors}%
Giardin{\`a}, C.%
, Kurchan, J.%
\BCBL {}\ \BBA {} Peliti, L.%
\end{APACrefauthors}%
\unskip\
\newblock
\APACrefYearMonthDay{2006}{}{}.
\newblock
{\BBOQ}\APACrefatitle {Direct Evaluation of Large-Deviation Functions} {Direct
  evaluation of large-deviation functions}.{\BBCQ}
\newblock
\APACjournalVolNumPages{Physical Review Letters}{96}{12}{120603}.
\newblock
\begin{APACrefDOI} \doi{10.1103/PhysRevLett.96.120603} \end{APACrefDOI}
\PrintBackRefs{\CurrentBib}

\bibitem [\protect \citeauthoryear {%
Glasserman%
, Heidelberger%
, Shahabuddin%
\BCBL {}\ \BBA {} Zajic%
}{%
Glasserman%
\ \protect \BOthers {.}}{%
{\protect \APACyear {1999}}%
}]{%
Glasserman1999}
\APACinsertmetastar {%
Glasserman1999}%
\begin{APACrefauthors}%
Glasserman, P.%
, Heidelberger, P.%
, Shahabuddin, P.%
\BCBL {}\ \BBA {} Zajic, T.%
\end{APACrefauthors}%
\unskip\
\newblock
\APACrefYearMonthDay{1999}{}{}.
\newblock
{\BBOQ}\APACrefatitle {Multilevel splitting for estimating rare event
  probabilities} {Multilevel splitting for estimating rare event
  probabilities}.{\BBCQ}
\newblock
\APACjournalVolNumPages{Operations Research}{47}{4}{585--600}.
\newblock
\begin{APACrefDOI} \doi{10.1287/opre.47.4.585} \end{APACrefDOI}
\PrintBackRefs{\CurrentBib}

\bibitem [\protect \citeauthoryear {%
Grafke%
\ \BBA {} Vanden-Eijnden%
}{%
Grafke%
\ \BBA {} Vanden-Eijnden%
}{%
{\protect \APACyear {2019}}%
}]{%
GrafkeVandenEijnden2019}
\APACinsertmetastar {%
GrafkeVandenEijnden2019}%
\begin{APACrefauthors}%
Grafke, T.%
\BCBT {}\ \BBA {} Vanden-Eijnden, E.%
\end{APACrefauthors}%
\unskip\
\newblock
\APACrefYearMonthDay{2019}{}{}.
\newblock
{\BBOQ}\APACrefatitle {Numerical Computation of Rare Events via Large Deviation
  Theory} {Numerical computation of rare events via large deviation
  theory}.{\BBCQ}
\newblock
\APACjournalVolNumPages{Chaos}{29}{6}{063118}.
\newblock
\begin{APACrefDOI} \doi{10.1063/1.5084025} \end{APACrefDOI}
\PrintBackRefs{\CurrentBib}

\bibitem [\protect \citeauthoryear {%
Guan%
, Arcomano%
, Chattopadhyay%
\BCBL {}\ \BBA {} Maulik%
}{%
Guan%
\ \protect \BOthers {.}}{%
{\protect \APACyear {2025}}%
}]{%
guan2025lucie}
\APACinsertmetastar {%
guan2025lucie}%
\begin{APACrefauthors}%
Guan, H.%
, Arcomano, T.%
, Chattopadhyay, A.%
\BCBL {}\ \BBA {} Maulik, R.%
\end{APACrefauthors}%
\unskip\
\newblock
\APACrefYearMonthDay{2025}{}{}.
\newblock
{\BBOQ}\APACrefatitle {{LUCIE}: A lightweight uncoupled climate emulator with
  long-term stability and physical consistency} {{LUCIE}: A lightweight
  uncoupled climate emulator with long-term stability and physical
  consistency}.{\BBCQ}
\newblock
\APACjournalVolNumPages{Journal of Advances in Modeling Earth
  Systems}{17}{11}{e2025MS005152}.
\PrintBackRefs{\CurrentBib}

\bibitem [\protect \citeauthoryear {%
Hairer%
\ \BBA {} Weare%
}{%
Hairer%
\ \BBA {} Weare%
}{%
{\protect \APACyear {2014}}%
}]{%
Hairer2014}
\APACinsertmetastar {%
Hairer2014}%
\begin{APACrefauthors}%
Hairer, M.%
\BCBT {}\ \BBA {} Weare, J.%
\end{APACrefauthors}%
\unskip\
\newblock
\APACrefYearMonthDay{2014}{}{}.
\newblock
{\BBOQ}\APACrefatitle {{Improved Diffusion Monte Carlo}} {{Improved Diffusion
  Monte Carlo}}.{\BBCQ}
\newblock
\APACjournalVolNumPages{Communications on Pure and Applied
  Mathematics}{67}{12}{1995--2021}.
\newblock
\begin{APACrefDOI} \doi{10.1002/cpa.21526} \end{APACrefDOI}
\PrintBackRefs{\CurrentBib}

\bibitem [\protect \citeauthoryear {%
Haji-Akbari%
\ \BBA {} Debenedetti%
}{%
Haji-Akbari%
\ \BBA {} Debenedetti%
}{%
{\protect \APACyear {2017}}%
}]{%
HajiAkbari2017}
\APACinsertmetastar {%
HajiAkbari2017}%
\begin{APACrefauthors}%
Haji-Akbari, A.%
\BCBT {}\ \BBA {} Debenedetti, P\BPBI G.%
\end{APACrefauthors}%
\unskip\
\newblock
\APACrefYearMonthDay{2017}{}{}.
\newblock
{\BBOQ}\APACrefatitle {Computational investigation of surface freezing in a
  molecular model of water} {Computational investigation of surface freezing in
  a molecular model of water}.{\BBCQ}
\newblock
\APACjournalVolNumPages{Proceedings of the National Academy of
  Sciences}{114}{13}{3316--3321}.
\PrintBackRefs{\CurrentBib}

\bibitem [\protect \citeauthoryear {%
Hakim%
\ \BBA {} Agrawal%
}{%
Hakim%
\ \BBA {} Agrawal%
}{%
{\protect \APACyear {2026}}%
}]{%
HakimAgrawal2026}
\APACinsertmetastar {%
HakimAgrawal2026}%
\begin{APACrefauthors}%
Hakim, G\BPBI J.%
\BCBT {}\ \BBA {} Agrawal, A.%
\end{APACrefauthors}%
\unskip\
\newblock
\APACrefYearMonthDay{2026}{}{}.
\newblock
\APACrefbtitle {{Gray Swan Factory}: Making Extreme Events from Ordinary
  Cyclones.} {{Gray Swan Factory}: Making extreme events from ordinary
  cyclones.}
\newblock
\begin{APACrefDOI} \doi{10.48550/arXiv.2604.00348} \end{APACrefDOI}
\PrintBackRefs{\CurrentBib}

\bibitem [\protect \citeauthoryear {%
Hosking%
, Wallis%
\BCBL {}\ \BBA {} Wood%
}{%
Hosking%
\ \protect \BOthers {.}}{%
{\protect \APACyear {1985}}%
}]{%
Hosking1985estimation}
\APACinsertmetastar {%
Hosking1985estimation}%
\begin{APACrefauthors}%
Hosking, J\BPBI R\BPBI M.%
, Wallis, J\BPBI R.%
\BCBL {}\ \BBA {} Wood, E\BPBI F.%
\end{APACrefauthors}%
\unskip\
\newblock
\APACrefYearMonthDay{1985}{}{}.
\newblock
{\BBOQ}\APACrefatitle {Estimation of the Generalized Extreme-Value Distribution
  by the Method of Probability-Weighted Moments} {Estimation of the generalized
  extreme-value distribution by the method of probability-weighted
  moments}.{\BBCQ}
\newblock
\APACjournalVolNumPages{Technometrics}{27}{3}{251-261}.
\newblock
\begin{APACrefDOI} \doi{10.1080/00401706.1985.10488049} \end{APACrefDOI}
\PrintBackRefs{\CurrentBib}

\bibitem [\protect \citeauthoryear {%
Hussain%
\ \BBA {} Haji-Akbari%
}{%
Hussain%
\ \BBA {} Haji-Akbari%
}{%
{\protect \APACyear {2020}}%
}]{%
hussain2020studying}
\APACinsertmetastar {%
hussain2020studying}%
\begin{APACrefauthors}%
Hussain, S.%
\BCBT {}\ \BBA {} Haji-Akbari, A.%
\end{APACrefauthors}%
\unskip\
\newblock
\APACrefYearMonthDay{2020}{}{}.
\newblock
{\BBOQ}\APACrefatitle {Studying rare events using forward-flux sampling: Recent
  breakthroughs and future outlook} {Studying rare events using forward-flux
  sampling: Recent breakthroughs and future outlook}.{\BBCQ}
\newblock
\APACjournalVolNumPages{The Journal of Chemical Physics}{152}{6}{}.
\PrintBackRefs{\CurrentBib}

\bibitem [\protect \citeauthoryear {%
IPCC%
}{%
IPCC%
}{%
{\protect \APACyear {2021}}%
}]{%
ipcc2021wgi}
\APACinsertmetastar {%
ipcc2021wgi}%
\begin{APACrefauthors}%
IPCC.%
\end{APACrefauthors}%
\unskip\
\newblock
\APACrefYear{2021}.
\newblock
\APACrefbtitle {{Climate Change 2021: The Physical Science Basis. Contribution
  of Working Group I to the Sixth Assessment Report of the Intergovernmental
  Panel on Climate Change}} {{Climate Change 2021: The Physical Science Basis.
  Contribution of Working Group I to the Sixth Assessment Report of the
  Intergovernmental Panel on Climate Change}}\ (V.~Masson-Delmotte\ \BOthers
  {.}, \BEDS{}).
\newblock
\APACaddressPublisher{}{Cambridge University Press}.
\newblock
\begin{APACrefDOI} \doi{10.1017/9781009157896} \end{APACrefDOI}
\PrintBackRefs{\CurrentBib}

\bibitem [\protect \citeauthoryear {%
IPCC%
}{%
IPCC%
}{%
{\protect \APACyear {2022}}%
}]{%
ipcc2022wgii}
\APACinsertmetastar {%
ipcc2022wgii}%
\begin{APACrefauthors}%
IPCC.%
\end{APACrefauthors}%
\unskip\
\newblock
\APACrefYear{2022}.
\newblock
\APACrefbtitle {{Climate Change 2022: Impacts, Adaptation and Vulnerability.
  Contribution of Working Group II to the Sixth Assessment Report of the
  Intergovernmental Panel on Climate Change}} {{Climate Change 2022: Impacts,
  Adaptation and Vulnerability. Contribution of Working Group II to the Sixth
  Assessment Report of the Intergovernmental Panel on Climate Change}}\ (H\BHBI
  O.~Pörtner\ \BOthers {.}, \BEDS{}).
\newblock
\APACaddressPublisher{}{Cambridge University Press}.
\newblock
\begin{APACrefDOI} \doi{10.1017/9781009325844} \end{APACrefDOI}
\PrintBackRefs{\CurrentBib}

\bibitem [\protect \citeauthoryear {%
Kahn%
\ \BBA {} Harris%
}{%
Kahn%
\ \BBA {} Harris%
}{%
{\protect \APACyear {1951}}%
}]{%
Kahn1951}
\APACinsertmetastar {%
Kahn1951}%
\begin{APACrefauthors}%
Kahn, H.%
\BCBT {}\ \BBA {} Harris, T\BPBI E.%
\end{APACrefauthors}%
\unskip\
\newblock
\APACrefYearMonthDay{1951}{}{}.
\newblock
{\BBOQ}\APACrefatitle {Estimation of particle transmission by random sampling}
  {Estimation of particle transmission by random sampling}.{\BBCQ}
\newblock
\APACjournalVolNumPages{National Bureau of Standards Applied Mathematics
  Series}{12}{}{27--30}.
\PrintBackRefs{\CurrentBib}

\bibitem [\protect \citeauthoryear {%
Kochkov%
\ \protect \BOthers {.}}{%
Kochkov%
\ \protect \BOthers {.}}{%
{\protect \APACyear {2024}}%
}]{%
kochkov2024neuralgcm}
\APACinsertmetastar {%
kochkov2024neuralgcm}%
\begin{APACrefauthors}%
Kochkov, D.%
, Yuval, J.%
, Langmore, I.%
, Norgaard, P.%
, Smith, J.%
, Mooers, G.%
\BCBL {}\ \BOthersPeriod {.}\end{APACrefauthors}%
\unskip\
\newblock
\APACrefYearMonthDay{2024}{}{}.
\newblock
{\BBOQ}\APACrefatitle {Neural general circulation models for weather and
  climate} {Neural general circulation models for weather and climate}.{\BBCQ}
\newblock
\APACjournalVolNumPages{Nature}{632}{}{1060--1066}.
\PrintBackRefs{\CurrentBib}

\bibitem [\protect \citeauthoryear {%
Lam%
\ \protect \BOthers {.}}{%
Lam%
\ \protect \BOthers {.}}{%
{\protect \APACyear {2023}}%
}]{%
lam2023learning}
\APACinsertmetastar {%
lam2023learning}%
\begin{APACrefauthors}%
Lam, R.%
, Sanchez-Gonzalez, A.%
, Willson, M.%
, Wirnsberger, P.%
, Fortunato, M.%
, Alet, F.%
\BDBL {}others%
\end{APACrefauthors}%
\unskip\
\newblock
\APACrefYearMonthDay{2023}{}{}.
\newblock
{\BBOQ}\APACrefatitle {{Learning skillful medium-range global weather
  forecasting}} {{Learning skillful medium-range global weather
  forecasting}}.{\BBCQ}
\newblock
\APACjournalVolNumPages{Science}{382}{6677}{1416--1421}.
\PrintBackRefs{\CurrentBib}

\bibitem [\protect \citeauthoryear {%
Lancelin%
\ \protect \BOthers {.}}{%
Lancelin%
\ \protect \BOthers {.}}{%
{\protect \APACyear {2026}}%
}]{%
lancelin2026ai}
\APACinsertmetastar {%
lancelin2026ai}%
\begin{APACrefauthors}%
Lancelin, A.%
, Wikner, A.%
, Dubus, L.%
, Le~Priol, C.%
, Abbot, D\BPBI S.%
, Bouchet, F.%
\BDBL {}Weare, J.%
\end{APACrefauthors}%
\unskip\
\newblock
\APACrefYearMonthDay{2026}{}{}.
\newblock
{\BBOQ}\APACrefatitle {AI-boosted rare event sampling to characterize extreme
  weather} {Ai-boosted rare event sampling to characterize extreme
  weather}.{\BBCQ}
\newblock
\APACjournalVolNumPages{Physical Review Letters}{137}{6}{064201}.
\PrintBackRefs{\CurrentBib}

\bibitem [\protect \citeauthoryear {%
Laurie%
\ \BBA {} Bouchet%
}{%
Laurie%
\ \BBA {} Bouchet%
}{%
{\protect \APACyear {2015}}%
}]{%
LaurieBouchet2015}
\APACinsertmetastar {%
LaurieBouchet2015}%
\begin{APACrefauthors}%
Laurie, J.%
\BCBT {}\ \BBA {} Bouchet, F.%
\end{APACrefauthors}%
\unskip\
\newblock
\APACrefYearMonthDay{2015}{}{}.
\newblock
{\BBOQ}\APACrefatitle {Computation of Rare Transitions in the Barotropic
  Quasi-Geostrophic Equations} {Computation of rare transitions in the
  barotropic quasi-geostrophic equations}.{\BBCQ}
\newblock
\APACjournalVolNumPages{New Journal of Physics}{17}{1}{015009}.
\newblock
\begin{APACrefDOI} \doi{10.1088/1367-2630/17/1/015009} \end{APACrefDOI}
\PrintBackRefs{\CurrentBib}

\bibitem [\protect \citeauthoryear {%
Lecomte%
\ \BBA {} Tailleur%
}{%
Lecomte%
\ \BBA {} Tailleur%
}{%
{\protect \APACyear {2007}}%
}]{%
lecomte2007numerical}
\APACinsertmetastar {%
lecomte2007numerical}%
\begin{APACrefauthors}%
Lecomte, V.%
\BCBT {}\ \BBA {} Tailleur, J.%
\end{APACrefauthors}%
\unskip\
\newblock
\APACrefYearMonthDay{2007}{}{}.
\newblock
{\BBOQ}\APACrefatitle {A numerical approach to large deviations in continuous
  time} {A numerical approach to large deviations in continuous time}.{\BBCQ}
\newblock
\APACjournalVolNumPages{Journal of Statistical Mechanics: Theory and
  Experiment}{2007}{03}{P03004--P03004}.
\PrintBackRefs{\CurrentBib}

\bibitem [\protect \citeauthoryear {%
Le~Priol%
, Monteiro%
\BCBL {}\ \BBA {} Bouchet%
}{%
Le~Priol%
\ \protect \BOthers {.}}{%
{\protect \APACyear {2024}}%
}]{%
LePriol2024}
\APACinsertmetastar {%
LePriol2024}%
\begin{APACrefauthors}%
Le~Priol, C.%
, Monteiro, J\BPBI M.%
\BCBL {}\ \BBA {} Bouchet, F.%
\end{APACrefauthors}%
\unskip\
\newblock
\APACrefYearMonthDay{2024}{}{}.
\newblock
{\BBOQ}\APACrefatitle {Using rare event algorithms to understand the statistics
  and dynamics of extreme heatwave seasons in {South Asia}} {Using rare event
  algorithms to understand the statistics and dynamics of extreme heatwave
  seasons in {South Asia}}.{\BBCQ}
\newblock
\APACjournalVolNumPages{Environmental Research: Climate}{3}{4}{045016}.
\PrintBackRefs{\CurrentBib}

\bibitem [\protect \citeauthoryear {%
Lestang%
, Ragone%
, Br{\'e}hier%
, Herbert%
\BCBL {}\ \BBA {} Bouchet%
}{%
Lestang%
\ \protect \BOthers {.}}{%
{\protect \APACyear {2018}}%
}]{%
Lestang2018}
\APACinsertmetastar {%
Lestang2018}%
\begin{APACrefauthors}%
Lestang, T.%
, Ragone, F.%
, Br{\'e}hier, C\BHBI E.%
, Herbert, C.%
\BCBL {}\ \BBA {} Bouchet, F.%
\end{APACrefauthors}%
\unskip\
\newblock
\APACrefYearMonthDay{2018}{}{}.
\newblock
{\BBOQ}\APACrefatitle {Computing return times or return periods with rare event
  algorithms} {Computing return times or return periods with rare event
  algorithms}.{\BBCQ}
\newblock
\APACjournalVolNumPages{Journal of Statistical Mechanics: Theory and
  Experiment}{2018}{4}{043213}.
\PrintBackRefs{\CurrentBib}

\bibitem [\protect \citeauthoryear {%
Mahesh%
\ \protect \BOthers {.}}{%
Mahesh%
\ \protect \BOthers {.}}{%
{\protect \APACyear {2025}}%
}]{%
mahesh2025huge}
\APACinsertmetastar {%
mahesh2025huge}%
\begin{APACrefauthors}%
Mahesh, A.%
, Collins, W\BPBI D.%
, Bonev, B.%
, Brenowitz, N.%
, Cohen, Y.%
, Elms, J.%
\BDBL {}others%
\end{APACrefauthors}%
\unskip\
\newblock
\APACrefYearMonthDay{2025}{}{}.
\newblock
{\BBOQ}\APACrefatitle {Huge ensembles--{P}art 1: Design of ensemble weather
  forecasts using spherical {F}ourier neural operators} {Huge ensembles--{P}art
  1: Design of ensemble weather forecasts using spherical {F}ourier neural
  operators}.{\BBCQ}
\newblock
\APACjournalVolNumPages{Geoscientific Model Development}{18}{17}{5575--5603}.
\PrintBackRefs{\CurrentBib}

\bibitem [\protect \citeauthoryear {%
Mahesh%
\ \protect \BOthers {.}}{%
Mahesh%
\ \protect \BOthers {.}}{%
{\protect \APACyear {2025}}%
}]{%
mahesh2025huge2}
\APACinsertmetastar {%
mahesh2025huge2}%
\begin{APACrefauthors}%
Mahesh, A.%
, Collins, W\BPBI D.%
, Bonev, B.%
, Brenowitz, N.%
, Cohen, Y.%
, Harrington, P.%
\BDBL {}others%
\end{APACrefauthors}%
\unskip\
\newblock
\APACrefYearMonthDay{2025}{}{}.
\newblock
{\BBOQ}\APACrefatitle {Huge ensembles--{P}art 2: Properties of a huge ensemble
  of hindcasts generated with spherical {F}ourier neural operators} {Huge
  ensembles--{P}art 2: Properties of a huge ensemble of hindcasts generated
  with spherical {F}ourier neural operators}.{\BBCQ}
\newblock
\APACjournalVolNumPages{Geoscientific Model Development}{18}{17}{5605--5633}.
\PrintBackRefs{\CurrentBib}

\bibitem [\protect \citeauthoryear {%
Majda%
\ \BBA {} Timofeyev%
}{%
Majda%
\ \BBA {} Timofeyev%
}{%
{\protect \APACyear {2000}}%
}]{%
Majda2000remarkable}
\APACinsertmetastar {%
Majda2000remarkable}%
\begin{APACrefauthors}%
Majda, A\BPBI J.%
\BCBT {}\ \BBA {} Timofeyev, I.%
\end{APACrefauthors}%
\unskip\
\newblock
\APACrefYearMonthDay{2000}{}{}.
\newblock
{\BBOQ}\APACrefatitle {Remarkable statistical behavior for truncated
  {B}urgers–{H}opf dynamics} {Remarkable statistical behavior for truncated
  {B}urgers–{H}opf dynamics}.{\BBCQ}
\newblock
\APACjournalVolNumPages{Proceedings of the National Academy of
  Sciences}{97}{23}{12413-12417}.
\newblock
\begin{APACrefDOI} \doi{10.1073/pnas.230433997} \end{APACrefDOI}
\PrintBackRefs{\CurrentBib}

\bibitem [\protect \citeauthoryear {%
Mascolo%
, Ragone%
, Harnik%
\BCBL {}\ \BBA {} Bouchet%
}{%
Mascolo%
\ \protect \BOthers {.}}{%
{\protect \APACyear {2025}}%
}]{%
Mascolo2025b}
\APACinsertmetastar {%
Mascolo2025b}%
\begin{APACrefauthors}%
Mascolo, V.%
, Ragone, F.%
, Harnik, N.%
\BCBL {}\ \BBA {} Bouchet, F.%
\end{APACrefauthors}%
\unskip\
\newblock
\APACrefYearMonthDay{2025}{}{}.
\newblock
\APACrefbtitle {Rare events algorithm study of extreme double jet summers and
  their connection with heatwaves over the {Northern Hemisphere}.} {Rare events
  algorithm study of extreme double jet summers and their connection with
  heatwaves over the {Northern Hemisphere}.}
\newblock
\APAChowpublished {arXiv:2507.13101}.
\PrintBackRefs{\CurrentBib}

\bibitem [\protect \citeauthoryear {%
Noyelle%
, Caubel%
, Meurdesoif%
, Yiou%
\BCBL {}\ \BBA {} Faranda%
}{%
Noyelle%
\ \protect \BOthers {.}}{%
{\protect \APACyear {2025}}%
}]{%
Noyelle2025}
\APACinsertmetastar {%
Noyelle2025}%
\begin{APACrefauthors}%
Noyelle, R.%
, Caubel, A.%
, Meurdesoif, Y.%
, Yiou, P.%
\BCBL {}\ \BBA {} Faranda, D.%
\end{APACrefauthors}%
\unskip\
\newblock
\APACrefYearMonthDay{2025}{}{}.
\newblock
{\BBOQ}\APACrefatitle {Statistical and Dynamical Aspects of Extremely Hot
  Summers in Western {E}urope Sampled with a Rare Event Algorithm} {Statistical
  and dynamical aspects of extremely hot summers in western {E}urope sampled
  with a rare event algorithm}.{\BBCQ}
\newblock
\APACjournalVolNumPages{Journal of Climate}{38}{18}{4763--4787}.
\newblock
\begin{APACrefDOI} \doi{10.1175/JCLI-D-24-0635.1} \end{APACrefDOI}
\PrintBackRefs{\CurrentBib}

\bibitem [\protect \citeauthoryear {%
O'Gorman%
}{%
O'Gorman%
}{%
{\protect \APACyear {2015}}%
}]{%
OGorman2015precipitation}
\APACinsertmetastar {%
OGorman2015precipitation}%
\begin{APACrefauthors}%
O'Gorman, P\BPBI A.%
\end{APACrefauthors}%
\unskip\
\newblock
\APACrefYearMonthDay{2015}{}{}.
\newblock
{\BBOQ}\APACrefatitle {Precipitation Extremes Under Climate Change}
  {Precipitation extremes under climate change}.{\BBCQ}
\newblock
\APACjournalVolNumPages{Current Climate Change Reports}{1}{2}{49-59}.
\newblock
\begin{APACrefDOI} \doi{10.1007/s40641-015-0009-3} \end{APACrefDOI}
\PrintBackRefs{\CurrentBib}

\bibitem [\protect \citeauthoryear {%
Orszag%
}{%
Orszag%
}{%
{\protect \APACyear {1971}}%
}]{%
Orszag1971numerical}
\APACinsertmetastar {%
Orszag1971numerical}%
\begin{APACrefauthors}%
Orszag, S\BPBI A.%
\end{APACrefauthors}%
\unskip\
\newblock
\APACrefYearMonthDay{1971}{}{}.
\newblock
{\BBOQ}\APACrefatitle {Numerical Simulation of Incompressible Flows Within
  Simple Boundaries. {I}. {G}alerkin (Spectral) Representations} {Numerical
  simulation of incompressible flows within simple boundaries. {I}. {G}alerkin
  (spectral) representations}.{\BBCQ}
\newblock
\APACjournalVolNumPages{Studies in Applied Mathematics}{50}{4}{293-327}.
\newblock
\begin{APACrefDOI} \doi{10.1002/sapm1971504293} \end{APACrefDOI}
\PrintBackRefs{\CurrentBib}

\bibitem [\protect \citeauthoryear {%
Orszag%
}{%
Orszag%
}{%
{\protect \APACyear {1972}}%
}]{%
Orszag1972comparison}
\APACinsertmetastar {%
Orszag1972comparison}%
\begin{APACrefauthors}%
Orszag, S\BPBI A.%
\end{APACrefauthors}%
\unskip\
\newblock
\APACrefYearMonthDay{1972}{}{}.
\newblock
{\BBOQ}\APACrefatitle {Comparison of Pseudospectral and Spectral Approximation}
  {Comparison of pseudospectral and spectral approximation}.{\BBCQ}
\newblock
\APACjournalVolNumPages{Studies in Applied Mathematics}{51}{3}{253-259}.
\newblock
\begin{APACrefDOI} \doi{10.1002/sapm1972513253} \end{APACrefDOI}
\PrintBackRefs{\CurrentBib}

\bibitem [\protect \citeauthoryear {%
Packman%
, Finkel%
, Abbot%
\BCBL {}\ \BBA {} Tziperman%
}{%
Packman%
\ \protect \BOthers {.}}{%
{\protect \APACyear {2025}}%
}]{%
Packman2025}
\APACinsertmetastar {%
Packman2025}%
\begin{APACrefauthors}%
Packman, S.%
, Finkel, J.%
, Abbot, D\BPBI S.%
\BCBL {}\ \BBA {} Tziperman, E.%
\end{APACrefauthors}%
\unskip\
\newblock
\APACrefYearMonthDay{2025}{}{}.
\newblock
\APACrefbtitle {Using a rare event sampling technique to quantify extreme {El
  Niño} event statistics.} {Using a rare event sampling technique to quantify
  extreme {El Niño} event statistics.}
\newblock
\APAChowpublished {arXiv:2512.23038}.
\PrintBackRefs{\CurrentBib}

\bibitem [\protect \citeauthoryear {%
Pathak%
\ \protect \BOthers {.}}{%
Pathak%
\ \protect \BOthers {.}}{%
{\protect \APACyear {2022}}%
}]{%
pathak2022fourcastnet}
\APACinsertmetastar {%
pathak2022fourcastnet}%
\begin{APACrefauthors}%
Pathak, J.%
, Subramanian, S.%
, Harrington, P.%
, Raja, S.%
, Chattopadhyay, A.%
, Mardani, M.%
\BDBL {}others%
\end{APACrefauthors}%
\unskip\
\newblock
\APACrefYearMonthDay{2022}{}{}.
\newblock
{\BBOQ}\APACrefatitle {{FourCastNet: A global data-driven high-resolution
  weather model using adaptive Fourier neural operators}} {{FourCastNet: A
  global data-driven high-resolution weather model using adaptive Fourier
  neural operators}}.{\BBCQ}
\newblock
\APACjournalVolNumPages{arXiv preprint arXiv:2202.11214}{}{}{}.
\PrintBackRefs{\CurrentBib}

\bibitem [\protect \citeauthoryear {%
Pfleiderer%
, Noyelle%
\BCBL {}\ \BBA {} Sippel%
}{%
Pfleiderer%
\ \protect \BOthers {.}}{%
{\protect \APACyear {2026}}%
}]{%
pfleiderer2026heat}
\APACinsertmetastar {%
pfleiderer2026heat}%
\begin{APACrefauthors}%
Pfleiderer, P.%
, Noyelle, R.%
\BCBL {}\ \BBA {} Sippel, S.%
\end{APACrefauthors}%
\unskip\
\newblock
\APACrefYearMonthDay{2026}{}{}.
\newblock
{\BBOQ}\APACrefatitle {Heat extremes within hot summer seasons intensify more
  than in average summers under global warming} {Heat extremes within hot
  summer seasons intensify more than in average summers under global
  warming}.{\BBCQ}
\newblock
\APACjournalVolNumPages{Earth's Future}{14}{8}{e2026EF008241}.
\PrintBackRefs{\CurrentBib}

\bibitem [\protect \citeauthoryear {%
Plotkin%
, Webber%
, O'Neill%
, Weare%
\BCBL {}\ \BBA {} Abbot%
}{%
Plotkin%
\ \protect \BOthers {.}}{%
{\protect \APACyear {2019}}%
}]{%
Plotkin2019}
\APACinsertmetastar {%
Plotkin2019}%
\begin{APACrefauthors}%
Plotkin, D\BPBI A.%
, Webber, R\BPBI J.%
, O'Neill, M\BPBI E.%
, Weare, J.%
\BCBL {}\ \BBA {} Abbot, D\BPBI S.%
\end{APACrefauthors}%
\unskip\
\newblock
\APACrefYearMonthDay{2019}{}{}.
\newblock
{\BBOQ}\APACrefatitle {Maximizing Simulated Tropical Cyclone Intensity with
  Action Minimization} {Maximizing simulated tropical cyclone intensity with
  action minimization}.{\BBCQ}
\newblock
\APACjournalVolNumPages{Journal of Advances in Modeling Earth
  Systems}{11}{4}{863--891}.
\newblock
\begin{APACrefDOI} \doi{10.1029/2018MS001419} \end{APACrefDOI}
\PrintBackRefs{\CurrentBib}

\bibitem [\protect \citeauthoryear {%
Price%
\ \protect \BOthers {.}}{%
Price%
\ \protect \BOthers {.}}{%
{\protect \APACyear {2025}}%
}]{%
price2025probabilistic}
\APACinsertmetastar {%
price2025probabilistic}%
\begin{APACrefauthors}%
Price, I.%
, Sanchez-Gonzalez, A.%
, Alet, F.%
, Andersson, T\BPBI R.%
, El-Kadi, A.%
, Masters, D.%
\BDBL {}others%
\end{APACrefauthors}%
\unskip\
\newblock
\APACrefYearMonthDay{2025}{}{}.
\newblock
{\BBOQ}\APACrefatitle {{Probabilistic weather forecasting with machine
  learning}} {{Probabilistic weather forecasting with machine
  learning}}.{\BBCQ}
\newblock
\APACjournalVolNumPages{Nature}{637}{8044}{84--90}.
\PrintBackRefs{\CurrentBib}

\bibitem [\protect \citeauthoryear {%
Ragone%
\ \BBA {} Bouchet%
}{%
Ragone%
\ \BBA {} Bouchet%
}{%
{\protect \APACyear {2021}}%
}]{%
Ragone2021}
\APACinsertmetastar {%
Ragone2021}%
\begin{APACrefauthors}%
Ragone, F.%
\BCBT {}\ \BBA {} Bouchet, F.%
\end{APACrefauthors}%
\unskip\
\newblock
\APACrefYearMonthDay{2021}{}{}.
\newblock
{\BBOQ}\APACrefatitle {Rare Event Algorithm Study of Extreme Warm Summers and
  Heatwaves Over {E}urope} {Rare event algorithm study of extreme warm summers
  and heatwaves over {E}urope}.{\BBCQ}
\newblock
\APACjournalVolNumPages{Geophysical Research Letters}{48}{12}{e2020GL091197}.
\newblock
\begin{APACrefDOI} \doi{10.1029/2020GL091197} \end{APACrefDOI}
\PrintBackRefs{\CurrentBib}

\bibitem [\protect \citeauthoryear {%
Ragone%
, Wouters%
\BCBL {}\ \BBA {} Bouchet%
}{%
Ragone%
\ \protect \BOthers {.}}{%
{\protect \APACyear {2018}}%
}]{%
Ragone2018}
\APACinsertmetastar {%
Ragone2018}%
\begin{APACrefauthors}%
Ragone, F.%
, Wouters, J.%
\BCBL {}\ \BBA {} Bouchet, F.%
\end{APACrefauthors}%
\unskip\
\newblock
\APACrefYearMonthDay{2018}{}{}.
\newblock
{\BBOQ}\APACrefatitle {Computation of extreme heat waves in climate models
  using a large deviation algorithm} {Computation of extreme heat waves in
  climate models using a large deviation algorithm}.{\BBCQ}
\newblock
\APACjournalVolNumPages{Proceedings of the National Academy of
  Sciences}{115}{1}{24--29}.
\newblock
\begin{APACrefDOI} \doi{10.1073/pnas.1712645115} \end{APACrefDOI}
\PrintBackRefs{\CurrentBib}

\bibitem [\protect \citeauthoryear {%
Roemer%
, Fischer%
, Noyelle%
\BCBL {}\ \BBA {} Knutti%
}{%
Roemer%
\ \protect \BOthers {.}}{%
{\protect \APACyear {2026}}%
}]{%
roemer2026assessing}
\APACinsertmetastar {%
roemer2026assessing}%
\begin{APACrefauthors}%
Roemer, F\BPBI E.%
, Fischer, E\BPBI M.%
, Noyelle, R.%
\BCBL {}\ \BBA {} Knutti, R.%
\end{APACrefauthors}%
\unskip\
\newblock
\APACrefYearMonthDay{2026}{}{}.
\newblock
{\BBOQ}\APACrefatitle {Assessing the plausibility of unprecedented events: a
  process-based approach applied to month-long heatwaves in {Western Europe}}
  {Assessing the plausibility of unprecedented events: a process-based approach
  applied to month-long heatwaves in {Western Europe}}.{\BBCQ}
\newblock
\APACjournalVolNumPages{Weather and Climate Dynamics}{7}{3}{1919--1949}.
\PrintBackRefs{\CurrentBib}

\bibitem [\protect \citeauthoryear {%
Rosky%
, Cantrell%
, Li%
\BCBL {}\ \BBA {} Shaw%
}{%
Rosky%
\ \protect \BOthers {.}}{%
{\protect \APACyear {2022}}%
}]{%
Rosky2022}
\APACinsertmetastar {%
Rosky2022}%
\begin{APACrefauthors}%
Rosky, E.%
, Cantrell, W.%
, Li, T.%
\BCBL {}\ \BBA {} Shaw, R\BPBI A.%
\end{APACrefauthors}%
\unskip\
\newblock
\APACrefYearMonthDay{2022}{}{}.
\newblock
{\BBOQ}\APACrefatitle {Homogeneous ice nucleation rate at negative pressures:
  The role of the density anomaly} {Homogeneous ice nucleation rate at negative
  pressures: The role of the density anomaly}.{\BBCQ}
\newblock
\APACjournalVolNumPages{Chemical Physics Letters}{789}{}{139289}.
\PrintBackRefs{\CurrentBib}

\bibitem [\protect \citeauthoryear {%
Sauer%
, Demaeyer%
, Zappa%
, Massonnet%
\BCBL {}\ \BBA {} Ragone%
}{%
Sauer%
\ \protect \BOthers {.}}{%
{\protect \APACyear {2024}}%
}]{%
Sauer2024}
\APACinsertmetastar {%
Sauer2024}%
\begin{APACrefauthors}%
Sauer, J.%
, Demaeyer, J.%
, Zappa, G.%
, Massonnet, F.%
\BCBL {}\ \BBA {} Ragone, F.%
\end{APACrefauthors}%
\unskip\
\newblock
\APACrefYearMonthDay{2024}{}{}.
\newblock
{\BBOQ}\APACrefatitle {Extremes of summer {Arctic} sea ice reduction
  investigated with a rare event algorithm} {Extremes of summer {Arctic} sea
  ice reduction investigated with a rare event algorithm}.{\BBCQ}
\newblock
\APACjournalVolNumPages{Climate Dynamics}{62}{6}{5219--5237}.
\PrintBackRefs{\CurrentBib}

\bibitem [\protect \citeauthoryear {%
Sauer%
, Massonnet%
, Zappa%
\BCBL {}\ \BBA {} Ragone%
}{%
Sauer%
\ \protect \BOthers {.}}{%
{\protect \APACyear {2025}}%
}]{%
Sauer2025}
\APACinsertmetastar {%
Sauer2025}%
\begin{APACrefauthors}%
Sauer, J.%
, Massonnet, F.%
, Zappa, G.%
\BCBL {}\ \BBA {} Ragone, F.%
\end{APACrefauthors}%
\unskip\
\newblock
\APACrefYearMonthDay{2025}{}{}.
\newblock
{\BBOQ}\APACrefatitle {Ensemble design for seasonal climate predictions:
  studying extreme {Arctic} sea ice lows with a rare event algorithm} {Ensemble
  design for seasonal climate predictions: studying extreme {Arctic} sea ice
  lows with a rare event algorithm}.{\BBCQ}
\newblock
\APACjournalVolNumPages{Earth System Dynamics}{16}{3}{683--702}.
\newblock
\begin{APACrefDOI} \doi{10.5194/esd-16-683-2025} \end{APACrefDOI}
\PrintBackRefs{\CurrentBib}

\bibitem [\protect \citeauthoryear {%
Schreck%
, Chapman%
, Becker%
\BCBL {}\ \BBA {} Gagne~II%
}{%
Schreck%
\ \protect \BOthers {.}}{%
{\protect \APACyear {2026}}%
}]{%
schreck2026conditional}
\APACinsertmetastar {%
schreck2026conditional}%
\begin{APACrefauthors}%
Schreck, J\BPBI S.%
, Chapman, W.%
, Becker, C.%
\BCBL {}\ \BBA {} Gagne~II, D\BPBI J.%
\end{APACrefauthors}%
\unskip\
\newblock
\APACrefYearMonthDay{2026}{}{}.
\newblock
{\BBOQ}\APACrefatitle {Conditional Tropical Cyclogenesis Rates via Rare-Event
  Sampling in a Neural Weather Emulator} {Conditional tropical cyclogenesis
  rates via rare-event sampling in a neural weather emulator}.{\BBCQ}
\newblock
\APACjournalVolNumPages{arXiv preprint arXiv:2606.30920}{}{}{}.
\PrintBackRefs{\CurrentBib}

\bibitem [\protect \citeauthoryear {%
Shepherd%
\ \protect \BOthers {.}}{%
Shepherd%
\ \protect \BOthers {.}}{%
{\protect \APACyear {2018}}%
}]{%
Shepherd2018}
\APACinsertmetastar {%
Shepherd2018}%
\begin{APACrefauthors}%
Shepherd, T\BPBI G.%
, Boyd, E.%
, Calel, R\BPBI A.%
, Chapman, S.%
, Dessai, S.%
, Dima-West, I.%
\BDBL {}Hawker, A.%
\end{APACrefauthors}%
\unskip\
\newblock
\APACrefYearMonthDay{2018}{}{}.
\newblock
{\BBOQ}\APACrefatitle {Storylines: an alternative approach to representing
  uncertainty in physical aspects of climate change} {Storylines: an
  alternative approach to representing uncertainty in physical aspects of
  climate change}.{\BBCQ}
\newblock
\APACjournalVolNumPages{Climatic Change}{151}{3}{555--571}.
\newblock
\begin{APACrefDOI} \doi{10.1007/s10584-018-2317-9} \end{APACrefDOI}
\PrintBackRefs{\CurrentBib}

\bibitem [\protect \citeauthoryear {%
Sherman%
, Huybers%
\BCBL {}\ \BBA {} Tziperman%
}{%
Sherman%
\ \protect \BOthers {.}}{%
{\protect \APACyear {2025}}%
}]{%
sherman2025attribution}
\APACinsertmetastar {%
sherman2025attribution}%
\begin{APACrefauthors}%
Sherman, P.%
, Huybers, P.%
\BCBL {}\ \BBA {} Tziperman, E.%
\end{APACrefauthors}%
\unskip\
\newblock
\APACrefYearMonthDay{2025}{}{}.
\newblock
{\BBOQ}\APACrefatitle {On the attribution of weather events to climate change
  using empirically fit extreme value distributions} {On the attribution of
  weather events to climate change using empirically fit extreme value
  distributions}.{\BBCQ}
\newblock
\APACjournalVolNumPages{Journal of Climate}{38}{12}{2799--2816}.
\PrintBackRefs{\CurrentBib}

\bibitem [\protect \citeauthoryear {%
Soons%
, Grafke%
\BCBL {}\ \BBA {} Dijkstra%
}{%
Soons%
\ \protect \BOthers {.}}{%
{\protect \APACyear {2024}}%
}]{%
Soons2024}
\APACinsertmetastar {%
Soons2024}%
\begin{APACrefauthors}%
Soons, J.%
, Grafke, T.%
\BCBL {}\ \BBA {} Dijkstra, H\BPBI A.%
\end{APACrefauthors}%
\unskip\
\newblock
\APACrefYearMonthDay{2024}{}{}.
\newblock
{\BBOQ}\APACrefatitle {Optimal Transition Paths for {AMOC} Collapse and
  Recovery in a Stochastic Box Model} {Optimal transition paths for {AMOC}
  collapse and recovery in a stochastic box model}.{\BBCQ}
\newblock
\APACjournalVolNumPages{Journal of Physical Oceanography}{54}{12}{2537--2552}.
\newblock
\begin{APACrefDOI} \doi{10.1175/JPO-D-23-0234.1} \end{APACrefDOI}
\PrintBackRefs{\CurrentBib}

\bibitem [\protect \citeauthoryear {%
Sun%
\ \protect \BOthers {.}}{%
Sun%
\ \protect \BOthers {.}}{%
{\protect \APACyear {2025}}%
}]{%
sun2025can}
\APACinsertmetastar {%
sun2025can}%
\begin{APACrefauthors}%
Sun, Y\BPBI Q.%
, Hassanzadeh, P.%
, Zand, M.%
, Chattopadhyay, A.%
, Weare, J.%
\BCBL {}\ \BBA {} Abbot, D\BPBI S.%
\end{APACrefauthors}%
\unskip\
\newblock
\APACrefYearMonthDay{2025}{}{}.
\newblock
{\BBOQ}\APACrefatitle {Can {AI} weather models predict out-of-distribution gray
  swan tropical cyclones?} {Can {AI} weather models predict out-of-distribution
  gray swan tropical cyclones?}{\BBCQ}
\newblock
\APACjournalVolNumPages{Proceedings of the National Academy of
  Sciences}{122}{21}{e2420914122}.
\PrintBackRefs{\CurrentBib}

\bibitem [\protect \citeauthoryear {%
Tailleur%
\ \BBA {} Kurchan%
}{%
Tailleur%
\ \BBA {} Kurchan%
}{%
{\protect \APACyear {2007}}%
}]{%
tailleur2007probing}
\APACinsertmetastar {%
tailleur2007probing}%
\begin{APACrefauthors}%
Tailleur, J.%
\BCBT {}\ \BBA {} Kurchan, J.%
\end{APACrefauthors}%
\unskip\
\newblock
\APACrefYearMonthDay{2007}{}{}.
\newblock
{\BBOQ}\APACrefatitle {Probing rare physical trajectories with {L}yapunov
  weighted dynamics} {Probing rare physical trajectories with {L}yapunov
  weighted dynamics}.{\BBCQ}
\newblock
\APACjournalVolNumPages{Nature Physics}{3}{3}{203--207}.
\PrintBackRefs{\CurrentBib}

\bibitem [\protect \citeauthoryear {%
Vanden-Eijnden%
\ \BBA {} Weare%
}{%
Vanden-Eijnden%
\ \BBA {} Weare%
}{%
{\protect \APACyear {2013}}%
}]{%
VandenEijndenWeare2013}
\APACinsertmetastar {%
VandenEijndenWeare2013}%
\begin{APACrefauthors}%
Vanden-Eijnden, E.%
\BCBT {}\ \BBA {} Weare, J.%
\end{APACrefauthors}%
\unskip\
\newblock
\APACrefYearMonthDay{2013}{}{}.
\newblock
{\BBOQ}\APACrefatitle {Data Assimilation in the Low Noise Regime with
  Application to the {Kuroshio}} {Data assimilation in the low noise regime
  with application to the {Kuroshio}}.{\BBCQ}
\newblock
\APACjournalVolNumPages{Monthly Weather Review}{141}{6}{1822--1841}.
\newblock
\begin{APACrefDOI} \doi{10.1175/MWR-D-12-00060.1} \end{APACrefDOI}
\PrintBackRefs{\CurrentBib}

\bibitem [\protect \citeauthoryear {%
Vill{\'e}n-Altamirano%
\ \BBA {} Vill{\'e}n-Altamirano%
}{%
Vill{\'e}n-Altamirano%
\ \BBA {} Vill{\'e}n-Altamirano%
}{%
{\protect \APACyear {1991}}%
}]{%
VillenAltamirano1991}
\APACinsertmetastar {%
VillenAltamirano1991}%
\begin{APACrefauthors}%
Vill{\'e}n-Altamirano, M.%
\BCBT {}\ \BBA {} Vill{\'e}n-Altamirano, J.%
\end{APACrefauthors}%
\unskip\
\newblock
\APACrefYearMonthDay{1991}{}{}.
\newblock
{\BBOQ}\APACrefatitle {{RESTART}: A Method for Accelerating Rare Event
  Simulations} {{RESTART}: A method for accelerating rare event
  simulations}.{\BBCQ}
\newblock
\BIn{} J\BPBI W.~Cohen\ \BBA {} C\BPBI D.~Pack\ (\BEDS), \APACrefbtitle
  {Queueing, Performance and Control in {ATM}} {Queueing, performance and
  control in {ATM}}\ (\BPGS\ 71--76).
\newblock
\APACaddressPublisher{Amsterdam}{North-Holland}.
\PrintBackRefs{\CurrentBib}

\bibitem [\protect \citeauthoryear {%
Watt-Meyer%
\ \protect \BOthers {.}}{%
Watt-Meyer%
\ \protect \BOthers {.}}{%
{\protect \APACyear {2025}}%
}]{%
watt2025ace2}
\APACinsertmetastar {%
watt2025ace2}%
\begin{APACrefauthors}%
Watt-Meyer, O.%
, Henn, B.%
, McGibbon, J.%
, Clark, S\BPBI K.%
, Kwa, A.%
, Perkins, W\BPBI A.%
\BDBL {}Bretherton, C\BPBI S.%
\end{APACrefauthors}%
\unskip\
\newblock
\APACrefYearMonthDay{2025}{}{}.
\newblock
{\BBOQ}\APACrefatitle {{ACE2}: accurately learning subseasonal to decadal
  atmospheric variability and forced responses} {{ACE2}: accurately learning
  subseasonal to decadal atmospheric variability and forced responses}.{\BBCQ}
\newblock
\APACjournalVolNumPages{npj Climate and Atmospheric Science}{8}{1}{205}.
\PrintBackRefs{\CurrentBib}

\bibitem [\protect \citeauthoryear {%
Weare%
}{%
Weare%
}{%
{\protect \APACyear {2009}}%
}]{%
Weare2009}
\APACinsertmetastar {%
Weare2009}%
\begin{APACrefauthors}%
Weare, J.%
\end{APACrefauthors}%
\unskip\
\newblock
\APACrefYearMonthDay{2009}{}{}.
\newblock
{\BBOQ}\APACrefatitle {Particle Filtering with Path Sampling and an Application
  to a Bimodal Ocean Current Model} {Particle filtering with path sampling and
  an application to a bimodal ocean current model}.{\BBCQ}
\newblock
\APACjournalVolNumPages{Journal of Computational Physics}{228}{12}{4312--4331}.
\newblock
\begin{APACrefDOI} \doi{10.1016/j.jcp.2009.02.033} \end{APACrefDOI}
\PrintBackRefs{\CurrentBib}

\bibitem [\protect \citeauthoryear {%
Webber%
, Plotkin%
, O'Neill%
, Abbot%
\BCBL {}\ \BBA {} Weare%
}{%
Webber%
\ \protect \BOthers {.}}{%
{\protect \APACyear {2019}}%
}]{%
Webber2019}
\APACinsertmetastar {%
Webber2019}%
\begin{APACrefauthors}%
Webber, R\BPBI J.%
, Plotkin, D\BPBI A.%
, O'Neill, M\BPBI E.%
, Abbot, D\BPBI S.%
\BCBL {}\ \BBA {} Weare, J.%
\end{APACrefauthors}%
\unskip\
\newblock
\APACrefYearMonthDay{2019}{}{}.
\newblock
{\BBOQ}\APACrefatitle {Practical rare event sampling for extreme mesoscale
  weather} {Practical rare event sampling for extreme mesoscale
  weather}.{\BBCQ}
\newblock
\APACjournalVolNumPages{Chaos: An Interdisciplinary Journal of Nonlinear
  Science}{29}{5}{053109}.
\newblock
\begin{APACrefDOI} \doi{10.1063/1.5081461} \end{APACrefDOI}
\PrintBackRefs{\CurrentBib}

\bibitem [\protect \citeauthoryear {%
Whittaker%
\ \BBA {} Di~Luca%
}{%
Whittaker%
\ \BBA {} Di~Luca%
}{%
{\protect \APACyear {2026}}%
}]{%
Whittaker2026}
\APACinsertmetastar {%
Whittaker2026}%
\begin{APACrefauthors}%
Whittaker, T.%
\BCBT {}\ \BBA {} Di~Luca, A.%
\end{APACrefauthors}%
\unskip\
\newblock
\APACrefYearMonthDay{2026}{}{}.
\newblock
{\BBOQ}\APACrefatitle {Constructing extreme heatwave storylines with
  differentiable climate models} {Constructing extreme heatwave storylines with
  differentiable climate models}.{\BBCQ}
\newblock
\APACjournalVolNumPages{Weather and Climate Dynamics}{7}{}{393--410}.
\newblock
\begin{APACrefDOI} \doi{10.5194/wcd-7-393-2026} \end{APACrefDOI}
\PrintBackRefs{\CurrentBib}

\bibitem [\protect \citeauthoryear {%
Wouters%
\ \BBA {} Bouchet%
}{%
Wouters%
\ \BBA {} Bouchet%
}{%
{\protect \APACyear {2016}}%
}]{%
Wouters2016}
\APACinsertmetastar {%
Wouters2016}%
\begin{APACrefauthors}%
Wouters, J.%
\BCBT {}\ \BBA {} Bouchet, F.%
\end{APACrefauthors}%
\unskip\
\newblock
\APACrefYearMonthDay{2016}{}{}.
\newblock
{\BBOQ}\APACrefatitle {Rare event computation in deterministic chaotic systems
  using genealogical particle analysis} {Rare event computation in
  deterministic chaotic systems using genealogical particle analysis}.{\BBCQ}
\newblock
\APACjournalVolNumPages{Journal of Physics A: Mathematical and
  Theoretical}{49}{37}{374002}.
\newblock
\begin{APACrefDOI} \doi{10.1088/1751-8113/49/37/374002} \end{APACrefDOI}
\PrintBackRefs{\CurrentBib}

\bibitem [\protect \citeauthoryear {%
Wouters%
, Schiemann%
\BCBL {}\ \BBA {} Shaffrey%
}{%
Wouters%
\ \protect \BOthers {.}}{%
{\protect \APACyear {2023}}%
}]{%
Wouters2023}
\APACinsertmetastar {%
Wouters2023}%
\begin{APACrefauthors}%
Wouters, J.%
, Schiemann, R\BPBI K\BPBI H.%
\BCBL {}\ \BBA {} Shaffrey, L\BPBI C.%
\end{APACrefauthors}%
\unskip\
\newblock
\APACrefYearMonthDay{2023}{}{}.
\newblock
{\BBOQ}\APACrefatitle {Rare Event Simulation of Extreme {E}uropean Winter
  Rainfall in an Intermediate Complexity Climate Model} {Rare event simulation
  of extreme {E}uropean winter rainfall in an intermediate complexity climate
  model}.{\BBCQ}
\newblock
\APACjournalVolNumPages{Journal of Advances in Modeling Earth
  Systems}{15}{4}{e2022MS003537}.
\newblock
\begin{APACrefDOI} \doi{10.1029/2022MS003537} \end{APACrefDOI}
\PrintBackRefs{\CurrentBib}

\bibitem [\protect \citeauthoryear {%
Yao%
\ \BBA {} Ren%
}{%
Yao%
\ \BBA {} Ren%
}{%
{\protect \APACyear {2015}}%
}]{%
YaoRen2015}
\APACinsertmetastar {%
YaoRen2015}%
\begin{APACrefauthors}%
Yao, W.%
\BCBT {}\ \BBA {} Ren, W.%
\end{APACrefauthors}%
\unskip\
\newblock
\APACrefYearMonthDay{2015}{}{}.
\newblock
{\BBOQ}\APACrefatitle {Noise-Induced Transition in Barotropic Flow over
  Topography and Application to {Kuroshio}} {Noise-induced transition in
  barotropic flow over topography and application to {Kuroshio}}.{\BBCQ}
\newblock
\APACjournalVolNumPages{Journal of Computational Physics}{300}{}{352--364}.
\newblock
\begin{APACrefDOI} \doi{10.1016/j.jcp.2015.07.059} \end{APACrefDOI}
\PrintBackRefs{\CurrentBib}

\bibitem [\protect \citeauthoryear {%
Zebiak%
\ \BBA {} Cane%
}{%
Zebiak%
\ \BBA {} Cane%
}{%
{\protect \APACyear {1987}}%
}]{%
zebiak1987model}
\APACinsertmetastar {%
zebiak1987model}%
\begin{APACrefauthors}%
Zebiak, S\BPBI E.%
\BCBT {}\ \BBA {} Cane, M\BPBI A.%
\end{APACrefauthors}%
\unskip\
\newblock
\APACrefYearMonthDay{1987}{}{}.
\newblock
{\BBOQ}\APACrefatitle {A model {El Ni{\~n}o}--{S}outhern {O}scillation} {A
  model {El Ni{\~n}o}--{S}outhern {O}scillation}.{\BBCQ}
\newblock
\APACjournalVolNumPages{Monthly Weather Review}{115}{10}{2262--2278}.
\PrintBackRefs{\CurrentBib}

\bibitem [\protect \citeauthoryear {%
Zhao%
\ \BBA {} Li%
}{%
Zhao%
\ \BBA {} Li%
}{%
{\protect \APACyear {2023}}%
}]{%
Zhao2023}
\APACinsertmetastar {%
Zhao2023}%
\begin{APACrefauthors}%
Zhao, W.%
\BCBT {}\ \BBA {} Li, T.%
\end{APACrefauthors}%
\unskip\
\newblock
\APACrefYearMonthDay{2023}{}{}.
\newblock
{\BBOQ}\APACrefatitle {On the challenge of sampling multiple nucleation
  pathways using forward flux sampling} {On the challenge of sampling multiple
  nucleation pathways using forward flux sampling}.{\BBCQ}
\newblock
\APACjournalVolNumPages{Journal of Chemical Physics}{158}{12}{124501}.
\PrintBackRefs{\CurrentBib}

\end{thebibliography}

\end{document}